\documentclass[a4paper,11pt]{article}
\pdfoutput=1
\usepackage{jcappub}
\usepackage{amsmath}
\usepackage{graphicx}
\usepackage{booktabs}
\usepackage{xcolor}
\usepackage{multirow}
\usepackage{xspace}
\usepackage{tikz}
\usetikzlibrary{arrows.meta,fit,backgrounds,calc,decorations.pathreplacing}
\usepackage[numbers,sort&compress]{natbib}

\newcommand{\e}{\mathrm{e}}
\newcommand{\dd}{\mathrm{d}}
\newcommand{\vect}[1]{\boldsymbol{#1}}
\newcommand{\mpch}[0]{$h^{-1}\,\mathrm{Mpc}$}
\newcommand{\hmpc}[0]{$h\,\mathrm{Mpc}^{-1}$}
\newcommand{\wonj}[0]{\texttt{BRIDGE}\xspace}
\newcommand{\webon}[0]{\texttt{WebON}\xspace}
\newcommand{\jax}[0]{\texttt{JAX}\xspace}
\newcommand{\todo}[1]{\textcolor{red}{[#1]}}
\newcommand{\fracA}{0.19/0.33}\newcommand{\fracB}{0.49/0.47}\newcommand{\fracC}{0.27/0.18}\newcommand{\fracD}{0.05/0.03}
\newcommand{\MAS}[0]{MASS\xspace}
\newcommand{\tablefoot}[1]{\par\smallskip\begin{minipage}{0.95\linewidth}\footnotesize #1\end{minipage}}
\newcommand{\figorbox}[2]{\IfFileExists{#1}{\includegraphics[width=#2]{#1}}{\fbox{\parbox[c][6cm][c]{0.9\linewidth}{\centering\todo{\detokenize{#1}}}}}}

\title{Cosmological large-scale structure: field-level forward model}

\author[1,2]{Francisco-Shu Kitaura,}
\author[8]{Natalia V. N.  Rodrigues,}
\author[7]{Daniel Forero-S\'anchez,}
\author[10]{Yunyi Tang,}
\author[3,4,5,6,1,2]{Francesco Sinigaglia,}
\author[11]{Jose Mar\'ia Coloma-Nadal,}
\author[9]{Jorge E. Garc\'ia-Farieta,}
\author[1,2]{Kilian Peraza Vera,}
\author[10]{Cheng Zhao,}
\author[12,13,14,15,16]{Kentaro Nagamine,}
\emailAdd{fkitaura@ull.edu.es}

\abstract{Mock catalogues and field-level inference both require a model of the tracer field given the initial conditions. We present a forward model of gravity, deterministic bias and stochastic bias for halo counts on a mesh, learned from $N$-body simulations at their own initial conditions by maximising the field-level likelihood, and validated with statistics that do not enter the likelihood. The matter field is computed with Lagrangian perturbation theory and the MASS assignment scheme. The tracers follow a fuzzy, hierarchical cosmic-web bias with the HICOBIAN relation, regularised tidal, $\Gamma_3$, higher-derivative and environmental terms, with the mean density of every region fixed by a joint normalisation. The stochastic bias is a per-cell likelihood, a tilted Negative Binomial or a Conway--Maxwell--Poisson distribution, and the noise correlation enters the mocks through a Gaussian copula. For AbacusSummit halos at $z=1.1$, on meshes of 15.6 and 3.9 \mpch, the mocks reproduce the power spectrum, the bispectrum and the noise spectrum within the cosmic variance, and the counts-in-cells cumulants within about $2\sigma$. With the $N$-body matter field the likelihood improves by $10^5$--$10^6$, while the summary statistics are unchanged and only the noise becomes white. Learned from a single reference simulation, mocks from the initial conditions of 25 and 189 simulations, the reference included, reproduce the scatter of single boxes and the covariance of the tested statistics, with mean statistics within a few per cent. The model serves mock production within the HOLI pipeline and provides the forward model for field-level inference.\vspace{1cm}\\\noindent{\small\itshape
Author affiliations are listed at the end of the manuscript.}}


\begin{document}
\maketitle
\flushbottom

\section{Introduction}

Galaxy surveys such as DESI \citep[][]{Levi2013,DESI2025}, Euclid \citep[][]{Amendola2016,Euclid2025} and PFS \citep[][]{Takada2014} measure the clustering of millions of tracers over volumes of tens of cubic gigaparsecs. Their analysis relies on mock catalogues: thousands of realisations of the tracer field that reproduce the statistics of the data, including their covariance, the survey geometry and the selection. High-fidelity simulations that resolve the halos hosting galaxies are too expensive for such numbers \citep[e.g.,][]{Garrison2018,Ishiyama2021}, and mock catalogues are therefore produced with fast approximate methods calibrated on a few reference simulations \citep[e.g.,][]{Kitaura2014,Kitaura2016b,Chuang2015,BalagueraAntolinez2019,BalagueraAntolinez2023,ColomaNadal2024,Kitaura2026holi}.

These methods share a structure: an approximate gravity solver evolves a set of initial conditions, and a bias model maps the evolved matter field to the tracers. Lagrangian perturbation theory \citep[LPT;][]{Zeldovich1970,Buchert1994,Bouchet1995,Bernardeau2002}, augmented with spherical collapse \citep[][]{Bernardeau1994,KitauraHess2013} or with a correction of the evolved field in a band of scales \citep[ridging;][]{KitauraSinigaglia2026}, provides the matter field at the cost of a few fast Fourier transforms. Since the first descriptions of tracers as biased peaks of the density field \citep[][]{Kaiser1984,Bardeen1986} and as a local nonlinear function of the matter density \citep[][]{FryGaztanaga1993,CenOstriker1993}, the bias relation has been extended to stochastic \citep[][]{DekelLahav1999,Matsubara1999,SomervilleEtal2001} and nonlocal formulations \citep[][]{Catelan1998,McDonald2006,McDonaldRoy2009,Chan2012,Baldauf2012}. Perturbative bias expansions \citep[][]{Assassi2014,Mirbabayi2015,Senatore2015,Desjacques2018} are well founded on large scales but, when truncated, yield non-positive densities and become unstable in the nonlinear regime of the cells of a mock. Recognising that nonlocal bias terms at different orders correspond to distinct morphological features of the cosmic web leads to a more stable framework \citep[][]{Kitaura2022}: a local, nonlinear and positive bias relation with thresholds \citep[][]{Kitaura2014,Kitaura2016b} in each cosmic-web region, together with a stochastic description beyond Poisson \citep[][]{Kitaura2014,Kitaura2016b,Ata2015,PellejeroIbanez2020}. A bias and a kernel between the matter field and the tracers learned from $N$-body simulations reproduce the tracer statistics in detail \citep[the BAM method;][]{BalagueraAntolinez2019,BalagueraAntolinez2020,BalagueraAntolinez2023}. The hierarchical cosmic-web bias model HICOBIAN \citep[][]{ColomaNadal2024} was made differentiable through a fuzzy cosmic-web classification and implemented for field-level inference in the \wonj code \citep[][]{Rossello2026}.

How the parameters of such a model are learned from the reference simulation is as important as the model itself. The usual practice is to tune them until the mock tracers reproduce a set of summary statistics of the reference. This leaves the statistics that were not used unconstrained, and lets the parameters absorb the errors of the gravity solver in ways that the chosen statistics do not reveal. When the initial conditions of the reference simulation are known, a stronger criterion is available: the model, evaluated at those initial conditions, has to predict the reference tracers cell by cell, and the likelihood of the reference tracer field given the model is a well-defined objective that uses all the information of the field. Learning the parameters by maximising this likelihood, and using the summary statistics only for validation, separates the calibration from its test. A model learned in this way is directly the forward model of field-level inference \citep[][]{KitauraEnsslin2008,Kitaura2013,JascheWandelt2013,Wang2013,Schmidt2019,Rossello2026}, which requires the same likelihood with free initial conditions; neural networks trained on the field offer a complementary route to its information, e.g. Bayesian neural networks with normalizing flows that infer cosmological parameters from the density field \citep[][]{GarciaFarieta2024}.

The likelihood, i.e. the stochastic part of the bias, then becomes a central part of the model, and three of its properties matter beyond the one-point distribution of the counts. First, the shape of the distribution per cell depends on the size of the cells: halo counts are overdispersed with respect to Poisson in large cells, where clustering within a cell dominates, and underdispersed in small ones, where halo exclusion dominates \citep[][]{Seljak2009,Hamaus2010,Baldauf2013}. Second, a likelihood that is a product over cells implies white noise, while the residuals of the halos around the expected counts of an approximate model are correlated from cell to cell. Third, with a soft classification of the cosmic web, the mean density of each region is not fixed by normalising each region separately.

Overdispersed tracers have been the easier case. The PATCHY code \citep[][]{Kitaura2014,Kitaura2016b}, an earlier method of this kind with a parametric bias and a Negative Binomial likelihood, reproduced the clustering of a halo catalogue including subhalos better than that of distinct halos only in the nIFTy comparison of mock catalogues \citep[][]{ChuangNifty2015}, and performed well for mass cuts with stronger clustering in the comparison of approximate methods of Blot et al.~\cite{Blot2019}. In both cases the counts are overdispersed with respect to Poisson, which a Gamma--Poisson mixture describes naturally. We therefore choose two cases at the two ends of the problem. On the fine mesh, the distinct halos are underdispersed at all scales, and no Gamma--Poisson mixture can describe them. On the coarse mesh, with a fast gravity solver, they are overdispersed within the cells, while their noise around the expected counts is sub-Poisson on large scales and super-Poisson towards the cells: the per-cell likelihood and the correlation of the noise have to describe this mix together, which is the harder exercise. Reproducing the power spectrum, the bispectrum and the counts-in-cells cumulants with such noise models, without giving up precision or accuracy, shows that the model can produce distinct halo populations accurately, which can then be populated with satellite galaxies by a method of the halo occupation distribution kind.

In this work we construct a forward model and a likelihood for the halo counts on a mesh, learn their parameters from AbacusSummit simulations \citep[][]{Maksimova2021,Garrison2021} at their own initial conditions, downsampled to the mesh, and test it with posterior predictive checks over the whole volume and in each class of the cosmic web, at two resolutions: 15.6 \mpch{} in a $(2\,h^{-1}\,{\rm Gpc})^3$ volume, the regime of BAO analyses, and 3.9 \mpch{} in $(0.5\,h^{-1}\,{\rm Gpc})^3$, where the halo counts are sparse and the gravity solver has to approach collapse. The errors of the posterior predictive checks combine the scatter of the model draws at fixed initial conditions with the cosmic variance measured from 25 and 1883 AbacusSummit simulations of the same volumes. The parameters are learned on a single simulation and applied unchanged to the others. The model serves two purposes. It is a generator of halo counts for given initial conditions, which within the HOLI mock pipeline \citep[][]{Kitaura2026holi} takes the matter field evolved on the light cone by \webon and places the tracers on the mesh; and it is the forward model and likelihood of field-level inference, which will be investigated with this method in future work. The \MAS mass-assignment scheme is described in Sect.~\ref{sec:gravity}.

The gravity solvers are taken from earlier work, and the focus of this paper is the bias and the likelihood. Redshift-space distortions are left to future work. In Sect.~\ref{sec:methods} we present the forward model, the likelihood and the calibration, in Sect.~\ref{sec:data} the data, in Sect.~\ref{sec:results} the tests at the true initial conditions, the bispectrum per environment, the role of the gravity solver and the covariance of the mocks, in Sect.~\ref{sec:discussion} the use of the model for mock production and inference, and in Sect.~\ref{sec:conclusions} our conclusions.

\section{Methods}
\label{sec:methods}

\subsection{Forward model at given initial conditions}
\label{sec:forward}

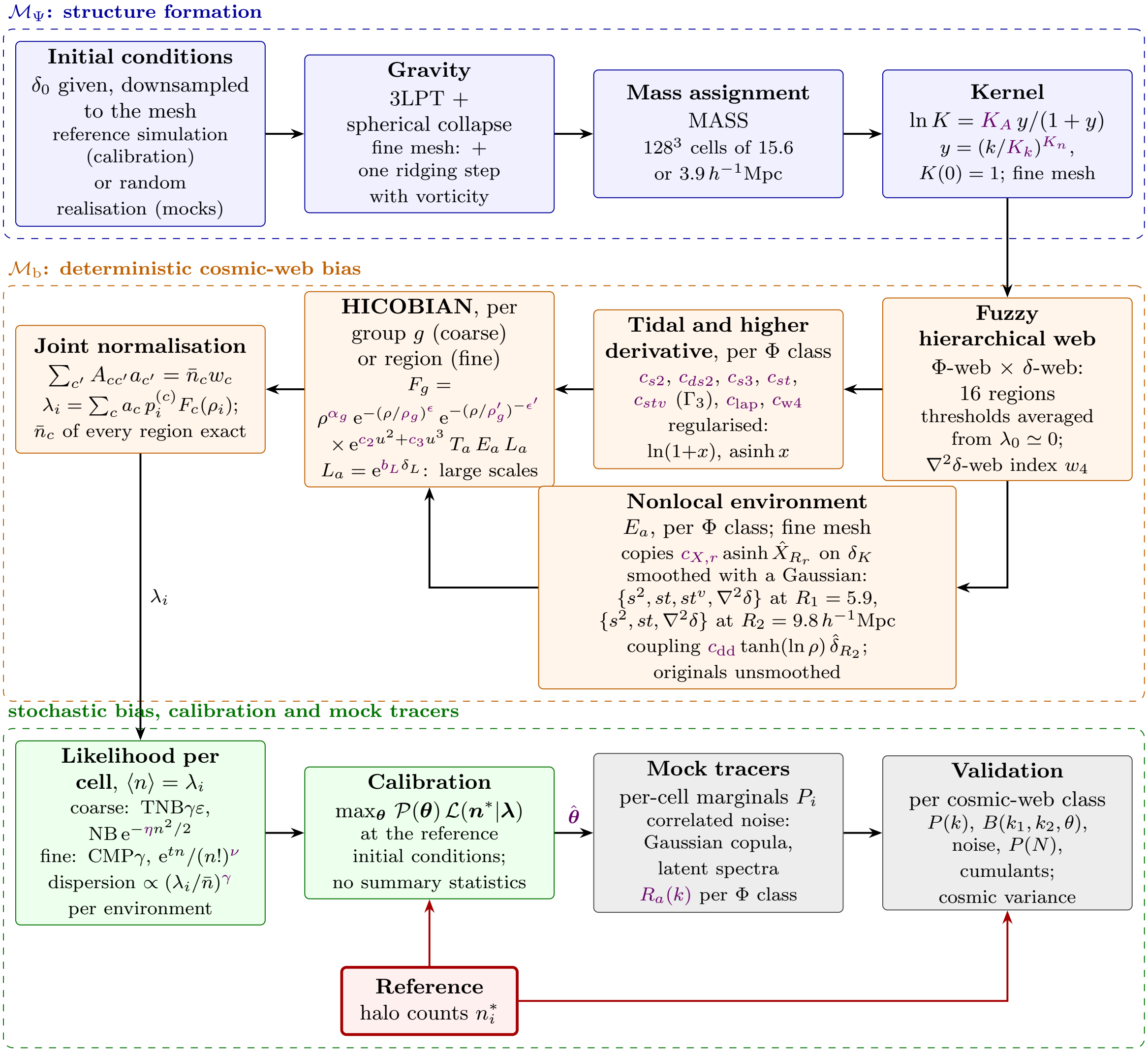
\begin{figure}[tbp]
\centering
\IfFileExists{fig_flowchart.tex}{\resizebox{\textwidth}{!}{
\begin{tikzpicture}[
  font=\footnotesize,
  >={Stealth[length=2mm]},
  box/.style={draw, rounded corners=2pt, align=center, text width=3.5cm, inner sep=3pt, minimum height=1.9cm, execute at begin node={\hyphenpenalty=10000\exhyphenpenalty=10000\medmuskip=4mu\thickmuskip=5mu}},
  grav/.style={box, draw=blue!60!black, fill=blue!6},
  bias/.style={box, draw=orange!75!black, fill=orange!8},
  like/.style={box, draw=green!45!black, fill=green!7},
  res/.style={box, draw=black!70, fill=black!7},
  data/.style={box, draw=red!65!black, fill=red!6, very thick, text width=2.4cm, minimum height=1.0cm},
  lane/.style={draw=#1, dashed, rounded corners=4pt, inner sep=5pt},
  lab/.style={font=\scriptsize\bfseries, anchor=south west, inner sep=2pt, yshift=1pt},
  flow/.style={->, thick},
  dflow/.style={->, thick, red!65!black},
  small/.style={font=\scriptsize},
]
\newcommand{\s}[1]{\textcolor{violet!80!black}{#1}} 
\def\dx{4.3}

\node[grav] (ic)   at (0,0)     {\textbf{Initial conditions}\\[1pt] $\delta_0$ given, downsampled to the mesh\\ {\scriptsize reference simulation (calibration)\\ or random realisation (mocks)}};
\node[grav] (lpt)  at (\dx,0)   {\textbf{Gravity}\\[1pt] 3LPT + spherical collapse\\ {\scriptsize fine mesh: + one ridging step\\ with vorticity}};
\node[grav] (mas)  at (2*\dx,0) {\textbf{Mass assignment}\\[1pt] \MAS\\ {\scriptsize $128^3$ cells of $15.6$ or $3.9\,h^{-1}$Mpc}};
\node[grav] (kern) at (3*\dx,0) {\textbf{Kernel}\\[1pt] $\ln K=\s{K_A}\,y/(1+y)$\\ {\scriptsize $y=(k/\s{K_k})^{\s{K_n}}$, $K(0)=1$; fine mesh}};
\foreach \a/\b in {ic/lpt, lpt/mas, mas/kern} \draw[flow] (\a) -- (\b);

\def\yb{-3.8}
\node[bias] (web)   at (3*\dx,\yb) {\textbf{Fuzzy hierarchical web}\\[1pt] $\Phi$-web $\times$ $\delta$-web: 16 regions\\ {\scriptsize thresholds averaged from $\lambda_0\simeq0$;\\ $\nabla^2\delta$-web index $w_4$}};
\node[bias] (tidal) at (2*\dx,\yb) {\textbf{Tidal and higher derivative}, per $\Phi$ class\\[1pt] {\scriptsize $\s{c_{s2}}$, $\s{c_{ds2}}$, $\s{c_{s3}}$, $\s{c_{st}}$, $\s{c_{stv}}$ ($\Gamma_3$), $\s{c_{\rm lap}}$, $\s{c_{\rm w4}}$\\ regularised: $\ln(1{+}x)$, ${\rm asinh}\,x$}};
\node[bias] (hico)  at (\dx,\yb)   {\textbf{HICOBIAN}, per group $g$ (coarse) or region (fine)\\[1pt] {\scriptsize $F_g=\rho^{\s{\alpha_g}}\,\e^{-(\rho/\s{\rho_g})^{\s\epsilon}}\,\e^{-(\rho/\s{\rho'_g})^{-\s{\epsilon'}}}$\\ $\times\,\e^{\s{c_2}u^2+\s{c_3}u^3}\,T_a\,E_a\,L_a$\\ $L_a=\e^{\s{b_L}\delta_L}$: large scales}};
\node[bias] (norm)  at (0,\yb)     {\textbf{Joint normalisation}\\[1pt] $\sum_{c'}A_{cc'}a_{c'}=\bar n_c w_c$\\ {\scriptsize $\lambda_i=\sum_c a_c\,p^{(c)}_i F_c(\rho_i)$;\\ $\bar n_c$ of every region exact}};
\def\yn{-6.75}
\node[bias, text width=6.0cm, minimum height=1.5cm] (nonl) at (2.1*\dx,\yn) {\textbf{Nonlocal environment} $E_a$, per $\Phi$ class; fine mesh\\[1pt] {\scriptsize copies $\s{c_{X,r}}\,{\rm asinh}\,\hat X_{R_r}$ on $\delta_K$ smoothed with a Gaussian:\\ $\{s^2, st, st^v, \nabla^2\delta\}$ at $R_1=5.9$, $\{s^2, st, \nabla^2\delta\}$ at $R_2=9.8\,h^{-1}$Mpc\\ coupling $\s{c_{\rm dd}}\tanh(\ln\rho)\,\hat\delta_{R_2}$; originals unsmoothed}};
\draw[flow] (kern) -- (web);
\foreach \a/\b in {web/tidal, tidal/hico, hico/norm} \draw[flow] (\a) -- (\b);
\draw[flow] (web.south) |- (nonl.east);
\draw[flow] (nonl.west) -| (hico.south);

\def\yl{-10.4}
\node[like]  (lik)  at (0,\yl)     {\textbf{Likelihood per cell}, $\langle n\rangle=\lambda_i$\\[1pt] {\scriptsize coarse: TNB$\gamma\varepsilon$, ${\rm NB}\,\e^{-\s{\eta}n^2/2}$\\ fine: CMP$\gamma$, $\e^{tn}/(n!)^{\s{\nu}}$\\ dispersion $\propto(\lambda_i/\bar n)^{\s{\gamma}}$ per environment}};
\node[like]  (cal)  at (\dx,\yl)   {\textbf{Calibration}\\[1pt] $\max_{\vect\theta}\,\mathcal P(\vect\theta)\,\mathcal L(\vect n^*|\vect\lambda)$\\ {\scriptsize at the reference initial conditions;\\ no summary statistics}};
\node[res]   (mock) at (2*\dx,\yl) {\textbf{Mock tracers}\\[1pt] per-cell marginals $P_i$\\ {\scriptsize correlated noise: Gaussian copula,\\ latent spectra $\s{R_a(k)}$ per $\Phi$ class}};
\node[res]   (ppc)  at (3*\dx,\yl) {\textbf{Validation}\\[1pt] per cosmic-web class\\ {\scriptsize $P(k)$, $B(k_1,k_2,\theta)$, noise, $P(N)$,\\ cumulants; cosmic variance}};
\node[data]  (data) at (\dx,\yl-2.5) {\textbf{Reference}\\ halo counts $n^*_i$};
\draw[flow] (norm) -- node[right, small] {$\lambda_i$} (lik);
\draw[flow] (lik) -- (cal);
\draw[flow] (cal) -- node[above, small] {\s{$\hat{\vect\theta}$}} (mock);
\draw[flow] (mock) -- (ppc);
\draw[dflow] (data) -- (cal);
\draw[dflow] (data.east) -| (ppc.south);

\begin{scope}[on background layer]
  \node[lane=blue!60!black, fit=(ic)(kern)] (L1) {};
  \node[lane=orange!75!black, fit=(norm)(web)(nonl)] (L2) {};
  \node[lane=green!45!black, fit=(lik)(ppc)(data)] (L3) {};
\end{scope}
\node[lab, text=blue!60!black]   at (L1.north west) {$\mathcal M_\Psi$: structure formation};
\node[lab, text=orange!75!black] at (L2.north west) {$\mathcal M_{\rm b}$: deterministic cosmic-web bias};
\node[lab, text=green!45!black]  at (L3.north west) {stochastic bias, calibration and mock tracers};
\end{tikzpicture}}}{\fbox{\parbox[c][4cm][c]{0.9\textwidth}{\centering\todo{fig\_flowchart.tex}}}}
\caption{The forward model at given initial conditions. Top: structure formation, from the initial conditions, downsampled to the mesh, to the gravity solver, the \MAS mass assignment and the kernel (Sects.~\ref{sec:gravity} and \ref{sec:kernel}). Middle: the deterministic cosmic-web bias, with the HICOBIAN relation per group, the tidal, $\Gamma_3$ and higher-derivative terms, the nonlocal environmental terms $E_a$ of the fine mesh (smoothed copies of the invariants and the density--environment coupling), the large-scale term and the joint normalisation of the regions (Sects.~\ref{sec:web}--\ref{sec:nonlocal}). Bottom: the likelihood per cell, the calibration at the initial conditions of the reference simulation, the mock tracers with correlated noise and their validation per cosmic-web class against the cosmic variance (Sects.~\ref{sec:stochastic}--\ref{sec:ppc}). Violet: parameters learned in the calibration.}
\label{fig:flowchart}
\end{figure}

We denote by $\vect{n}^*=\{n^*_i\}$ the tracer counts of a reference simulation on a cubic, comoving mesh of $N_{\rm c}=N^3$ cells of side $\Delta L=L/N$. The forward model
\begin{equation}
\mathcal{M}=\mathcal{M}_{\rm b}\circ\mathcal{M}_\Psi:\ (\vect{\delta}_0,\vect{\theta})\mapsto\vect{\lambda}
\label{eq:forward}
\end{equation}
maps the initial density contrast $\vect\delta_0$ and a set of parameters $\vect{\theta}$ to the expected tracer counts $\vect{\lambda}$ (Fig.~\ref{fig:flowchart}). $\mathcal{M}_\Psi$ evolves $\vect\delta_0$ into the matter density contrast $\vect{\delta}$ at the observed redshift and assigns it to the mesh (Sect.~\ref{sec:gravity}), and $\mathcal{M}_{\rm b}$ maps $\vect{\delta}$ to $\vect{\lambda}$ through the cosmic-web dependent bias model (Sects.~\ref{sec:kernel}--\ref{sec:expansion}). The tracers are then drawn from the likelihood, $\vect n\sim\mathcal L(\,\cdot\mid\vect\lambda,\vect p)$, which describes the stochastic bias cell by cell (Sect.~\ref{sec:stochastic}), with the correlation of the noise across cells of Sect.~\ref{sec:corrnoise}.

The initial conditions are given. For a mock catalogue they are a random realisation of the linear power spectrum,
\begin{equation}
\delta_0(\vect{k})=D_1\sqrt{\frac{P_{\rm lin}(k)}{V}}\;\nu(\vect{k})\,,\qquad \nu(\vect k)\sim\mathcal N(0,1)\,,
\label{eq:ics}
\end{equation}
with Hermitian symmetry, $P_{\rm lin}$ the linear power spectrum at $z=0$, $D_1$ the linear growth factor and $V=L^3$. For the calibration and the tests of this paper they are those of the reference simulation, Fourier-truncated to the mesh. In field-level inference they are inferred.

\subsection{Learning from a reference simulation}
\label{sec:learning}

In the production of mock catalogues \citep[e.g.,][]{Kitaura2014,Kitaura2016b,Chuang2015,BalagueraAntolinez2019,BalagueraAntolinez2023,ColomaNadal2024}, the parameters of the bias are tuned so that the mock tracers reproduce summary statistics of a reference simulation: the power spectrum, the bispectrum for some triangle configurations and the counts-in-cells distribution. Any imperfection of the gravity solver or of the bias model is absorbed by the effective parameters, which in some methods include a modification of the input power spectrum itself \citep[][]{Chuang2015}. In the HOLI mock strategy \citep[][]{Kitaura2026holi}, the matter field is evolved directly on the light cone with \webon, and the tracers are placed on the resolved mesh through the spectral hierarchy of the cosmic web \citep[][]{KitauraSinigaglia2026b} and the environment-dependent HICOBIAN relation.

We learn the parameters instead from the field-level likelihood of the reference tracers at the reference initial conditions,
\begin{equation}
\hat{\vect\theta}=\arg\max_{\vect\theta}\;\mathcal{P}(\vect{\theta})\,\mathcal{L}\big(\vect{n}^*\mid\vect{\lambda}(\vect\delta_0^{\rm ref},\vect\theta),\vect{p}\big)\,,
\label{eq:calib}
\end{equation}
with weak priors $\mathcal P(\vect\theta)$ on the parameters. The likelihood compares the model with the reference in every cell, so that it uses the information of the summary statistics and of everything else in the field, and it does not have to be told which statistics matter. The summary statistics are kept for validation (Sect.~\ref{sec:ppc}). This is the procedure of field-level inference with the initial conditions fixed to the truth.

\paragraph{A composite likelihood.} The likelihood is a product of per-cell distributions, whereas the residuals of the halos around the expected counts are correlated between cells (Sect.~\ref{sec:corrnoise}). In statistical terms Eq.~(\ref{eq:calib}) is therefore a marginal composite likelihood \citep[][]{Varin2011}, not the likelihood of the generative model with which the mock tracers are drawn, a Gaussian copula that keeps these marginals and adds the correlation of the noise. It uses the correspondence of the observed and predicted counts cell by cell, but not all the information of the joint field in the usual likelihood sense. Under appropriate assumptions on the marginal model and on the spatial dependence of the cells its maximum is a consistent estimate of the parameters of the expected counts and of the per-cell distributions \citep[][]{Varin2011}, but its curvature does not give their uncertainties, and the penalty per parameter with which we select the terms of the model, $\tfrac12\ln N_{\rm c}$, is a descriptive threshold, not formal evidence: it is not the Bayesian information criterion of the joint distribution, which for dependent cells would have to be computed with the effective number of independent data \citep[][]{Varin2011}. We present the model accordingly as a generative model calibrated with a composite likelihood, and we restrict its claims to mock production and to the forward model at given initial conditions. A field-level inference with free initial conditions requires the correlation of the noise in the likelihood (Sect.~\ref{sec:discussion}).

\paragraph{Parameters and generalisation.} The complexity of the model follows the resolution. A mesh samples all the directions up to its Nyquist wavenumber, $k_{\rm Ny}=\pi/\Delta L$, the radius of the largest sphere inside the Fourier cube, and the diagonals up to the corner of the cube, $\sqrt3\,k_{\rm Ny}$: 0.20 and 0.35 \hmpc{} on the coarse mesh, and 0.80 and 1.39 \hmpc{} on the fine one. On the coarse mesh, whose cells are in the mildly nonlinear regime, the bias is much simpler: its parameters are shared by seven groups of regions, it needs neither the kernel nor the nonlocal environmental terms, and it has 72 parameters, all of them free and all of them moved by the calibration: 53 for the expected counts ($\alpha$, $\rho_c$ and $\rho'_c$ of the seven groups; the global $c_2$, $c_3$, $\epsilon$ and $\epsilon'$; and $b_L$ and the six tidal and higher-derivative coefficients of each $\Phi$ class) and 19 for the per-cell distribution ($\beta$ per group and $\gamma$, $\eta$ and $\varepsilon$ per $\Phi$ class), to which the draws of the knots add the two numbers of their lognormal mixture (Sect.~\ref{sec:stochastic}). The fine mesh reaches $k\simeq1$ \hmpc, where the exclusion and the extent of the halos and their environment on scales of a few cells matter, and its final model has 168 parameters, all of them free and all of them moved by the calibration: 132 for the expected counts (3 of the kernel; 69 of the response to the density in each region of the web, including the large-scale and the two-web terms; 28 of the tidal and higher-derivative terms at the scale of the cell; and 32 of the same terms and the density coupling on the smoothed field, i.e. the environment) and 36 for the per-cell distribution (the dispersion $\nu$ per region, its density dependence $\gamma$ per class and the dual-web modulation of $\nu$), learned from the $128^3\simeq2.1\times10^6$ cells of a single simulation, i.e. about $1.2\times10^4$ cells per parameter; neighbouring cells are correlated, but even the number of independent Fourier modes resolved by the bias exceeds the number of parameters by orders of magnitude. The likelihood also selects between the terms of the model: a term is retained if it improves $\ln\mathcal L$ by more than the heuristic penalty of its parameters (see the next paragraph), $\tfrac12\ln N_{\rm c}\simeq7.3$ per parameter on $128^3$ cells, and improves or does not degrade the posterior predictive checks. The decisive test of generalisation is that the parameters learned on one simulation are applied unchanged to the initial conditions of every other simulation of the ensemble: the ensemble means and the covariance matrices of Sect.~\ref{sec:cov} are predictions of the model for boxes that did not enter the calibration.

\subsection{Gravity solver and mass assignment}
\label{sec:gravity}

The matter field is computed with third-order Lagrangian perturbation theory \citep[3LPT;][]{Buchert1994,Bouchet1995,Catelan1995}, including the transverse third-order term, with all products of fields computed without aliasing and truncated to the Fourier modes of the mesh. We augment it with spherical collapse on small scales \citep[ALPT;][]{KitauraHess2013}, below $R_s=10$ \mpch{} on the coarse mesh and 2 \mpch{} on the fine mesh, where we add one ridging step with its solenoidal (vorticity) correction \citep[][]{KitauraSinigaglia2026}. The evolved particles are assigned to the mesh with the \MAS scheme. We denote the two solvers A3LPT-\MAS and rA3LPT-\MAS. The construction of ALPT and of ridging and their tests against the $N$-body matter field are presented in those papers; here they enter as given, and the bias and the likelihood are learned for each. What limits the matter field in this setting is the resolution, not the solver: the displacements are computed from the initial conditions downsampled to the mesh, with one particle per cell of 15.6 or 3.9 \mpch, and they lack the structure below the mesh, which the $N$-body field of the reference resolves with $54^3$ and $13.5^3$ particles per cell. At these resolutions a more accurate solver does not do better than an approximate one: particle-mesh solvers run on the same mesh gave worse results than the LPT-based solvers, and none of the refinements of the latter that we tried improved the likelihood or the summary statistics appreciably (Sect.~\ref{sec:dmres}). At higher resolution an accurate solver is of course superior. The deterministic errors of the matter field, those of the solver and above all the missing structure below the mesh, are what the bias and the stochastic model absorb, and Sect.~\ref{sec:dmres} quantifies them by replacing the matter field of the solver with that of the simulation.

\paragraph{Mass assignment (\MAS).} The displacements are computed on the Lagrangian lattice of the mesh, $128^3$ particles, from the initial conditions downsampled to the mesh: the solver has no information below the scale of the cells, whereas the $N$-body matter field of the reference results from $6912^3$ particles in the base boxes and $1728^3$ in the small ones, i.e. $54^3$ and $13.5^3$ particles per cell of our meshes. A cloud-in-cell assignment of the $128^3$ particles has two errors at this resolution: the aliasing of the power above the Nyquist frequency, which at these resolutions is large since the LPT field has its full nonlinear power on the scale of the cells, and the discreteness of a lattice that samples the evolved field on the scale of the cells only coarsely. Both are deterministic, enter the density, the tidal invariants and the cosmic-web classification on which the bias acts, and cannot be described by the bias. \MAS samples the displacement field on $s^3$ sub-lattices, shifted by $\Delta\vect q=(i,j,k)\,\Delta L/s$ with $i,j,k=0,\dots,s-1$, and evaluates it there by Fourier interpolation, i.e. multiplying its Fourier modes by the phase $\e^{i\vect k\cdot\Delta\vect q}$, which is exact for the band-limited displacement of the mesh. The particles of each sub-lattice, at $\vect x=\vect q+\Delta\vect q+\vect\Psi(\vect q+\Delta\vect q)$, are assigned to the mesh as cubes of side $\Delta L/s$, and the density contrasts of the $s^3$ sub-lattices are averaged. With $s=4$, i.e. 64 particles per cell, the deposit is the mass of the evolved sub-particles inside each cell: the cell average of the density, the window of the nearest-grid-point counts of the halos and of the $N$-body matter field. The interpolation adds no information below the mesh, but it samples the evolved field densely and removes the discreteness of the assignment and most of its aliasing, at the cost of $s^3$ assignments per evaluation, with exact gradients.

\subsection{Kernel between the matter field and the tracers}
\label{sec:kernel}

The halo finder, the halo exclusion and the Lagrangian extent of the halos act as a filter between the matter field and the tracers that no first-principles calculation provides \citep[][]{BalagueraAntolinez2019,BalagueraAntolinez2023}. It can be represented by an isotropic kernel with $K(0)=1$,
\begin{equation}
\delta_K(\vect k)=K(k)\,\delta(\vect k)\,,\qquad \ln K(k)=K_A\,\frac{y}{1+y}\,,\qquad y=\left(\frac{k}{K_k}\right)^{K_n}\,,
\label{eq:kernel}
\end{equation}
a smooth form of the kernel of the BAM method \citep[][]{BalagueraAntolinez2019,BalagueraAntolinez2020,BalagueraAntolinez2023}, with the amplitude $K_A$ of the change between large and small scales, the transition scale $K_k$ and the steepness $K_n$. Its expansion starts as $1+K_A(k/K_k)^{K_n}$; for $K_n=2$ or 4 this is the higher-derivative operator $\nabla^2\delta$ or $\nabla^4\delta$ of the EFT, but $K_n$ is free, and for a non-even value the kernel is not an analytic expansion in $k^2$: it is an effective description of the filter at the scale of the cells, not an operator of the EFT, and $K(0)=1$ leaves the amplitude of the largest scales untouched. On the fine mesh it improves $\ln\mathcal L$ by 671 and is part of the model; on the coarse mesh it is not needed, $K=1$. The bias acts on $\rho=1+\delta_K$ in the following.

\subsection{Hierarchical fuzzy cosmic web}
\label{sec:web}

Halo formation depends on the environment, not only on the local density: collapse is anisotropic and governed by the tidal field, and the same density has a different meaning in a void, a sheet, a filament or a knot \citep[][]{Hahn2007,Kitaura2022}. The description of the cosmic web through the eigenvalues of a shear tensor goes back to Bond, Kofman \& Pogosyan~\cite{BondKofmanPogosyan1996}, with roots in the eigenvalues of the deformation tensor of Zel'dovich~\cite{Zeldovich1970}; classifications by the number of eigenvalues above a threshold were implemented on the tidal tensor \citep[][]{Hahn2007,ForeroRomero2009} and on the velocity shear \citep[][]{Hoffman2012}. Following HICOBIAN \citep[][]{ColomaNadal2024}, we classify each cell with two tensors,
\begin{equation}
T^{\Phi}_{jk}=\partial_j\partial_k\Phi\,,\quad\nabla^2\Phi=\delta_K\,,\qquad T^{\delta}_{jk}=-\partial_j\partial_k\delta_K\,,
\label{eq:tensors}
\end{equation}
computed from the field without the modes $|\vect k|<0.015$ \hmpc{}, so that the classification records the local configuration rather than the position within the largest modes. The $\Phi$-web describes the long-range tidal environment, and the $\delta$-web the short-range curvature of the density field. For each tensor, the number of eigenvalues $\lambda_1\ge\lambda_2\ge\lambda_3$ above a threshold $\lambda_{\rm th}$ classifies a cell as void, sheet, filament or knot.

The threshold itself is not known, and a sharp classification would introduce discontinuities in the likelihood. Following Rossell\'o et al.~\cite{Rossello2026}, we use a fuzzy classification, and in addition we average it over a range of thresholds, $\lambda_{\rm th}\in[\lambda_0,\lambda_0+\Delta\lambda]$, as introduced for the hierarchical web classification of brain morphology by Kitaura et al.~\cite{Kitaura2026brain}. The average has the closed form of a continuous web index,
\begin{equation}
w=\sum_{j=1}^{3}{\rm clip}\!\left(\frac{\lambda_j-\lambda_0}{\Delta\lambda},0,1\right)\in[0,3]\,,
\label{eq:webindex}
\end{equation}
which counts the collapsing axes continuously, and the memberships of the four classes $a=0,\dots,3$ are its linear interpolation weights,
\begin{equation}
p^{(a)}=\max\left(0,1-|w-a|\right),\qquad\sum_a p^{(a)}=1\,.
\label{eq:hat}
\end{equation}
We start the average just below zero, at $\lambda_0=-0.05$ for both tensors, and use the ranges $\Delta\lambda=0.35$ for the $\Phi$-web and 0.27 for the $\delta$-web. The hierarchical classification has the 16 regions $c=4a_\Phi+a_\delta$, with memberships $p^{(c)}_i=p^{(a_\Phi)}_{\Phi,i}\,p^{(a_\delta)}_{\delta,i}$, which are differentiable in $\delta$ almost everywhere, and $\sum_cp^{(c)}_i=1$ in every cell. The $\Phi$-web of the bias assigns 19, 49, 27 and 5\% of the cells (membership-weighted) to voids, sheets, filaments and knots on the coarse mesh and 33, 47, 18 and 3\% on the fine mesh.

\paragraph{Higher-derivative web.} The $\Phi$-web and the $\delta$-web classify the Hessians of $\nabla^{-2}\delta$ and of $\delta$, i.e. the fields weighted with $k^{-2}$ and $k^0$. We add the next level of this hierarchy \citep[][]{KitauraSinigaglia2026b}, the Hessian of $\nabla^2\delta_K$, i.e. the field weighted with $k^2$. Its threshold-averaged web index $w_4\in[0,3]$, Eq.~(\ref{eq:webindex}) with $\lambda_0=0$ and $\Delta\lambda$ equal to the 98th percentile of the largest eigenvalue divided by 2.7, counts how many axes of the $k^2$-weighted field collapse, not how strongly, and enters the bias as a continuous modulator (Sect.~\ref{sec:tidal}) rather than as a further level of regions; the amplitude is carried by the $\nabla^2\delta$ term: it is the anisotropic counterpart of the higher-derivative operators $\nabla^2\delta$ and $\nabla^4\delta$ of the EFT.

\subsection{Deterministic bias relation}
\label{sec:hicobian}

The relation of each region follows HICOBIAN \citep[][]{Kitaura2014,Kitaura2016b,ColomaNadal2024,Rossello2026},
\begin{equation}
F_c(\rho)=\rho^{\,\alpha_c}\,
\exp\!\left[-\left(\frac{\rho}{\rho_c}\right)^{\epsilon}\right]
\exp\!\left[-\left(\frac{\rho}{\rho'_c}\right)^{-\epsilon'}\right]\e^{\,c_{2}u^2+c_{3}u^3}\;T_{a(c)}\,E_{a(c)}\,L_{a(c)}\,,
\label{eq:local_bias}
\end{equation}
with $u=3\tanh[(\ln\rho)/3]$, where $T_a$ is the tidal factor of Sect.~\ref{sec:tidal}, $E_a$ the factor of the nonlocal environment of Sect.~\ref{sec:nonlocal} and $L_a$ the large-scale factor of Sect.~\ref{sec:twoscale}, with coefficients per $\Phi$ class $a$. The power law \citep[][]{CenOstriker1993} describes the mean tracer density over the whole range of cell densities with a single slope, where a perturbative expansion would require many orders. The first exponential factor represents a saturation at high density due to halo exclusion \citep[][]{Baldauf2013,ColomaNadal2024}; the second suppresses tracers in the most underdense cells, a formation threshold \citep[][]{Kaiser1984,Kitaura2014,Kitaura2016b,Neyrinck2014}. The positions of the thresholds, $\rho_c$ and $\rho'_c$, are free in every group, and their steepnesses, $\epsilon$ and $\epsilon'$, are global.

\paragraph{Second- and third-order local bias.} A power law ties all orders of the local bias to its slope: $b_1=\alpha$, $b_2=\alpha(\alpha-1)$, $b_3=\alpha(\alpha-1)(\alpha-2)$. The factor $\exp(c_2u^2+c_3u^3)$ frees the second- and third-order local bias: for small fluctuations $u\simeq\ln\rho\simeq\delta$, so that $c_2$ and $c_3$ shift $b_2$ and $b_3$ independently of $b_1$, by $2c_2$ and $6[c_3+(b_1-1)c_2]$ to third order, the latter including the cross-term with the linear bias $b_1=\alpha$. This is the freedom that a bias expansion in $\delta$, $\delta^2$ and $\delta^3$ provides \citep[][]{FryGaztanaga1993,Desjacques2018}, written so that the expected counts stay positive: the bound $|u|<3$ keeps the factor finite in empty and in very dense cells. The two coefficients are global. Learned per region, the cubic coefficient of the dense filaments of the fine mesh became positive and unconstrained at densities that the reference box does not reach, and a few mocks of other boxes developed cells with tens to hundreds of expected halos; with global coefficients this does not occur: in the 189 mocks of the final model the largest count drawn in any cell is 24 halos, against 22 in the simulations, and the median over the boxes of the largest count is 14 in both.

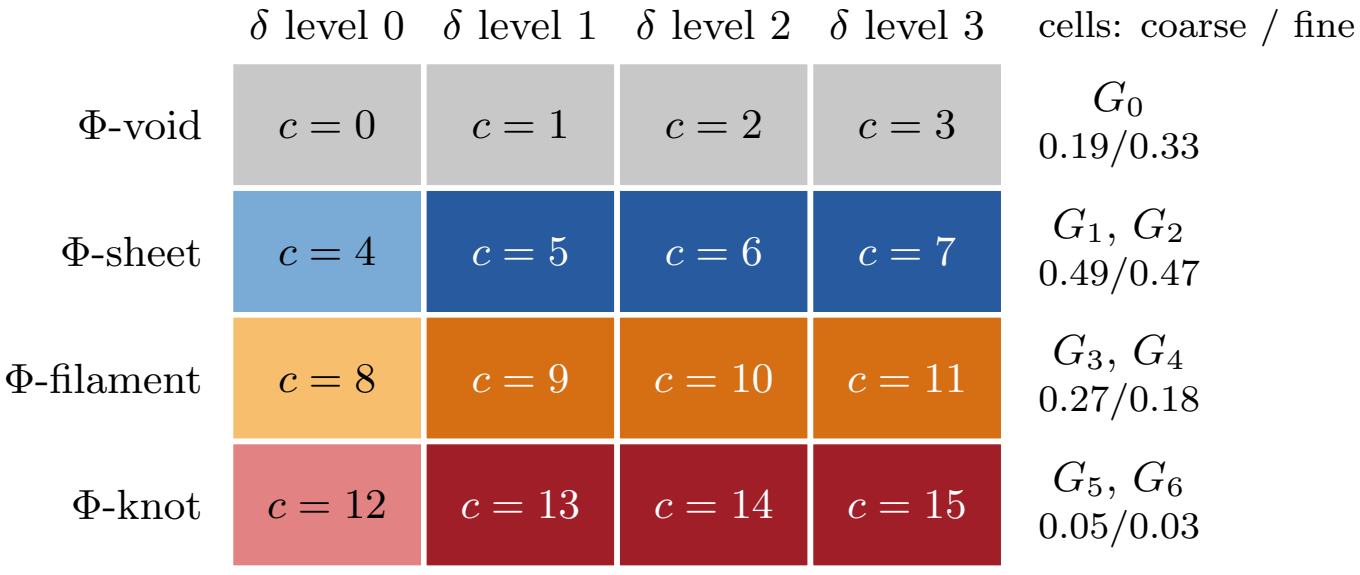
\begin{figure}[tbp]
\centering
\IfFileExists{fig_groups.tex}{\resizebox{0.6\textwidth}{!}{
\begin{tikzpicture}[
  font=\footnotesize,
  cell/.style={draw=white, line width=1.2pt, minimum width=1.45cm, minimum height=0.95cm, align=center, inner sep=1pt},
  lab/.style={font=\footnotesize, align=center},
]
\definecolor{g0}{RGB}{200,200,200}
\definecolor{h1}{RGB}{122,170,214}
\definecolor{h2}{RGB}{40,90,160}
\definecolor{h3}{RGB}{247,190,110}
\definecolor{h4}{RGB}{214,110,20}
\definecolor{h5}{RGB}{226,130,130}
\definecolor{h6}{RGB}{160,30,40}
\def\w{1.45}\def\h{0.95}
\foreach \r/\name in {0/void, 1/sheet, 2/filament, 3/knot}
  \node[lab, anchor=east] at (-0.8,-\r*\h) {$\Phi$-\name};
\foreach \c in {0,1,2,3}
  \node[lab] at (\c*\w,0.75) {$\delta$ level \c};
\foreach \r/\c/\g/\t in {
  0/0/g0/black, 0/1/g0/black, 0/2/g0/black, 0/3/g0/black,
  1/0/h1/black, 1/1/h2/white, 1/2/h2/white, 1/3/h2/white,
  2/0/h3/black, 2/1/h4/white, 2/2/h4/white, 2/3/h4/white,
  3/0/h5/black, 3/1/h6/white, 3/2/h6/white, 3/3/h6/white}
  \node[cell, fill=\g, text=\t] at (\c*\w,-\r*\h) {\pgfmathtruncatemacro{\cc}{4*\r+\c}$c=\cc$};
\node[lab, anchor=south west] at (3*\w+0.85,0.45) {\scriptsize cells: coarse / fine};
\foreach \r/\a/\b in {0/{G_0}/{\fracA}, 1/{G_1,\,G_2}/{\fracB}, 2/{G_3,\,G_4}/{\fracC}, 3/{G_5,\,G_6}/{\fracD}}
  \node[lab, anchor=west] at (3*\w+0.85,-\r*\h) {$\a$\\[-1pt]{\scriptsize \b}};
\end{tikzpicture}}}{\fbox{\parbox[c][3cm][c]{0.54\textwidth}{\centering\todo{fig\_groups.tex}}}}
\caption{The 16 regions $c=4a_\Phi+a_\delta$ of the two-level cosmic web (rows: $\Phi$ class; columns: $\delta$ level) and the seven groups that share their parameters on the coarse mesh (colours): the $\Phi$-voids, and the bulk ($\delta$ level 0) and the dense core ($\delta$ levels 1--3) of each of the other $\Phi$ classes. On the fine mesh every region has its own parameters. Right: fraction of the cells in each $\Phi$ class (membership-weighted), coarse and fine mesh.}
\label{fig:groups}
\end{figure}

\paragraph{Groups.} Most of the 16 regions are sparsely populated: within each $\Phi$ class the $\delta$ level 0 contains most cells, while the levels 1--3 together contain a few per cent. We therefore tie the per-region parameters by a fixed map from the 16 regions to $G=7$ groups: the $\Phi$-voids form one group, and the sheets, filaments and knots are each split into the bulk ($\delta$ level 0) and the dense core ($\delta$ levels 1--3) (Fig.~\ref{fig:groups}),
\begin{equation}
g(c)=\begin{cases}0\,, & a_\Phi=0\,,\\ 2a_\Phi-1+\min(a_\delta,1)\,, & a_\Phi\ge1\,,\end{cases}\qquad \theta_c=\theta_{g(c)}\,,
\label{eq:groups}
\end{equation}
for $\theta\in\{\alpha,\rho,\rho',\beta\}$; the classification and the memberships are unchanged. This grouping is used on the coarse mesh. On the fine mesh each of the 16 regions has its own $\alpha_c$, $\rho_c$ and $\rho'_c$, as well as its own dispersion $\nu_c$ of the per-cell likelihood (Sect.~\ref{sec:stochastic}); the fitted values differ between the bulk and the dense core of every $\Phi$ class and between the $\delta$ levels of the dense core, e.g. $\alpha_c$ ranges from 1.15 to 2.92.

\subsection{Normalisation of the regions}
\label{sec:norm}

Each region applies its complete relation, and the expected counts are the mixture
\begin{equation}
\lambda_i=\sum_{c}a_c\,p^{(c)}_i\,F_c(\rho_i)\,,
\label{eq:mixing}
\end{equation}
with one amplitude $a_c$ per region. The amplitudes set the mean density of each region. In mock making and at the true initial conditions the mean densities are those of the reference, and we fix them to the data rather than fitting them: the observed mean of region $c$ is $\bar n_c=w_c^{-1}\sum_ip^{(c)}_i\,n^*_i$, with $w_c=\sum_ip^{(c)}_i$, and we require of the model that
\begin{equation}
\sum_ip^{(c)}_i\,\lambda_i=\bar n_c\,w_c\qquad\text{for every region }c\,.
\label{eq:normcond}
\end{equation}
With hard memberships, Eq.~(\ref{eq:normcond}) is solved by normalising each region by its own mean, $a_c=\bar n_c/\langle F_c\rangle_c$, as in HICOBIAN \citep[][]{ColomaNadal2024}. With soft memberships it is not: inserting Eq.~(\ref{eq:mixing}) into Eq.~(\ref{eq:normcond}) gives
\begin{equation}
\sum_{c'}A_{cc'}\,a_{c'}=\bar n_c\,w_c\,,\qquad A_{cc'}=\sum_ip^{(c)}_i\,p^{(c')}_i\,F_{c'}(\rho_i)\,,
\label{eq:normsys}
\end{equation}
in which the mean of region $c$ receives the expected counts of every region that overlaps with it. With the separate normalisation, the error of region $c$ is
\begin{equation}
\sum_ip^{(c)}_i\lambda_i-\bar n_c\,w_c=\sum_{c'\neq c}\sum_ip^{(c)}_ip^{(c')}_i\left[a_{c'}F_{c'}(\rho_i)-a_cF_c(\rho_i)\right],
\label{eq:normerr}
\end{equation}
the expected counts that leak into region $c$ from its neighbours minus those that leak out of it. The error is antisymmetric, so that the total of the box is exact, but a region next to a denser one is too dense and the denser one too empty. We solve Eq.~(\ref{eq:normsys}) for the amplitudes at every evaluation of the forward model. The $16\times16$ matrix $A$ is dominated by its diagonal, since the regions overlap only in the cells near their boundaries, and the solution is differentiable through the linear solve. Diagonal dominance does not by itself guarantee positive amplitudes, and positivity is not enforced; the expected counts are bounded below by $10^{-6}\langle\lambda\rangle$. On the coarse mesh all amplitudes are positive. On the fine mesh the amplitude of the bulk of the $\Phi$-voids is slightly negative, $-0.23$, while those of the other regions range from 0.13 to $8\times10^2$: the overlapping regions supply more than the mean density of that region, and the solve compensates. The bound is reached in 0.9\% of the cells, which contain no halos in the reference box, and the 24\% of the cells with $\lambda<10^{-3}$ contain 128 halos against 125.8 expected. After the bound, the membership-weighted mean counts of the expected counts in the four $\Phi$ classes at the reference initial conditions differ from those of the halos by at most $3.5\times10^{-4}$ in relative terms on the fine mesh and $5\times10^{-5}$ on the coarse mesh, and the total by $2\times10^{-5}$ and $4\times10^{-5}$: the normalisation is exact to this precision rather than mathematically. The 16 regions are not evaluated separately, since the stored expected counts carry the memberships of the four $\Phi$ classes only, and in the mocks of other boxes the unclipped expected counts are not stored; there the bound is reached in 0.65--1.23\% of the cells (median 0.92\% over the 189 mocks), as at the reference, so that we expect errors of the same size. It reduces to the separate normalisation for hard memberships, and the linear solve fixes the mean density of every region exactly (Sect.~\ref{sec:ladder}), before the lower bound on the expected counts discussed below.

In a mock from other initial conditions the mean densities are not those of the reference. Fixing them to the reference would remove from every mock the variation of the counts per environment from one realisation to another, which in the simulations follows the matter field of each box. The target of each region follows instead the realisation,
\begin{equation}
\bar n_c\;\to\;\bar n_c\,\frac{\langle F_c\rangle_c}{\langle F_c\rangle_c^{\rm ref}}\,,\qquad \langle F_c\rangle_c=w_c^{-1}\sum_ip^{(c)}_i\,F_c(\rho_i)\,,
\label{eq:normresp}
\end{equation}
with $\langle F_c\rangle_c^{\rm ref}$ the mean of the relation of region $c$ in the reference box: a region receives as many more tracers as its relation predicts from its matter field. At the initial conditions of the reference both coincide, and no parameter is added. The mock of a new box uses only the mean densities $\bar n_c$ of the reference halos, the relation learned on the reference and the matter field of the new box: no statistic of the halos of the new box enters, except that the total number of halos of each mock is set to that of its box (Sect.~\ref{sec:cov}), as the samples are defined at fixed number density. We use it for the mocks of the fine mesh; the mocks of the coarse mesh fix the mean densities to those of the reference, a difference that 25 boxes cannot resolve (Sect.~\ref{sec:cov}).

\subsection{Large-scale linear bias}
\label{sec:twoscale}

The relation of Eq.~(\ref{eq:local_bias}) acts on the density of each cell, and its parameters are set by the bulk of the cells, i.e. by the small scales. Its response to the long modes is then a by-product of the small-scale relation, and the per-cell likelihood constrains it only weakly. We decouple the response to the long modes with a factor
\begin{equation}
L_a=\exp\!\big(b_L^{(a)}\,\delta_L\big)\,,\qquad \delta_L(\vect k)=\e^{-k^2R_L^2/2}\,\delta(\vect k)\,,
\label{eq:twoscale}
\end{equation}
with one coefficient per $\Phi$ class on the coarse mesh and a single one on the fine mesh, and $R_L=30$ \mpch{} on the coarse mesh and 20 \mpch{} on the fine one. To first order the factor adds $b_L^{(a)}W_{R_L}(k)$ to the linear bias of the $\Phi$ class $a$, a scale-dependent linear bias that tends to $b_1+b_L$ on scales larger than $R_L$ and to $b_1$ on the scale of the cells. Since $L_a$ enters $F_c$, the joint normalisation keeps the mean density of every region fixed, and $b_L$ changes only how the expected counts follow the long modes. A very similar large-scale bias term was introduced by Kitaura et al.~\cite{Kitaura2021}.

\subsection{Regularised tidal bias}
\label{sec:tidal}

Gravitational evolution generates nonlocal bias even from a local Lagrangian bias: the tidal shear at second order, and $\delta s^2$, $s^3$ and $\Gamma_3$ at third order \citep[][]{Catelan1998,McDonaldRoy2009,Chan2012,Baldauf2012,Saito2014}. With the traceless tidal tensor of the field,
\begin{equation}
s_{jk}=\left(\frac{\partial_j\partial_k}{\nabla^2}-\frac{1}{3}\delta^{\rm K}_{jk}\right)\delta_K\,,\quad
\hat s^2=\frac{s_{jk}s_{jk}}{\langle s^2\rangle}\,,\quad
\hat s^3=\frac{3\det s}{\langle s^2\rangle^{3/2}}\,,
\end{equation}
we write the tidal factor as
\begin{equation}
\begin{split}
\ln T_a={}&c_{s2}^{(a)}\ln(1+\hat s^2)+c_{ds2}^{(a)}\tanh(\ln\rho)\ln(1+\hat s^2)+c_{s3}^{(a)}\,{\rm asinh}\,\hat s^3\\
&+c_{st}^{(a)}\,{\rm asinh}\,\big(\hat s_{jk}\hat t_{jk}\big)+c_{stv}^{(a)}\,{\rm asinh}\,\big(\hat s_{jk}\hat t^{\,v}_{jk}\big)\\
&+c_{\rm lap}^{(a)}\,{\rm asinh}\,\widehat{\nabla^2\delta}+c_{\rm w4}^{(a)}\left(w_4-\langle w_4\rangle\right),
\end{split}
\label{eq:tidal}
\end{equation}
with $\widehat{\nabla^2\delta}=\nabla^2\delta_K/\langle(\nabla^2\delta_K)^2\rangle^{1/2}$ and one set of coefficients per $\Phi$ class $a$, shared by the bulk and the dense core of that class. The two terms in $\hat s_{jk}\hat t_{jk}$ are the $\Gamma_3$ operator in the form of McDonald \& Roy~\cite{McDonaldRoy2009}, $s_{jk}t_{jk}/\langle s^2\rangle^{1/2}\langle t^2\rangle^{1/2}$, with $t_{jk}=(\partial_j\partial_k/\nabla^2-\delta^{\rm K}_{jk}/3)\,\eta$ the traceless tidal tensor of $\eta=\theta-\delta$, the difference between the velocity divergence and the density, which vanishes in linear theory \citep[][]{BondKofmanPogosyan1996,Kitaura2012vel}. In the first, $\eta=s^2/2-\delta^2/3$ is its second-order expression in terms of the density field \citep[][eq.~20]{McDonaldRoy2009}; in the second, $\eta^v=\theta-\delta$ is computed from the displacement of the gravity solver, with the velocity approximated as $\vect\Psi_1+2(\vect\Psi-\vect\Psi_1)$ in units of $fH$, following \webon \citep[][]{Kitaura2026holi}, where $\vect\Psi$ is the displacement of the solver and $\vect\Psi_1$ that of first-order LPT from the same initial conditions, smoothed over 2 \mpch. The first is the perturbative $\Gamma_3$; the second contains everything that the solver adds beyond second order. On the coarse mesh the first improves $\ln\mathcal L$ by 406 for four parameters (Sect.~\ref{sec:ladder}); on the fine mesh both are part of the model. The $\nabla^2\delta$ term is the leading higher-derivative operator of the bias expansion, with a coefficient of either sign, and the last term is its anisotropic, next-order counterpart, centred so that it does not change the mean. An $s^2$ term was first added to the PATCHY bias model by Autefage~\cite{Autefage2015} and further investigated in Pellejero-Ib\'a\~nez et al.~\cite{PellejeroIbanez2020}. As for the classification, the tidal tensor is computed without the modes $|\vect k|<0.015$ \hmpc: on the fine mesh these are the fundamental modes of the box, for which a single reference box provides a few modes, dominated by its cosmic variance; removing them keeps the shear operators local, and the response to the largest modes is carried by the large-scale term $b_L$ and the smoothed density of Sect.~\ref{sec:nonlocal}, which keep all the modes. On the coarse mesh the cut removes only the modes with $|\vect k|<2.4\,k_{\rm f}$.

These terms and the cosmic-web classification rely on the same tidal tensor but carry different information \citep[see also][]{Kitaura2022}. The cosmic web is a non-perturbative, binned description: it records the topology of collapse and assigns to each region its own nonlinear relation. The tidal terms describe the continuous response to the amplitude and shape of the shear within a region; in particular, $s^3$ distinguishes prolate from oblate shear. The regularised forms coincide with the perturbative ones for small arguments but grow only logarithmically, so that rare cells with extreme shear cannot dominate the likelihood. Appendix~\ref{app:reg} gives their expansions and their behaviour for large arguments.

\subsection{Nonlocal environment: smoothed copies and density--environment coupling}
\label{sec:nonlocal}

The terms of Eq.~(\ref{eq:tidal}) are evaluated in each cell on the field at the resolution of the mesh. They describe the shear and the curvature of the cell itself, but not those of its surroundings, and a halo responds to both: its formation depends on the tidal field and on the density averaged over its Lagrangian patch and over the region into which it falls. On the fine mesh, where a cell of 3.9 \mpch{} is smaller than these scales, we add to the tidal factor the same invariants computed on the field smoothed with a Gaussian of radius $R$, as copies next to the unsmoothed terms rather than instead of them, and a coupling between the density of the cell and the smoothed density of its environment,
\begin{equation}
\ln E_a=\sum_{r=1}^{2}\;\sum_{X\in\mathcal X_r}c_{X,r}^{(a)}\,{\rm asinh}\,\hat X_{R_r}+c_{\rm dd}^{(a)}\tanh(\ln\rho)\,\hat\delta_{R_2}\,,
\label{eq:nonlocal}
\end{equation}
where $\hat X_{R}$ is the invariant $X$ of Sect.~\ref{sec:tidal}, normalised in the same way, computed on $\delta_K$ smoothed over $R$; the sets are $\mathcal X_1=\{\hat s^2,\hat s\hat t,\hat s\hat t^{\,v},\widehat{\nabla^2\delta}\}$ at $R_1=1.5\,\Delta L=5.9$ \mpch{} and $\mathcal X_2=\{\hat s^2,\hat s\hat t,\widehat{\nabla^2\delta}\}$ at $R_2=2.5\,\Delta L=9.8$ \mpch, and $\hat\delta_{R_2}=(\delta_{R_2}-\langle\delta_{R_2}\rangle)/\sigma_{R_2}$ is the normalised smoothed density. The tidal invariants, smoothed or not, are computed from the field without the modes $|\vect k|<0.015$ \hmpc{} (Sect.~\ref{sec:tidal}), which on the fine mesh removes the fundamental mode of the box, $k_{\rm f}=0.0126$ \hmpc; $\delta_{R_2}$ instead keeps all the modes, as $\delta_L$ in Eq.~(\ref{eq:twoscale}). The two have to be treated alike: to first order the coupling acts on the long modes as a linear bias, so that the calibration exchanges it against $b_L$ ($b_L$ changes sign when the coupling is added), and if the fundamental mode were removed from one of them only, the exchange would leave the response to that mode 7\% low. The coefficients are per $\Phi$ class, 32 in total. A Gaussian of radius $R$ suppresses a mode by $\e^{-k^2R^2/2}$: at $k=0.2$ \hmpc{} the first scale keeps half of the amplitude and the second 15\%, so that the first describes the immediate surroundings of the cell and the second its environment at $k\simeq0.1$--0.2 \hmpc. The last term is bounded by $\tanh(\ln\rho)$, as the density modulation of $s^2$ in Eq.~(\ref{eq:tidal}), and it lets the density of the halos respond to the density of their environment more strongly in dense cells than in empty ones, a coupling between the scale of the cell and that of the environment which a function of the local density cannot produce.

The originals stay unsmoothed. Replacing the tidal invariants by their smoothed versions instead of copying them lowers $\ln\mathcal L$ by about $10^3$, because the cell-scale shear carries information on the halos of each cell that the smoothed field does not; with copies the likelihood improves at every step (Sect.~\ref{sec:ladder}). Each copy is the operator evaluated on the smoothed field, $O[\delta_R]$, which for the nonlinear invariants is not the smoothed operator $W_R*O[\delta]$: for the linear $\nabla^2\delta$ both coincide and the copy is a scale-dependent coefficient of the operator, while $s^2[\delta_R]$ and $s_{jk}t_{jk}[\delta_R]$ are the same quadratic and cubic operators with a Gaussian kernel on each of their legs; the coupling term adds $\delta\,\delta_{R}$, a second-order operator with a Gaussian kernel on one of its legs; these are the higher-derivative and nonlocal-in-space terms of the EFT \citep[][]{Desjacques2018} written in a resummed, positive form.

\paragraph{Why two smoothing scales, and how much the radii matter.} Expanded in $k$, a field smoothed with a Gaussian of radius $R$ is $\delta_R=\delta+\tfrac12R^2\nabla^2\delta+\tfrac18R^4\nabla^4\delta+\dots$ in Fourier space, $\e^{-k^2R^2/2}\delta$; the unsmoothed field and its copies at two radii therefore span, at low $k$, the operator and its first two higher-derivative terms, $\nabla^2$ and $\nabla^4$, whose coefficients the fit sets through the two radii instead of through derivatives that would amplify the noise of the modes near the Nyquist frequency. The radii are thus a basis for the scale dependence of the bias, the analogue of the nonlocality scale $R_*$ of the EFT, and not physical parameters of their own. The likelihood confirms it. With a single copy the radius matters: $-\ln p$ rises by 77 and 161 when the radius goes from $1.5\,\Delta L$ to $2.5\,\Delta L$ and $4\,\Delta L$, so that the data select a nonlocality scale close to the smallest radius, of the order of the Lagrangian patch of the halos. With two copies the second radius barely matters: moving it from $2.5\,\Delta L$ to $6\,\Delta L$ changes $-\ln p$ by 3.5, while the second scale itself gains 34 over the best single copy, as much as the coupling term. Adding the third-order invariant $\hat s^3$ to both sets of copies gains a further 13.5 for eight more parameters, and we do not include it. On the coarse mesh, whose cell of 15.6 \mpch{} is larger than these scales, $(kR_*)^2$ is small at every $k$ of the mesh and the model needs no copies, as expected if they describe the nonlocality of halo formation rather than add arbitrary freedom.

\subsection{Perturbative limit and relation to the EFT}
\label{sec:expansion}

\begin{figure}[tbp]
\centering
\IfFileExists{fig_eft.tex}{\resizebox{\textwidth}{!}{
\begin{tikzpicture}[
  font=\footnotesize,
  >={Stealth[length=2mm]},
  box/.style={draw, rounded corners=2pt, align=center, inner sep=3pt, minimum height=0.9cm, execute at begin node={\hyphenpenalty=10000\exhyphenpenalty=10000\medmuskip=4mu\thickmuskip=5mu}},
  eft/.style={box, draw=black!60, fill=black!5, text width=3.3cm},
  ours/.style={box, draw=orange!75!black, fill=orange!8, text width=6.0cm},
  web/.style={box, draw=blue!60!black, fill=blue!6, text width=4.4cm},
  head/.style={font=\footnotesize\bfseries, align=center, text width=#1, execute at begin node={\hyphenpenalty=10000}},
  flow/.style={->, thick},
  wflow/.style={->, thick, blue!60!black},
  ord/.style={font=\scriptsize, anchor=east, text=black!60, align=right},
  brace/.style={decorate, decoration={brace, amplitude=4pt, mirror}, thick, black!60},
]
\def\xa{0}\def\xb{5.5}\def\xc{12.0}\def\dy{1.5}

\node[head=4.0cm] at (\xa,1.35) {EFT: operators allowed\\ by the symmetries (Eulerian basis)};
\node[head=5.6cm] at (\xb,1.35) {This model: regularised, positive,\\ coefficients per environment};
\node[head=4.4cm] at (\xc,1.35) {Beyond EFT: anisotropic\\ cosmic-web dependence};

\node[eft] (a1) at (\xa,0)        {$\delta,\ \delta^2,\ \delta^3$\\ {\scriptsize $b_1,\,b_2,\,b_3$}};
\node[ours] (b1) at (\xb,0)       {$\rho^{\,\alpha_g}\,e^{-(\rho/\rho_g)^{\epsilon}}\,e^{-(\rho/\rho'_g)^{-\epsilon'}}\,e^{c_{2}u^2+c_{3}u^3}$\\ {\scriptsize $u=3\tanh(\ln\rho/3)\simeq\delta$: $b_2,b_3$ free of $b_1$;\\ all orders, $\lambda>0$; $\times\,\e^{b_L\delta_L}$: large-scale $b_1$}};
\node[eft] (a2) at (\xa,-\dy)     {$s^2=s_{jk}s_{jk}$\\ {\scriptsize second order; $\mathcal G_2=s^2-\tfrac23\delta^2$}};
\node[ours] (b2) at (\xb,-\dy)    {$c_{s2}\ln(1+\hat s^2)$};
\node[eft] (a3) at (\xa,-2*\dy)   {$\delta\,s^2$\\ {\scriptsize third order}};
\node[ours] (b3) at (\xb,-2*\dy)  {$c_{ds2}\tanh(\ln\rho)\ln(1+\hat s^2)$};
\node[eft] (a4) at (\xa,-3*\dy)   {$s^3={\rm tr}\,s^3$\\ {\scriptsize third order; $\mathcal G_3$ with $\delta s^2,\delta^3$}};
\node[ours] (b4) at (\xb,-3*\dy)  {$c_{s3}\,{\rm asinh}\,\hat s^3$\\ {\scriptsize sheet-like vs filament-like shear}};
\node[eft] (a5) at (\xa,-4*\dy)   {$\Gamma_3$\\ {\scriptsize third order; velocity vs density tides}};
\node[ours] (b5) at (\xb,-4*\dy)  {$c_{st}\,{\rm asinh}(\hat s_{jk}\hat t_{jk})+c_{stv}\,{\rm asinh}(\hat s_{jk}\hat t^{\,v}_{jk})$\\ {\scriptsize $t$: tides of $\eta=s^2/2-\delta^2/3$ (perturbative);\\ $t^v$: tides of $\eta^v=\theta-\delta$ from the solver's velocities}};
\node[eft] (a6) at (\xa,-5*\dy)   {$\nabla^2\delta$\\ {\scriptsize higher derivative}};
\node[ours] (b6) at (\xb,-5*\dy)  {sign-free $c^{(a)}_{\rm lap}\,{\rm asinh}\,\widehat{\nabla^2\delta}$ per $\Phi$ class\\ {\scriptsize + kernel $K(k)$ on the fine mesh, enhancing or damping}};
\node[eft] (a7) at (\xa,-6*\dy)   {$\nabla^4\delta$, $\partial_j\partial_k\nabla^2\delta$\\ {\scriptsize next higher derivative}};
\node[ours] (b7) at (\xb,-6*\dy)  {$c^{(a)}_{\rm w4}\,(w_4-\langle w_4\rangle)$ per $\Phi$ class\\ {\scriptsize web index of the Hessian of $\nabla^2\delta$}};
\node[eft] (a8) at (\xa,-7*\dy-0.3)   {$[\mathcal O]_R=W_R\ast\mathcal O$, $\delta\,\delta_R$\\ {\scriptsize resummed higher derivatives,\\ $b_{\mathcal O}(k)\propto e^{-k^2R^2/2}$; second order}};
\node[ours] (b8) at (\xb,-7*\dy-0.3)  {$\sum_{r}c^{(a)}_{X,r}\,{\rm asinh}\,\hat X_{R_r}+c^{(a)}_{\rm dd}\tanh(\ln\rho)\,\hat\delta_{R_2}$\\ {\scriptsize copies of $X\in\{\hat s^2,\Gamma_3,\widehat{\nabla^2\delta}\}$ smoothed over\\ $R_1=5.9$, $R_2=9.8\,h^{-1}$Mpc, next to the unsmoothed\\ terms; density--environment coupling (fine mesh)}};
\node[eft] (a9) at (\xa,-8*\dy-0.9)   {noise $\epsilon$, $\nabla^2\epsilon$\\ {\scriptsize Gaussian; $P_\epsilon(k)=P_0+P_2k^2+\dots$}};
\node[ours] (b9) at (\xb,-8*\dy-0.9)  {likelihood per cell: TNB$\gamma\varepsilon$ or CMP$\gamma$\\ {\scriptsize discrete, non-Gaussian, per environment, $\propto\lambda^{\gamma}$;\\ CMP$\gamma$ also underdispersed (exclusion); mocks:\\ correlated noise with latent spectra $R_a(k)$}};
\foreach \i in {1,...,9} \draw[flow] (a\i) -- (b\i);

\node[ord] at ($(a1.west)+(-0.1,0)$) {local};
\draw[brace] ($(a2.north west)+(-0.12,0)$) -- ($(a5.south west)+(-0.12,0)$)
  node[ord, midway, xshift=-6pt] {nonlocal,\\ long range};
\draw[brace] ($(a6.north west)+(-0.12,0)$) -- ($(a7.south west)+(-0.12,0)$)
  node[ord, midway, xshift=-6pt] {nonlocal,\\ short range};
\node[ord] at ($(a8.west)+(-0.1,0)$) {nonlocal,\\ environment};
\node[ord] at ($(a9.west)+(-0.1,0)$) {stochastic};

\node[web] (phi) at (\xc,-0.7) {\textbf{$\Phi$-web}\\[1pt] eigenvalues of $\partial_j\partial_k\Phi$\\ {\scriptsize anisotropic tidal environment,\\ all orders in $s_{jk}$}};
\node[web] (del) at (\xc,-3.35) {\textbf{$\delta$-web}\\[1pt] eigenvalues of $-\partial_j\partial_k\delta$\\ {\scriptsize anisotropic generalisation of $\nabla^2\delta$\\ (trace $=-\nabla^2\delta$)}};
\node[web] (mem) at (\xc,-6.0) {\textbf{16 fuzzy regions}\\[1pt] memberships $p^{(c)}(\lambda^{\Phi},\lambda^{\delta})$\\ {\scriptsize coefficients become functions\\ of the environment}};
\draw[wflow] (phi) -- (del);
\draw[wflow] (del) -- (mem);
\node[web] (w4) at (\xc,-8.9) {\textbf{$\nabla^2\delta$-web}\\[1pt] eigenvalues of $-\partial_j\partial_k\nabla^2\delta$\\ {\scriptsize $k^4$ level: continuous index $w_4$,\\ not further regions}};

\coordinate (bus) at ($(\xb,0)!0.5!(\xc,0)+(0.25,0)$);
\draw[thick, blue!60!black] (bus|-b1) -- (bus|-b9);
\draw[thick, blue!60!black] (mem.west) -- (bus|-mem);
\foreach \i in {1,...,9} \draw[wflow] (bus|-b\i) -- (b\i.east);
\draw[wflow, densely dotted] (w4.west) -- ++(-0.5,0) |- ($(b7.east)+(0,-0.18)$);
\node[font=\scriptsize, text=blue!60!black, align=center, rotate=90] at ($(bus|-b4)+(0.25,0)$) {coefficients $\times\,p^{(c)}$};
\end{tikzpicture}}}{\fbox{\parbox[c][4cm][c]{0.9\textwidth}{\centering\todo{fig\_eft.tex}}}}
\caption{Bias operators allowed by the symmetries in the EFT of biased tracers, in the Eulerian basis of Assassi et al.~\cite{Assassi2014} and Desjacques, Jeong \& Schmidt~\cite{Desjacques2018}, up to third order with the two leading higher-derivative terms, the operators convolved with a kernel and the stochastic terms (left), their counterparts in this model (middle), including the two forms of $\Gamma_3$ and the smoothed copies and density--environment coupling of Sect.~\ref{sec:nonlocal}, and the cosmic-web dependence that goes beyond the EFT (right).}
\label{fig:eft}
\end{figure}
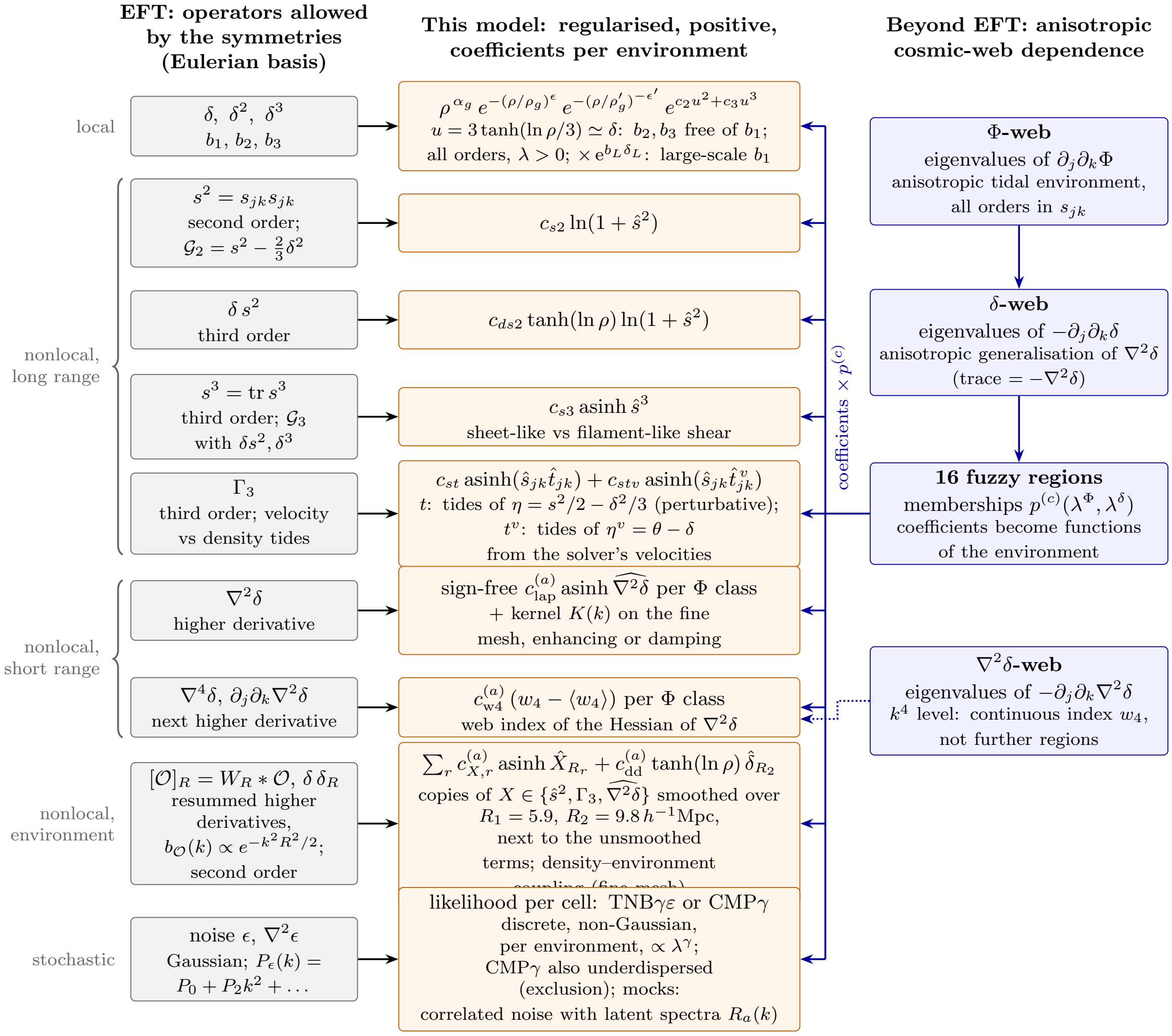

Expanding Eqs.~(\ref{eq:local_bias}), (\ref{eq:twoscale}) and (\ref{eq:tidal}) to third order in $\delta$ yields, for each region, the operator mapping
\begin{equation}\begin{split}
\frac{\lambda_i}{\langle\lambda\rangle_c}-1=b_1\delta+b_L\delta_L+\frac{b_2}{2}\big(\delta^2-\langle\delta^2\rangle\big)+\frac{b_3}{3!}\delta^3+b_{s^2}\big(s^2-\langle s^2\rangle\big)\\
+b_{\delta s^2}\,\delta s^2+b_{s^3}\,s^3+b_{\Gamma_3}\,s_{jk}t_{jk}+b_{\nabla^2\delta}\nabla^2\delta+\mathcal{O}(\delta^4)\,,
\label{eq:expansion}
\end{split}\end{equation}
with $b_{s^2}=c_{s2}/\langle s^2\rangle$, $b_{\delta s^2}=(c_{ds2}+b_1c_{s2})/\langle s^2\rangle$, $b_{s^3}=c_{s3}/\langle s^2\rangle^{3/2}$, $b_{\Gamma_3}\propto c_{st}+c_{stv}$ to the order at which $\eta^v=\eta$, and $b_{\nabla^2\delta}=c_{\rm lap}/\langle(\nabla^2\delta_K)^2\rangle^{1/2}$. Eq.~(\ref{eq:expansion}) is illustrative rather than the complete expansion: the products of the factors also generate, e.g., $b_L^2\delta_L^2/2$ and $b_1b_L\delta\delta_L$, which we do not display; the nonlocal factor of Eq.~(\ref{eq:nonlocal}) makes these coefficients scale dependent and adds $\delta\,\delta_{R_2}$. The model thus contains the local and tidal operators of a third-order bias expansion with respect to the LPT matter field \citep[][]{McDonaldRoy2009,Assassi2014,Mirbabayi2015,Senatore2015,Desjacques2018}, as used at the field level in the effective field theory (EFT) of biased tracers \citep[][]{Schmidt2019,CabassSchmidt2020,Schmidt2021,Stadler2023}. The cosmic web adds terms of every order in the tidal eigenvalues, starting at first order: every regional coefficient multiplies a membership $p^{(c)}$, a nonlinear function of the eigenvalues of $\partial_j\partial_k\Phi$ and $\partial_j\partial_k\delta$, and in the language of the EFT the cosmic web resums an infinite set of nonlocal operators with a small number of coefficients (Fig.~\ref{fig:eft}). The model is not complete in the EFT sense, and its parameters are bare ones tied to the resolution of the mesh. In exchange, it describes all scales up to the resolution of the mesh, the one-point distribution and the environmental dependence of the tracers, which a truncated expansion cannot describe and which a mock catalogue has to reproduce. The model is therefore an EFT-inspired, nonperturbative effective bias model: it contains the operators of the EFT expansion at leading order on large scales, but it is not a renormalised EFT, which would require control of the dependence on the smoothing scale, on the unresolved modes and on the stochastic terms \citep[][]{Desjacques2018,Schmidt2019,CabassSchmidt2020}.

\subsection{Stochastic bias: the likelihood per cell}
\label{sec:stochastic}

The deterministic bias gives the expected count $\lambda_i$ of each cell; the stochastic bias is the scatter of the counts around it, and its model is the likelihood. Two effects with opposite sign set its size: correlations of the tracers below the scale of the cells add variance with respect to Poisson statistics, while the exclusion of halos removes it \citep[][]{Seljak2009,Hamaus2010,Baldauf2013}. Both depend on the environment, on the density and on the size of the cells. We consider two families, and select for each resolution the one with the higher likelihood and the better posterior predictive checks: the halo counts are overdispersed on the coarse mesh and underdispersed on the fine mesh, and no single two-parameter family describes both well. The two meshes also differ in the halo population, with mass thresholds of $2.7\times10^{12}$ and $1.1\times10^{12}\,h^{-1}\,{\rm M}_\odot$, and in the volume, so that the difference of the stochasticity is not due to the size of the cells alone.

\paragraph{Tilted Negative Binomial.} If the intensity of the cell is Gamma distributed around $\lambda$ with shape $\beta$, the counts follow the Negative Binomial distribution \citep[][]{Kitaura2014,Kitaura2016b,Ata2015,Rossello2026},
\begin{equation}
{\rm NB}(n\mid m,\beta)=\frac{\Gamma(n+\beta)}{\Gamma(\beta)\,n!}\left(\frac{\beta}{\beta+m}\right)^{\beta}\left(\frac{m}{\beta+m}\right)^{n},
\label{eq:nb}
\end{equation}
with variance $m+m^2/\beta$. Following the density-dependent dispersion introduced by Reyes Peraza~\cite{ReyesPeraza2018} and further investigated in Pellejero-Ib\'a\~nez et al.~\cite{PellejeroIbanez2020}, we write
\begin{equation}
\beta_i=\left(\sum_g P^{(g)}_i\beta_g\right)\left(\frac{\lambda_i}{\bar n}\right)^{\gamma_i},\qquad \gamma_i=\sum_a p^{(a)}_{\Phi,i}\,\gamma_a\,,
\label{eq:beta}
\end{equation}
with $P^{(g)}_i=\sum_{c\in g}p^{(c)}_i$ the group memberships and $\bar n$ the mean count per cell, so that the deviation from Poisson interpolates between the Negative Binomial ($\gamma=0$) and a constant Fano factor ($\gamma=1$). We free the skewness by tilting the distribution,
\begin{equation}
P(n\mid\lambda)=\frac{1}{Z_i}\,{\rm NB}(n\mid\lambda_i,\beta_i)\,\e^{-\eta_in^2/2+\varphi_in}\,,\qquad \eta_i=\left(\sum_ap^{(a)}_{\Phi,i}\eta_a\right)\left(\frac{\lambda_i}{\bar n}\right)^{-\varepsilon_i},
\label{eq:tnb}
\end{equation}
on $n=0,\dots,n_{\max}$, with $Z_i$ the normalisation, $\varepsilon_i=\sum_ap^{(a)}_{\Phi,i}\varepsilon_a$, and $\varphi_i$ solved per cell by Newton iteration such that the mean is exactly $\lambda_i$. The tilted distribution is an exponential family in $n$ and $n^2$, a weighted Negative Binomial in the sense of Rao~\cite{Rao1965} and Patil \& Rao~\cite{PatilRao1978}; it reduces the variance and the skewness in the high-count tail, as expected when exclusion caps the occupancy of a cell. A tilt that is constant in $n$ cuts the tail of the densest cells too much: the dependence of $\eta$ on $\lambda$, with $\varepsilon_a>0$, weakens it at high density. We call this likelihood TNB$\gamma\varepsilon$; it has seven $\beta_g$ and four $\gamma_a$, $\eta_a$ and $\varepsilon_a$.

\paragraph{The knots of the coarse mesh.} In the knots, 5\% of the cells with the highest counts, the tilt removes skewness at fixed variance, and the kurtosis of the counts of the mocks falls 12\% short of that of the simulations over the ensemble (Sect.~\ref{sec:choices}). For the knots we therefore replace the tilt by a lognormal mixture of the expected count, which adds a heavier tail at fixed mean,
\begin{equation}
P_{\rm knot}(n\mid\lambda)=\int\dd x\,\frac{\e^{-x^2/2}}{\sqrt{2\pi}}\;{\rm NB}\!\left(n\,\Big|\,\lambda\,\e^{s x-s^2/2},\,\beta'\right),
\label{eq:knotmix}
\end{equation}
evaluated with a ten-point Gauss--Hermite quadrature, with $s=0.08$ and the dispersion $\beta'=14\,\beta$ reduced so that the variance is unchanged. The mixture, with $\eta_a=0$ in the knots, applies to the cells whose most probable $\Phi$ class is a knot and enters only the draws of the mock tracers, through the inversion of the copula on this marginal, which keeps the spatial correlation of the noise: the calibration and the expected counts are those of the TNB$\gamma\varepsilon$ likelihood in every class, and $s$ and $\beta'$ were chosen afterwards with the cumulants of the knots over the 25 boxes. Every change of the per-cell distribution of the knots that we tried, the mixture, the tilt and a density-dependent dispersion, trades skewness against kurtosis in a ratio of about 1:2.5; the mixture brings the kurtosis of the ensemble within $2\sigma$ at the price of a skewness 6\% high on the reference box (Sect.~\ref{sec:ppcbig}).

\paragraph{Conway--Maxwell--Poisson.} On a fine mesh, where a cell is comparable to the exclusion region of a massive halo, the counts are underdispersed and a Gamma--Poisson mixture cannot describe them. The Conway--Maxwell--Poisson (CMP) distribution \citep[][]{Shmueli2005},
\begin{equation}
P(n\mid\lambda)=\frac{1}{Z_i}\,\frac{\e^{t_in}}{(n!)^{\nu_i}}\,,
\label{eq:cmp}
\end{equation}
generalises the Poisson distribution ($\nu=1$) to under- ($\nu>1$) and overdispersion ($\nu<1$) with a single parameter; for $\nu\to\infty$ at fixed mean it concentrates on the two integers adjacent to the mean, a Bernoulli distribution for means below one, the limit of perfect exclusion. We parametrise it by its mean, solving for $t_i$ per cell such that $\langle n\rangle=\lambda_i$, and let the dispersion depend on the environment and on the density,
\begin{equation}
\nu_i=\left(\sum_c p^{(c)}_i\nu_c\right)\left(\frac{\lambda_i}{\langle\lambda\rangle}\right)^{\gamma_i},\qquad\gamma_i=\sum_a p^{(a)}_{\Phi,i}\gamma_a\,,
\label{eq:cmpnu}
\end{equation}
with one $\nu_c$ per region and one exponent $\gamma_a$ per $\Phi$ class. We call this likelihood CMP$\gamma$. The normalisation and the mean are computed by direct summation over the support, with exact gradients through one differentiable Newton step.

\subsection{Correlated noise of the mock tracers}
\label{sec:corrnoise}

A likelihood that is a product over cells assumes that the deviations of the counts from their expectation are independent from cell to cell. The residuals of the halos around the expected counts of a model with an approximate gravity solver are not: the noise spectrum of the halos, $P_{n-\lambda}(k)\,\bar n$, is sub-Poisson on large scales and super-Poisson towards the scale of the cells, and mock tracers drawn independently in each cell have the wrong power spectrum even if their expected counts and their per-cell distributions are exact. With the $N$-body matter field instead of the gravity solver, the noise of the halos is nearly white (Sect.~\ref{sec:dmres} and Appendix~\ref{app:dm}): the colour of the noise is the imprint of the deterministic errors of the solver, which the bias does not describe and which are spatially correlated.

We keep the per-cell likelihood for the calibration and give the noise of the mock tracers its spectrum. Adding the correlation to the likelihood, as a copula term with a fixed noise spectrum, lets the fit widen the per-cell distributions to lower the correlation term, and leaves the variance of the draws 2--3\% too high in every class; we therefore use it only in the draws.

\paragraph{Gaussian copula.} A Gaussian copula \citep[][]{Sklar1959,Nelsen2006} is a joint distribution whose marginals are exactly the per-cell distributions $P_i$ and whose dependence is that of a Gaussian field. A Gaussian field $h$ with zero mean and unit variance in every cell is mapped to uniform variables and inverted through the per-cell distribution functions $F_i(n)=\sum_{m\le n}P_i(m)$,
\begin{equation}
n_i=\min\big\{n:\;F_i(n)\ge\Phi(h_i)\big\}\,,
\label{eq:copdraw}
\end{equation}
with $\Phi$ the standard normal distribution function. Since $h_i\sim\mathcal N(0,1)$, $\Phi(h_i)$ is uniform on $[0,1]$ and $n_i$ follows exactly $P_i$, whatever the correlation of $h$ between cells. We let the correlation depend on the environment. A single white Gaussian field $\xi$ is filtered with one latent spectrum $R_a(k)$ per $\Phi$ class, and each filtered field is scaled to unit variance,
\begin{equation}
H_a(\vect k)=\sqrt{R_a(k)}\;\xi(\vect k)\,,\qquad h_a=H_a/\langle H_a^2\rangle^{1/2}\,,\qquad
h_i=\frac{\sum_a p^{(a)}_{\Phi,i}\,h_{a,i}}{\big(\sum_{a,b}p^{(a)}_{\Phi,i}\,p^{(b)}_{\Phi,i}\,C_{ab}\big)^{1/2}}\,,
\label{eq:copmix}
\end{equation}
with $C_{ab}=\langle h_ah_b\rangle$ the correlation of the filtered fields over the box. The four fields derive from the same $\xi$ and are correlated, $C_{ab}\neq\delta_{ab}$, so that the variance of the blend $\sum_ap^{(a)}_{\Phi,i}h_{a,i}$ is $\sum_{a,b}p^{(a)}_{\Phi,i}p^{(b)}_{\Phi,i}C_{ab}$, which differs from unity wherever the memberships are fuzzy; the denominator restores unit variance in every cell. The implementation uses the variances and correlations measured in each realisation, an empirical normalisation. A field normalised with its own realisation is not strictly Gaussian at finite volume, and the argument above holds to the precision with which the empirical correlations equal those of the ensemble, which follow from the spectral overlap of the filters, $C_{ab}=\sum_{\vect k}\sqrt{R_a(k)R_b(k)}\,/\,[\sum_{\vect k}R_a(k)\sum_{\vect k}R_b(k)]^{1/2}$, over the same modes. The difference is negligible for these mocks: on the fine mesh the empirical correlations differ from those of the ensemble by at most $4\times10^{-5}$, the variance of $h_i$ over the ensemble differs from unity by $5\times10^{-6}$ rms and at most $3\times10^{-5}$ over the cells, and the box mean and variance of $h$ are $2\times10^{-4}$ and $0.99999$ (ten realisations). In a cell that belongs to a single class the latent field is $h_a$, with spectrum $\propto R_a$; across the boundaries between classes it interpolates continuously between the spectra of the neighbouring classes.

The copula thus fixes two things separately. The one-point statistics of the counts, i.e. the counts-in-cells distribution and its cumulants per class, are those of the per-cell distributions, identical in expectation to those of draws that are independent from cell to cell; on the fine mesh, copula draws and independent draws of the same distributions give the same cumulants within the scatter of the draws (Table~\ref{tab:cumsmall}). The two-point statistics of the residuals $n-\lambda$, i.e. their noise spectrum in each class, are set by the latent spectra. The higher-order correlations of the residuals between cells are those implied by a Gaussian copula and are not calibrated. The only operation on the draws after Eq.~(\ref{eq:copdraw}) is the adjustment of the total number of halos of a mock to that of its box in Sect.~\ref{sec:cov}, which changes a few $10^{-4}$ of the halos. Mapping a continuous field to counts loses part of its correlation, the more the fewer values the count takes, and the latent spectra are therefore not the noise spectra themselves. We calibrate them by iterating
\begin{equation}
R_a(k)\;\to\;R_a(k)\,\frac{P^{\rm ref}_{n-\lambda,a}(k)}{P^{\rm draws}_{n-\lambda,a}(k)}\,,
\label{eq:latiter}
\end{equation}
with $P_{n-\lambda,a}$ the power spectrum of the residuals $n-\lambda$ in $\Phi$ class $a$ of the reference and of the mean of a few draws, smoothed in $\ln k$ with a low-order Legendre expansion. This iterative extraction of a kernel in Fourier space from the ratio of the spectra of the reference and of the model is that of the BAM method \citep[][]{BalagueraAntolinez2019,BalagueraAntolinez2020,BalagueraAntolinez2023}, which learns in the same way the kernel between the matter field and the tracers, and the latent spectra we obtain have a shape very similar to that of the BAM kernels. The residuals of the reference are mapped to the Gaussian variable with the mid-point of their step in the distribution function, $u_i=F_i(n_i)-\frac12P_i(n_i)$, $g_i=\Phi^{-1}(u_i)$, which is symmetric between the lower and the upper tail.

\paragraph{Fine mesh.} On the fine mesh, with $\langle n\rangle=0.18$ per cell and 88\% of the cells empty, a continuous latent field maps onto counts that take two or three values, and the copula loses most of the correlation of its latent field. The same construction, Eqs.~(\ref{eq:copdraw})--(\ref{eq:latiter}), with the CMP$\gamma$ distributions as marginals, still reproduces the noise spectrum, but the latent spectra depart further from the noise spectra and the iteration needs more steps: we damp each update by a factor 0.6, smooth the ratio with 12 Legendre polynomials in $\ln k$ (7 for the knots, whose noise spectrum is the noisiest) so as to follow the shape of the noise spectrum between its sub-Poisson minimum and its rise towards the Nyquist frequency, and average 16 draws per step; 20 steps converge to within 1\% of the target at $0.05<k<0.4$ \hmpc. A colouring of independent draws in Fourier space would reproduce the noise spectrum too, but it changes the per-cell distributions, most visibly in the voids, where almost all cells have 0 or 1 halo; the copula keeps them.

\paragraph{Mean density of the classes from box to box.} With the mean density of every region fixed to that of the reference box, Eq.~(\ref{eq:normcond}), the fixed-mean baseline, the mocks of other boxes keep these mean densities. The number of tracers in each class still varies from box to box, since the regions follow the initial conditions of each box, but the mean density within a region does not, whereas in the simulations it scatters from box to box, on the fine mesh by 0.2--3\% over the 189 boxes, most of it in the bulk ($\delta$ level 0) of each $\Phi$ class and part of it shot noise. On the coarse mesh we adopt this baseline: the mocks reproduce the scatter of the mean counts per class without a further ingredient (Sect.~\ref{sec:cov}); the draws multiply the expected counts of each $\Phi$ class by a random amplitude per box with relative standard deviations $(1.5,1.5,0.3,0.5)\times10^{-3}$ from voids to knots, which has no measurable effect. On the fine mesh, the baseline gives ratios of the standard deviations of the mean counts per class over the 189 paired boxes of 1.02 and 0.97 for voids and sheets, and 0.91 (95\% interval 0.85--0.97) and 0.89 (0.83--0.96) for filaments and knots: the dense classes carry most of the box-to-box scatter of the mean density that fixed means remove. The adopted fine-mesh ensemble therefore uses the responding means of Eq.~(\ref{eq:normresp}), with which the ratios become 1.13, 0.96, 0.99 and 1.09 (Sect.~\ref{sec:cov}).

\subsection{Calibration and posterior predictive checks}
\label{sec:ppc}

At the reference initial conditions we learn the parameters by blocks, Eq.~(\ref{eq:calib}): the bias parameters by maximising the posterior with gradients, the amplitudes of the regions being solved from Eq.~(\ref{eq:normsys}) with the observed mean densities; the parameters of the per-cell likelihood at the expected counts; and, for the mock tracers only, the latent spectra of the copula, Eq.~(\ref{eq:latiter}). The terms of the model are added one at a time, each calibration starting from the previous one with the new coefficients at zero and all coefficients free. No summary statistic of the reference enters the calibration of the bias and of the per-cell likelihood.

If the forward model and the likelihood are correct, the reference counts are one draw of the model at the reference initial conditions. We compare the reference with 40 draws of the model in the halo power spectrum, the noise spectrum, the reduced bispectrum $Q(\theta)$ for $(k_1,k_2)=(0.1,0.2)$ \hmpc{} and $(0.03,0.06)$ \hmpc{} on the coarse mesh or $(0.05,0.1)$ \hmpc{} on the fine one, and, in each class of a cosmic web, the power spectrum, the bispectrum, the counts-in-cells distribution and the first four cumulants of the counts: the mean, $\sigma^2/\langle n\rangle$, the skewness and the kurtosis.

\paragraph{Two cosmic webs.} The statistics per class are measured in two webs, which we keep distinct. The \emph{analysis web}, used in the posterior predictive checks of Appendix~\ref{sec:cumulants}, is the T-web of the model's own matter field at the true initial conditions, without smoothing, with hard classes and a threshold of zero on the coarse mesh and of 0.25 on the fine mesh, chosen so that the fraction of the halos in each class is the same at both resolutions. Its fractions of the cells in voids, sheets, filaments and knots are 8.4, 48.1, 37.1 and 6.4\% on the coarse mesh and 41.6, 43.0, 13.6 and 1.8\% on the fine mesh. The \emph{bias web} is the $\Phi$-web of Sect.~\ref{sec:web}, in which the parameters of the model are defined. We use it for the bispectrum per environment (Sect.~\ref{sec:webstats}), with the field of each class weighted by its soft memberships, $f_a=p^{(a)}_\Phi(n/\bar n_a-1)$, and for the covariance matrices (Sect.~\ref{sec:cov}), with the class of largest membership; its fractions are given in Sect.~\ref{sec:web}. The two webs answer different questions: the analysis web is independent of the bias, and the bias web shows where in the model a statistic is right or wrong.

The scatter of the draws at fixed initial conditions measures the stochasticity of the model only. The reference is one realisation, and the comparison has to include its cosmic variance. We measure it from ensembles of AbacusSummit simulations of the same volume and resolution, 25 boxes of $(2\,h^{-1}\,{\rm Gpc})^3$ and 1883 boxes of $(0.5\,h^{-1}\,{\rm Gpc})^3$, with the same halo selection and the same estimators, and express it as the relative scatter of each statistic over the ensemble, $\sigma_{\rm ens}/\langle\cdot\rangle$. The significance of a deviation is quoted as
\begin{equation}
z_{\rm tot}=\frac{\langle X\rangle_{\rm draws}-X_{\rm ref}}{\sqrt{\sigma^2_{\rm draws}+\sigma^2_{\rm ens}}}\,,
\label{eq:ztot}
\end{equation}
and, for comparison, without the cosmic variance, $z=(\langle X\rangle_{\rm draws}-X_{\rm ref})/\sigma_{\rm draws}$. We accept a model if the statistics agree within about $2\sigma$. The unconditional cosmic variance of a statistic is not its uncertainty at fixed initial conditions, which is smaller since the large modes are shared: $z_{\rm tot}$ is therefore a conservative practical tolerance rather than a calibrated significance of the test at fixed phases, $z$ is the conditional discrepancy, and the paired means over the ensembles of Sect.~\ref{sec:cov}, where the shared cosmic variance cancels, give the third view. The web of each ensemble box is computed from its own halo field, so that the ensemble provides a proxy for the relative cosmic variance per class of the analysis web rather than its absolute statistics; the class fractions of the two webs differ by a few per cent of the cells.

\subsection{Implementation}
\label{sec:performance}

The forward model, the likelihood and the calibration are written in \jax \citep[][]{Bradbury2018} within the \wonj code and compiled with XLA for a single GPU; all gradients are obtained by automatic differentiation through LPT, the \MAS assignment, the fuzzy cosmic web, the bias with the joint normalisation and the likelihood. The per-cell distributions and their normalisations are evaluated in chunks of cells with recomputation in the backward pass. The runs of this paper were performed on one NVIDIA A100-SXM4 GPU with 80\,GB of memory; the bias is fitted with the Adam optimiser at a learning rate of 0.02, 1500 steps per stage on the coarse mesh and 1200 on the fine mesh, keeping the best point; a fine-mesh stage of 1200 steps on $128^3$ cells takes about 30 minutes, and the expected counts of one mock at given initial conditions about 3 minutes on the fine mesh. One copula draw of the counts takes about 2 minutes on a single CPU core, most of it in tabulating the per-cell distribution functions, which depend only on the expected counts and are shared by all the draws of a box.

\section{Data}
\label{sec:data}

We use the AbacusSummit simulations \citep[][]{Maksimova2021,Garrison2021} of the fiducial cosmology \texttt{c000} at $z=1.1$, at two resolutions. The halos are those of the CompaSO halo finder \citep[][]{Hadzhiyska2022}, without the cleaning of merger-tree artefacts, at the positions of their L2 centres of mass. In each box we select a fixed number of halos, the most massive ones by their number of particles, so that every box has the same number density; with a particle mass of $2.1\times10^9\,h^{-1}\,{\rm M}_\odot$ in both suites, the selection corresponds to a threshold in mass. The halo counts are assigned to the mesh with nearest-grid-point assignment.

\emph{Coarse mesh.} The halos of the base simulation \texttt{ph000}, in a cubical volume of side $L=2000$ \mpch, with $8.0\times10^6$ halos, i.e. $\bar n=10^{-3}\,h^3\,{\rm Mpc}^{-3}$ and $\langle n\rangle=3.81$ per cell, on a mesh of $128^3$ cells, $\Delta L=15.6$ \mpch. The $8.0\times10^6$ most massive halos have at least 1299 particles, i.e. $M\geq2.7\times10^{12}\,h^{-1}\,{\rm M}_\odot$, in every box. The cosmic variance is measured from the 25 base simulations \texttt{ph000}--\texttt{ph024}.

\emph{Fine mesh.} The halos of the small simulation \texttt{ph3000}, in a cubical volume of side $L=500$ \mpch, on a mesh of $128^3$ cells, $\Delta L=3.9$ \mpch. We select the 375\,000 most massive CompaSO halos, with at least 508--512 particles depending on the box, i.e. $M\geq1.1\times10^{12}\,h^{-1}\,{\rm M}_\odot$, and $\bar n=3\times10^{-3}\,h^3\,{\rm Mpc}^{-3}$ and $\langle n\rangle=0.18$ per cell, with 88\% of the cells empty. The cosmic variance is measured from 1883 small simulations with the same selection; 189 of them, \texttt{ph3000} included, have their initial conditions available, and these are the boxes of the mocks of Sect.~\ref{sec:cov}; the 25 base boxes include \texttt{ph000}.

In both cases, the initial density field of the simulation, Fourier-truncated to the mesh and scaled to $z=0$ with the growth of the simulation, provides the reference initial conditions: the initial conditions of the model are those of the simulation, downsampled to the mesh. For the tests with the $N$-body matter field, the matter field of the simulation is the nearest-grid-point assignment of the 3\% subsample of its particles. A script that reproduces the meshes of counts from the public AbacusSummit catalogues is released with this paper.

\section{Results}
\label{sec:results}

Table~\ref{tab:models} summarises the models whose results are shown.

\begin{table}
\centering
\caption{\label{tab:models} Models of this paper. All parameters are learned at the initial conditions of the reference box by maximising the composite likelihood, except where stated.}
\footnotesize
\begin{tabular}{@{}p{0.19\textwidth}p{0.37\textwidth}p{0.37\textwidth}@{}}
\toprule
 & coarse mesh & fine mesh\\
\midrule
box, cells, reference & $(2\,h^{-1}{\rm Gpc})^3$, $128^3$, \texttt{ph000} & $(0.5\,h^{-1}{\rm Gpc})^3$, $128^3$, \texttt{ph3000}\\
gravity & A3LPT-\MAS & rA3LPT-\MAS{} (ridging, vorticity)\\
deterministic bias & 7 groups, tidal, $\Gamma_3$, $\nabla^2\delta$, $b_L$ & 16 regions, kernel, tidal, two $\Gamma_3$, $\nabla^2\delta$, $w_4$, $b_L$, environment (Sect.~\ref{sec:nonlocal})\\
per-cell distribution & TNB$\gamma\varepsilon$; lognormal mixture in knots$^a$ & CMP$\gamma$\\
parameters & 72 & 168\\
noise of the mocks & copula, 4 latent spectra & copula, 4 latent spectra\\
mock mean densities & fixed to the reference & responding, Eq.~(\ref{eq:normresp})\\
results & Sects.~\ref{sec:global}--\ref{sec:cov}, App.~\ref{app:web} & Sects.~\ref{sec:global}--\ref{sec:cov}, App.~\ref{app:web}\\
\midrule
variants & $c_2$ adjusted to the bispectrum$^b$ (App.~\ref{app:bispall}) & fixed mean densities (Sects.~\ref{sec:corrnoise}, \ref{sec:cov})\\
 & $N$-body matter field (App.~\ref{app:dm}) & $N$-body matter field (App.~\ref{app:dm})\\
\bottomrule
\end{tabular}
\tablefoot{$^a$ Used in the draws only; its two numbers were chosen with the cumulants of the knots over the 25 boxes. $^b$ $c_2=-0.20$ instead of $-0.23$ with the other parameters held, a summary-statistic correction to the field-calibrated solution, used only in Appendix~\ref{app:bispall}.}
\end{table}

\subsection{Contribution of the bias and likelihood terms}
\label{sec:ladder}

Table~\ref{tab:ladder} lists the improvement of the likelihood brought by each term of the bias and of the per-cell likelihood, given the gravity solver of each resolution, with the remaining parameters recalibrated. On the coarse mesh all the terms retained exceed the penalty of their parameters, $\tfrac12\ln N_{\rm c}\simeq7.3$ per parameter, by large factors. On the fine mesh the nonlocal terms of Sect.~\ref{sec:nonlocal} improve $\ln\mathcal L$ by 296 for 32 parameters, above their total penalty of 234; individually, the first copy of the $\Gamma_3$ terms and the coupling term exceed it, while the copies of $s^2$ and $\nabla^2\delta$ and the second scale improve $\ln\mathcal L$ by less than their penalty but are retained because they remove the deficit of the bispectrum in the dense environments (Sect.~\ref{sec:webstats}), a statistic that the calibration does not use. The variants not retained are listed in Sect.~\ref{sec:choices}. The values were measured at the stage of the model at which each term was introduced.

\begin{table}
\centering
\caption{\label{tab:ladder} Improvement of the halo likelihood per term at the true initial conditions, for the gravity solver of each resolution.}
\small
\begin{tabular}{lrr}
\toprule
term & parameters & $\Delta\ln\mathcal L$\\
\midrule
\multicolumn{3}{l}{\emph{coarse mesh, A3LPT-\MAS, TNB$\gamma\varepsilon$}}\\
fuzzy web averaged from $\lambda_0\simeq0$ & 0 & 14100\\
joint normalisation of the regions & 0 & 6300\\
$\Gamma_3$ term, $c_{st}$ per $\Phi$ class & 4 & 406\\
large-scale term, $b_L$ per $\Phi$ class & 4 & 384\\
$\lambda$-dependent tilt, $\varepsilon_a$ & 4 & 315\\
\midrule
\multicolumn{3}{l}{\emph{fine mesh, rA3LPT-\MAS, CMP$\gamma$}}\\
CMP instead of Poisson & 16 & 6625\\
kernel, Eq.~(\ref{eq:kernel}) & 3 & 671\\
density-dependent dispersion, $\gamma_a$ & 4 & 555\\
copies of $\hat s\hat t$, $\hat s\hat t^{\,v}$ at $R_1$ & 8 & 163\\
copies of $\hat s^2$, $\widehat{\nabla^2\delta}$ at $R_1$ & 8 & 52\\
copies of $\hat s^2$, $\hat s\hat t$, $\widehat{\nabla^2\delta}$ at $R_2$ & 12 & 51\\
coupling $\tanh(\ln\rho)\,\hat\delta_{R_2}$ & 4 & 31\\
\bottomrule
\end{tabular}
\tablefoot{Penalty of one parameter: $\frac12\ln N_{\rm c}=7.3$. Final value of $-\ln\mathcal L$ on the fine mesh: $2.498584\times10^6$, against $2.498880\times10^6$ without the nonlocal terms.}
\end{table}

\paragraph{Normalisation of the regions.} With the amplitudes normalised separately for each group, the expected counts on the coarse mesh exceed the halo counts by 2.1\% over the box and by 2--4\% in each group. With each region normalised separately, the total is exact, but the ratio of counts to expected counts follows the $\delta$ level within every $\Phi$ class, 0.91, 0.95, 1.01 and 1.07 from the lowest to the highest level, Eq.~(\ref{eq:normerr}). With the joint normalisation every ratio is unity. Since $\partial\ln P(n)/\partial\ln\lambda\simeq(n-\lambda)/(1+\lambda/\beta)$, a mean density 2\% too high inflates the high-count tail of the counts-in-cells distribution by 10--25\% in sheets and filaments, where $\lambda\simeq3$--7. The joint normalisation reduces the $\chi^2$ of the counts-in-cells distribution in the four $\Phi$ classes from 1797 to 187 for 28 bins; a free steepness of the thresholds per group had left the tail unchanged.

\subsection{Global statistics}
\label{sec:global}

\begin{figure}[tbp]
\centering
\figorbox{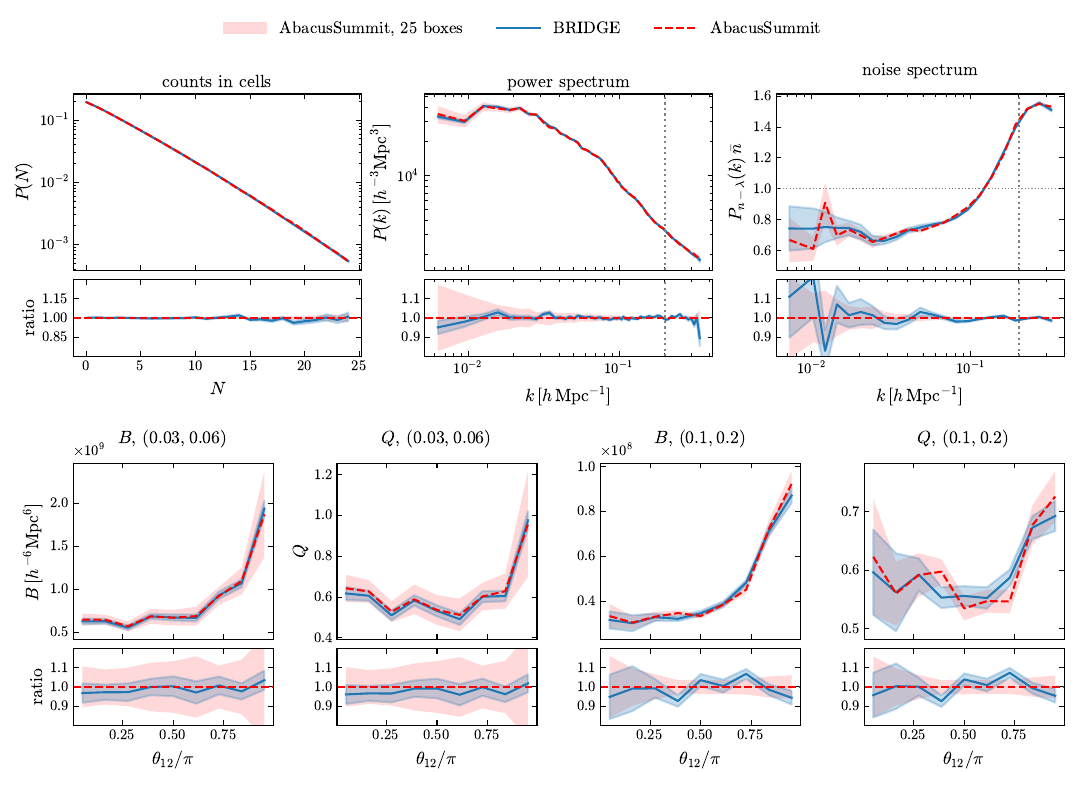}{\textwidth}
\caption{Global statistics of the halo counts on the coarse mesh, reference box \texttt{ph000} at its true initial conditions: AbacusSummit halos (red dashed) and 40 copula draws of BRIDGE (blue, mean and $1\sigma$), with the cosmic variance of 25 AbacusSummit boxes (red band). Top: counts-in-cells distribution, power spectrum and noise spectrum of the residuals in Poisson units; bottom: bispectrum and reduced bispectrum for $(k_1,k_2)=(0.03,0.06)$ and $(0.1,0.2)$ \hmpc. Below each panel: ratio to the halos. Dotted: Nyquist wavenumber and Poisson value.}
\label{fig:globalbig}
\end{figure}

\begin{figure}[tbp]
\centering
\figorbox{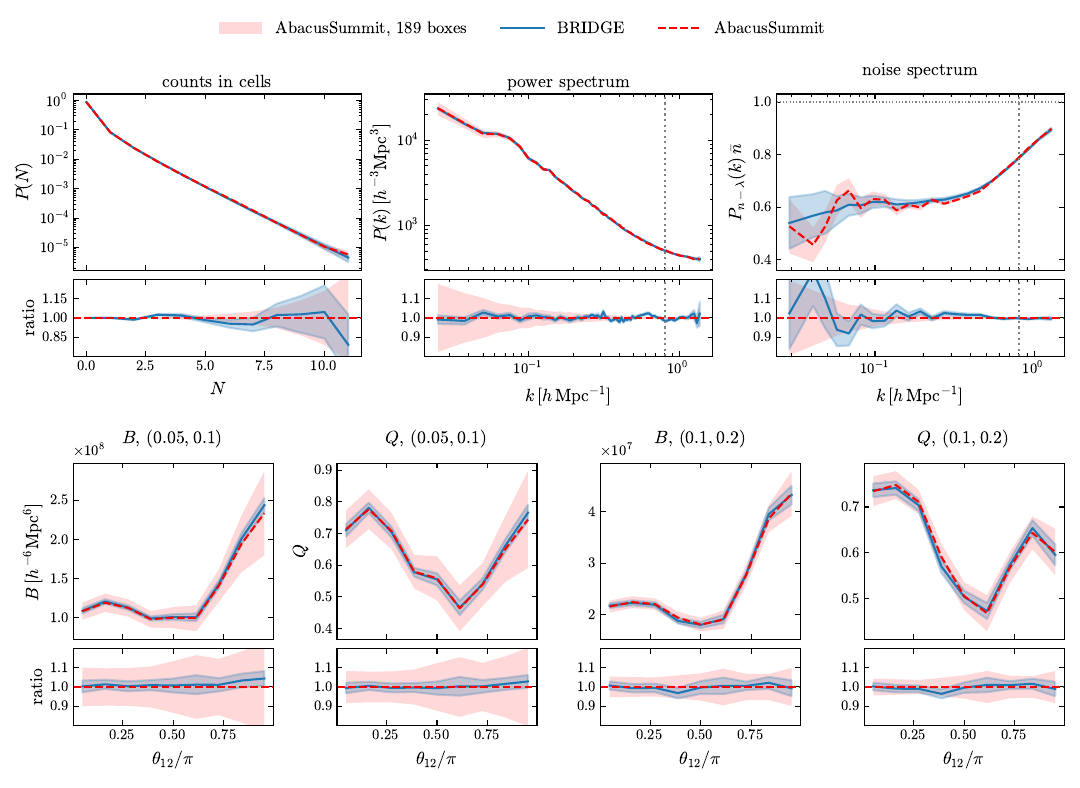}{\textwidth}
\caption{As Fig.~\ref{fig:globalbig}, fine mesh, reference box \texttt{ph3000}, with the cosmic variance of 1883 AbacusSummit boxes; triangles $(k_1,k_2)=(0.05,0.1)$ and $(0.1,0.2)$ \hmpc.}
\label{fig:globalsmall}
\end{figure}

Figures~\ref{fig:globalbig} and \ref{fig:globalsmall} compare the halos of the reference boxes with 40 copula draws of the calibrated model at the true initial conditions in the statistics of all tracers: the counts-in-cells distribution, the power spectrum, the noise spectrum $P_{n-\lambda}(k)\,\bar n$ of the residuals around the expected counts in units of the Poisson value, and the bispectrum $B$ and the reduced bispectrum $Q$ of two triangle configurations. The red bands show the cosmic variance of each statistic of the halos, the relative scatter over the AbacusSummit ensembles of 25 and 1883 boxes. All the statistics are measured on the counts with the same estimators for the halos and for the mocks: $\delta=n/\bar n-1$ including shot noise, without deconvolution of the mass assignment, in bins of the fundamental frequency.

On both meshes every global statistic of the mocks agrees with that of the halos within the cosmic variance. The counts-in-cells distribution agrees to about 1\% up to the largest counts, and the mean ratio of the power spectra up to $k_{\rm Ny}/\sqrt3$ is 1.000 on both meshes. On the fine mesh the bispectrum and the reduced bispectrum agree within 4.4\% for $(k_1,k_2)=(0.05,0.1)$ \hmpc{} and within 3.6\% for $(0.1,0.2)$ \hmpc{} at all angles, the reduced bispectrum of the first triangle within 2.9\%. On the coarse mesh they agree within 4\% for $(0.03,0.06)$ \hmpc; the largest deviation of all the global statistics is that of the triangle $(0.1,0.2)$ \hmpc, between $-7\%$ at $\theta_{12}\simeq0.4\pi$ and $+7\%$ at $\theta_{12}\simeq0.7\pi$, inside the cosmic variance of a single box. The noise of the halos is not white: it is sub-Poisson on large scales, at about 0.65 (coarse) and 0.6 (fine) of the Poisson value, and rises towards the scale of the cells, to 1.55 on the coarse mesh and 0.9 on the fine mesh, where exclusion keeps it below Poisson; the copula draws follow it on both meshes beyond the first few bins, which contain few modes: within 3\% on the coarse mesh, and on the fine mesh within 4\%, 2--4\% high at $k\simeq0.08$--0.3 \hmpc{} and within 1\% towards the Nyquist frequency, while every cell keeps its per-cell distribution; draws that are independent from cell to cell would have a flat noise spectrum and overpredict the power spectrum where the noise is sub-Poisson (Appendix~\ref{app:white}). The same statistics in each class of the cosmic web, where the tests are more demanding and the remaining deviations appear, are shown in Appendix~\ref{app:web}.

\subsection{Visual inspection and correlation with the halos}
\label{sec:halocorr}

\begin{figure}[tbp]
\centering
\figorbox{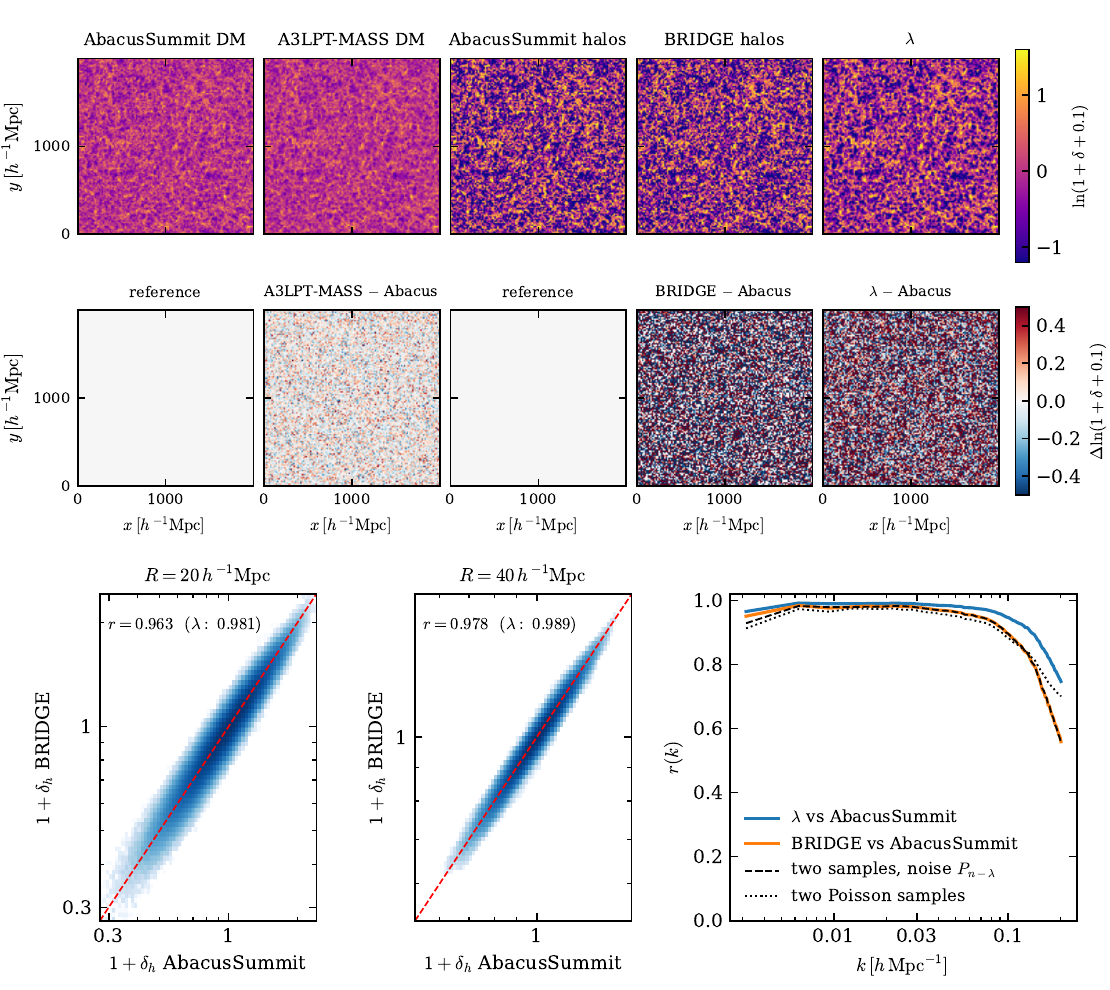}{\textwidth}
\caption{Model and simulation at the same initial conditions, coarse mesh, reference box \texttt{ph000}. Top: one slice of the matter field of AbacusSummit (nearest-grid-point assignment of the particle subsample) and of the A3LPT-MASS solver, of the AbacusSummit halos, of the halos of one copula draw of BRIDGE and of the expected counts $\lambda$, as $\ln(1+\delta+0.1)$; middle: residuals with respect to AbacusSummit. Bottom: joint distribution of the counts of the draw and of the halos smoothed with Gaussians of $R=20$ and 40 \mpch, with the Pearson coefficient $r$ (in brackets for $\lambda$), and cross-correlation coefficient $r(k)$ of the draw and of $\lambda$ with the halos. Dashed: $1-P_{n-\lambda}/P$, two discrete samples with the noise spectrum of the halos around the expected counts; dotted: the same for Poisson noise, $1-1/(\bar nP)$.}
\label{fig:halocorrbig}
\end{figure}

\begin{figure}[tbp]
\centering
\figorbox{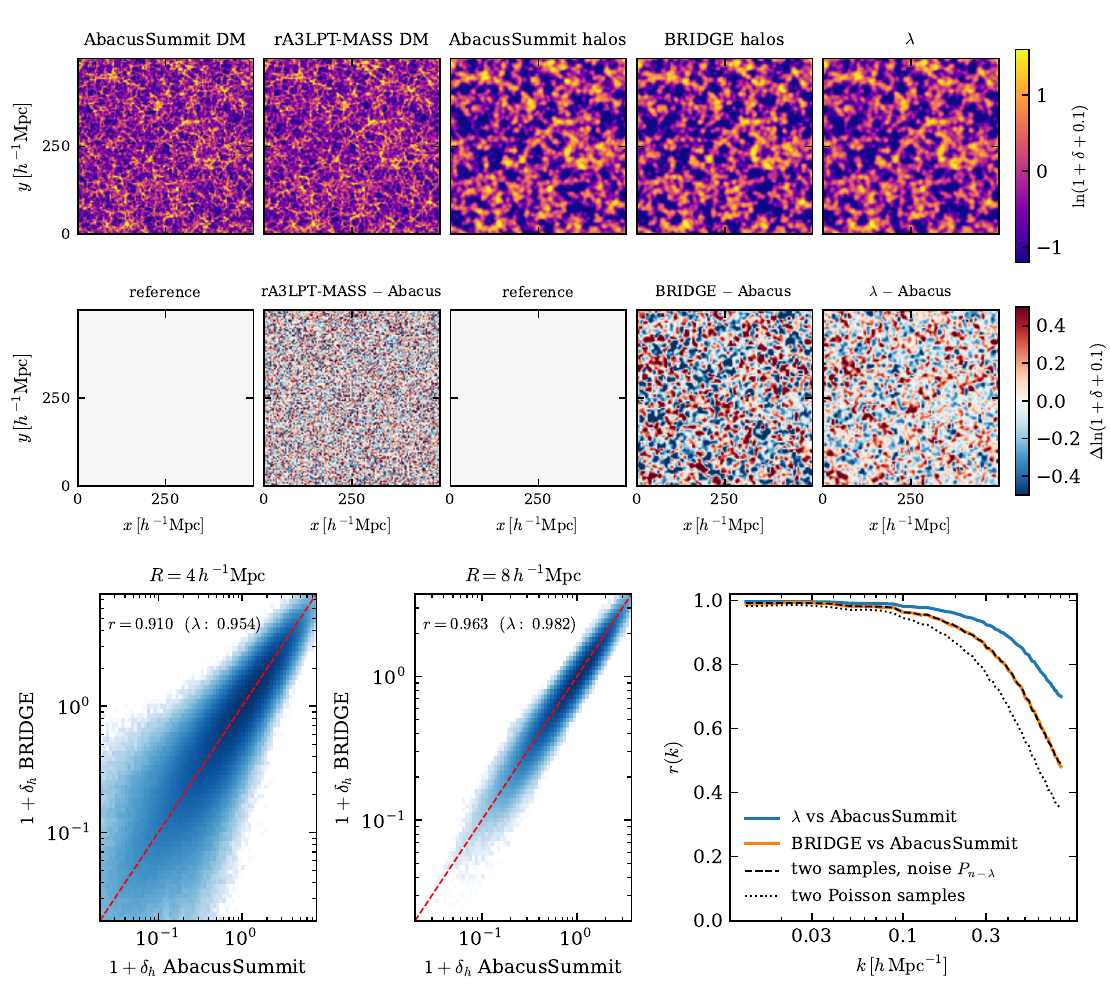}{\textwidth}
\caption{As Fig.~\ref{fig:halocorrbig}, fine mesh, reference box \texttt{ph3000}, with the rA3LPT-MASS solver. In the slices, the halos and $\lambda$ are smoothed with a Gaussian of 4 \mpch{} (0.18 halos per cell); the joint distributions use $R=4$ and 8 \mpch.}
\label{fig:halocorrsmall}
\end{figure}

Figures~\ref{fig:halocorrbig} and \ref{fig:halocorrsmall} compare the reference boxes and the model at the same initial conditions cell by cell. In a slice, the matter field of the solver reproduces the cosmic web of the simulation, and the halos of one copula draw and the expected counts $\lambda$ reproduce the halos of the simulation structure by structure. The residuals of the matter field are small and show no structure; those of the halos are dominated by their discreteness. Smoothed with Gaussians of 20 and 40 \mpch{} on the coarse mesh, the counts of a draw and of the halos have correlation coefficients 0.963 and 0.978, and the expected counts 0.981 and 0.989; with 4 and 8 \mpch{} on the fine mesh, 0.910 and 0.963 for the draw and 0.954 and 0.982 for $\lambda$. The draws contain 7\,986\,628 and 374\,358 halos, against 8\,000\,000 and 375\,000 in the simulations.

The cross-correlation coefficient $r(k)$ of a draw with the halos quantifies this scale by scale, and turns the noise spectrum of Sect.~\ref{sec:global} into a statement about information. For two discrete samples of the same expected counts whose residuals have the noise spectrum $P_{\rm noise}$, $r(k)=1-P_{\rm noise}(k)/P(k)$, with $P$ the power spectrum of the halos including their noise: a draw cannot correlate with the halos more than this unless its noise is correlated with theirs. With $P_{\rm noise}=P_{n-\lambda}$, the noise spectrum of the halos around the expected counts of the model, the draws reach this value at all scales, within 0.004 on the fine mesh and 0.001 on the coarse mesh: $r=0.981$, 0.962, 0.918 and 0.694 at $k=0.05$, 0.1, 0.2 and 0.5 \hmpc{} on the fine mesh, and 0.964, 0.895 and 0.559 at $k=0.05$, 0.1 and 0.2 \hmpc{} on the coarse mesh. Given the model, the mock tracers therefore carry all the information on the expected counts that the stochasticity of the halos allows. This is in general more than Poisson tracers would carry, for which $r(k)=1-1/[\bar n P(k)]$. On the fine mesh, where the noise of the halos is sub-Poisson at all scales, the draws exceed the Poisson value everywhere, with 0.694 against 0.558 at $k=0.5$ \hmpc. On the coarse mesh they exceed it up to $k\simeq0.1$ \hmpc{} and fall below it towards the Nyquist wavenumber, where the noise of the halos becomes super-Poisson, with 0.559 against 0.700 at $k=0.2$ \hmpc. The expected counts themselves, free of noise, reach $r=0.835$ (fine, $k=0.5$ \hmpc) and 0.747 (coarse, $k=0.2$ \hmpc). Since the reference value is computed with the noise of the halos around the expected counts of the model, the agreement of the draws with it tests the stochastic model given the deterministic one; the accuracy of the deterministic model is measured by the correlation of $\lambda$ with the halos and by the statistics of Sect.~\ref{sec:global}.

\subsection{Residuals and deterministic correlations}
\label{sec:resid}

\begin{figure}[tbp]
\centering
\figorbox{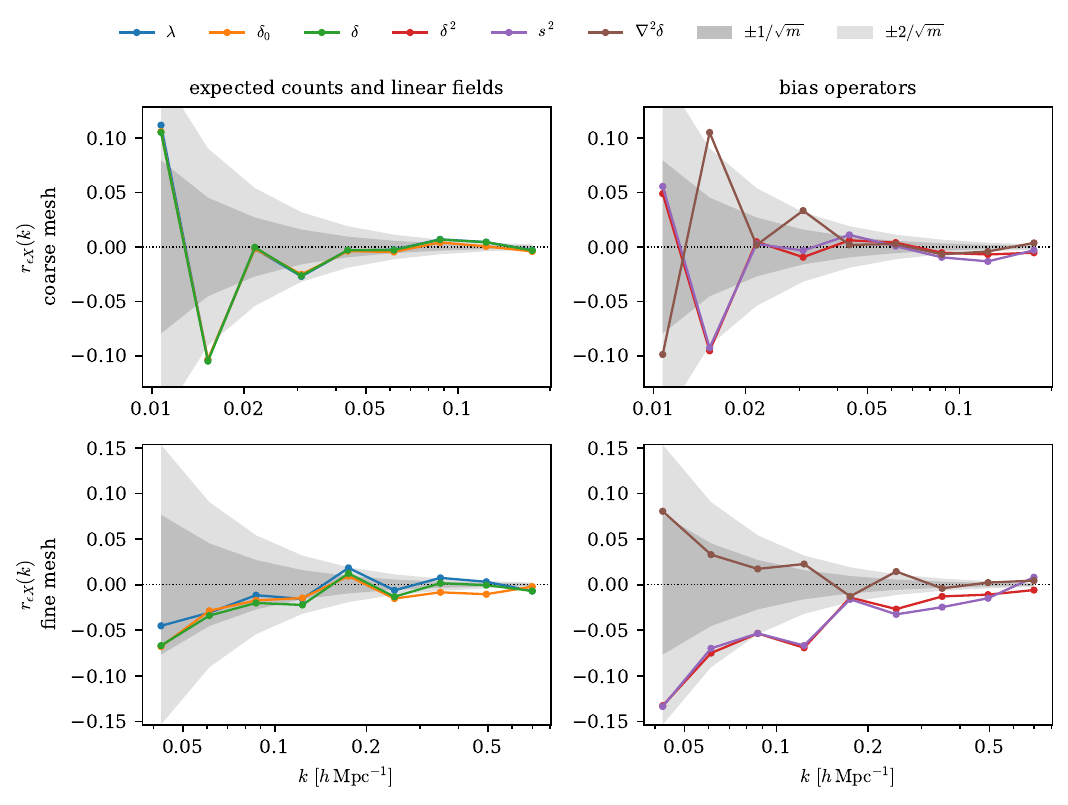}{\textwidth}
\caption{Cross-correlation coefficient of the residuals $\epsilon=n-\lambda$ of the reference halos with the expected counts $\lambda$, the initial density field $\delta_0$ and the operators $\delta$, $\delta^2$, $s^2$ and $\nabla^2\delta$ of the matter field of the solver, at the reference initial conditions, coarse mesh (top) and fine mesh (bottom). Grey: $\pm1/\sqrt m$ and $\pm2/\sqrt m$, the scatter expected without correlation for $m$ modes per shell; shells with fewer than 100 modes are not shown.}
\label{fig:resid}
\end{figure}

Reproducing the noise spectrum of the residuals $\epsilon=n-\lambda$ does not show that they are free of deterministic contributions that the bias misses: since $P_{nn}=P_{\lambda\lambda}+P_{\epsilon\epsilon}+2P_{\lambda\epsilon}$, a residual correlated with the expected counts, with the initial conditions or with a bias operator would be described by the copula as noise, which is harmless for mocks of the same kind but would bias a field-level inference. We therefore measure the cross-correlation coefficient $r_{\epsilon X}(k)$ of the residuals of the reference halos with $X=\lambda$, with the initial density field $\delta_0$ and with the operators $\delta$, $\delta^2$, $s^2$ and $\nabla^2\delta$ of the matter field of the solver (Fig.~\ref{fig:resid}); in the absence of correlation $r_{\epsilon X}$ scatters by $1/\sqrt{m}$ in a shell of $m$ modes. On the coarse mesh, at $k\geq0.02$ \hmpc, $|r_{\epsilon X}|\leq0.007$ for $\lambda$, $\delta_0$, $\delta$, $\delta^2$ and $\nabla^2\delta$, and up to 0.011 for $s^2$. With millions of modes these values are formally significant, $\chi^2$ per shell of 3--7 instead of 1, but they explain at most $r^2\simeq10^{-4}$ of the power of the residuals; cell by cell the Pearson coefficients are below 0.002 in absolute value. The response of the residuals to the expected counts, $P_{\epsilon\lambda}/P_{\lambda\lambda}$, is within $\pm0.006$ at $k\geq0.02$ \hmpc{} and 1--2\% at $k=0.01$--0.016 \hmpc, the few modes in which the reference box is not fully fitted (Sect.~\ref{sec:cov}). On the fine mesh the residuals do contain a deterministic component on large scales. At $k=0.04$--0.1 \hmpc{} they are anticorrelated with $\delta^2$ and $s^2$, with $r_{\epsilon X}$ between $-0.05$ and $-0.13$, beyond twice the noise up to $k\simeq0.13$ \hmpc, while the correlations with $\lambda$, $\delta_0$ and $\delta$, $-0.01$ to $-0.07$, stay within about twice the noise; the former amount to up to 2\% of the power of the residuals at these scales, which is small compared with $P_{\lambda\lambda}$; at $k\geq0.2$ \hmpc{} $|r_{\epsilon X}|\leq0.017$, and cell by cell the Pearson coefficients are below 0.004. The sign means that on large scales the halos respond less to the square of the density and to the shear than the model, which agrees with the excess of 2--4\% of the mean bispectrum of the triangle $(0.05,0.1)$ \hmpc{} over the 189 boxes (Sect.~\ref{sec:cov}); $\delta^2$ and $s^2$ are strongly correlated on these scales, so that their contributions are not to be added, and the two signals are consistent with one missing direction, a second-order response to the long modes, although the data do not single out one operator that would remove it. The term $2P_{\lambda\epsilon}$, which vanishes in expectation for draws from a model with the correct conditional mean, amounts to $-1.4\pm1.2\%$ of $P_{nn}$ at $k\simeq0.05$ \hmpc{} and to less than 0.7\% at $k=0.08$--0.3 \hmpc{} on the fine mesh, and to between $-0.9$ and $+0.4\%$ at $k=0.013$--0.15 \hmpc{} on the coarse mesh, comparable with its noise; it rises to 1.3\% only at $k\simeq0.4$ \hmpc{} on the fine mesh, where the noise makes up a fifth of $P_{nn}$. On the coarse mesh the copula therefore describes an effective stochasticity, with deterministic correlations below a few $10^{-3}$. On the fine mesh it also absorbs this small large-scale component: the copula does not reproduce an omitted deterministic response, since the draws have no cross term with $\lambda$, but the component is small and the ensemble statistics of the mocks, which are the relevant validation, agree in every test (Sect.~\ref{sec:cov}); in a field-level inference this component would be attributed to the initial conditions, and a second-order term in the long modes, analogous to $b_L$ for $\delta_L^2$ or $s_L^2$, would have to be added.

\subsection{The role of the gravity solver}
\label{sec:dmres}

\begin{figure}[tbp]
\centering
\figorbox{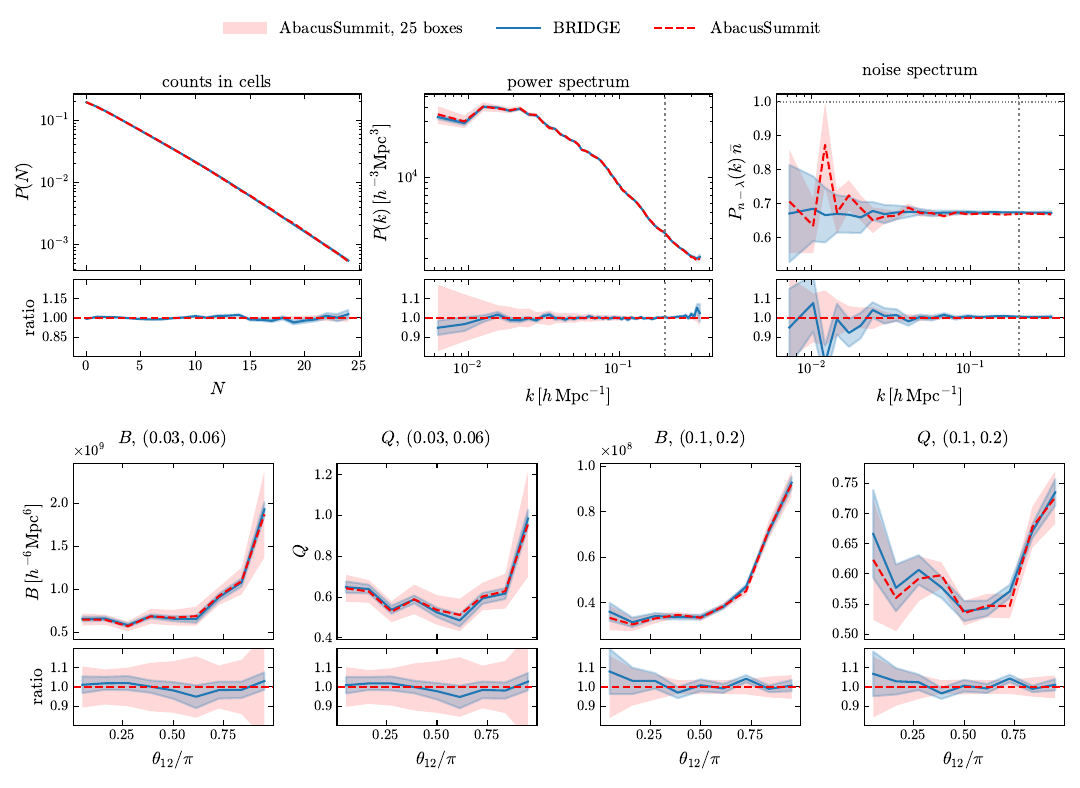}{\textwidth}
\caption{As Fig.~\ref{fig:globalbig}, coarse mesh, with the $N$-body matter field instead of the gravity solver: bias recalibrated with the same terms, white CMP$\gamma$ draws.}
\label{fig:dmglobalbig}
\end{figure}

\begin{figure}[tbp]
\centering
\figorbox{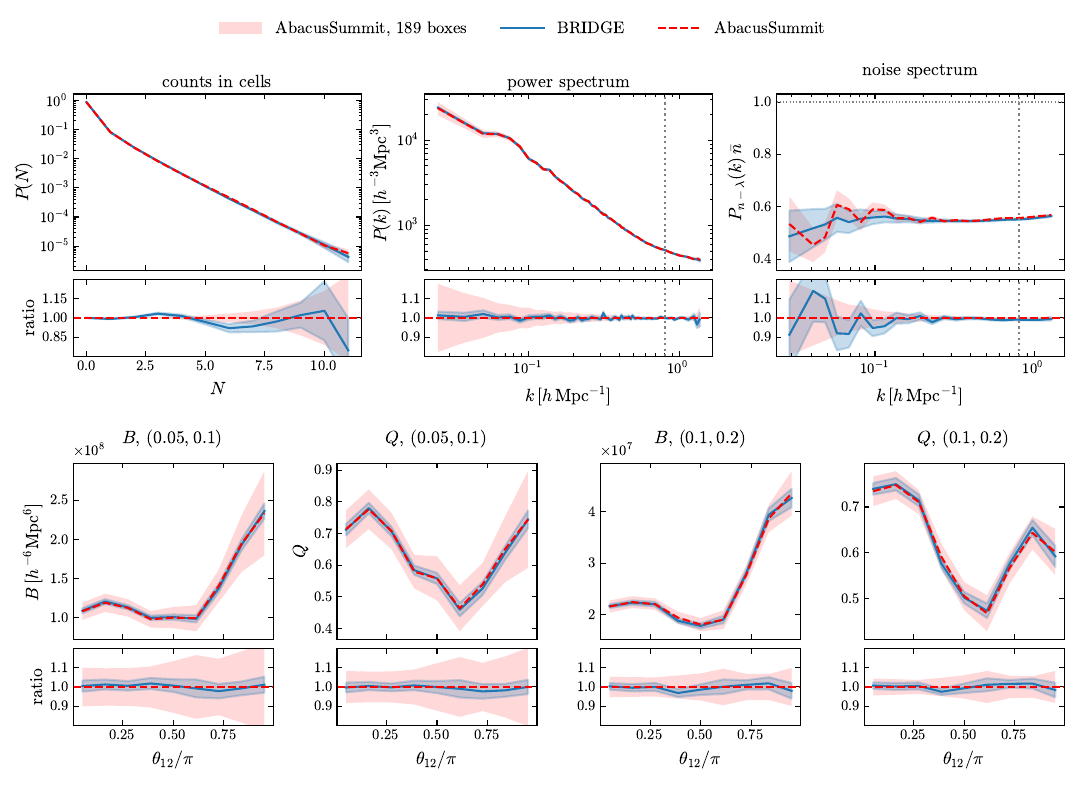}{\textwidth}
\caption{As Fig.~\ref{fig:globalsmall}, fine mesh, with the $N$-body matter field instead of the gravity solver: bias recalibrated with the same terms, copula fitted to the residuals of the $N$-body field.}
\label{fig:dmglobalsmall}
\end{figure}

Replacing the matter field of the solver by that of the simulation and recalibrating the same bias terms improves $\ln\mathcal L$ by $6.7\times10^5$ on the coarse mesh and $1.24\times10^5$ on the fine mesh (Appendix~\ref{app:dm}). This gain combines two effects that the comparison does not separate, the accuracy of the gravity and the structure below the mesh: the $N$-body field is evolved from $54^3$ (coarse) and $13.5^3$ (fine) particles per cell and contains the structure below the mesh, which the initial conditions downsampled to the mesh do not, while the approximate solvers that we tried on the same mesh differ by a few hundred at most, e.g. 204 between the ridging step with and without a smoothed-particle estimate of the density and about 50 for the ridging step itself on the fine mesh, and particle-mesh solvers run on the same mesh gave worse results than the LPT-based ones; we therefore attribute most of the gain to the resolution, which an $N$-body run from the initial conditions downsampled to the mesh would test directly. For the field-level likelihood the accuracy of the matter field is therefore crucial, but on a given mesh it is limited by the resolution of the initial conditions, not by the solver: with cells of 3.9 \mpch{} or larger a precise gravity solver does not beat an approximate one, whereas at higher resolution it does. The global statistics stay within the cosmic variance with either matter field (Figs.~\ref{fig:dmglobalbig} and \ref{fig:dmglobalsmall}). What changes is the noise: with the $N$-body field the noise of the halos around the expected counts is white, flat at 0.67 of the Poisson value on the coarse mesh in every class and at about 0.55 on the fine mesh, while with the approximate solvers it is sub-Poisson on large scales and rises towards the cells (Sect.~\ref{sec:global}). The colour of the noise is the imprint of the deterministic errors of the solver, which are spatially correlated and which the bias does not describe; the correlated noise of the mock tracers absorbs them, and with it the approximate solver reproduces the statistics of the halos. This is the setup of mock production and of field-level inference, where the matter field has to be computed from the initial conditions.

Per class of the cosmic web the $N$-body field does not do better than the solver, and on the fine mesh it does worse with the same bias terms (Appendix~\ref{app:dm}): the nonlocal terms were chosen with the approximate solver, and the two together reproduce the environments better than the exact matter field.

\subsection{Covariance matrices}
\label{sec:cov}

A mock catalogue has to reproduce not only the mean statistics of the reference but their covariance. We produce one mock per AbacusSummit box, from the initial conditions of that box downsampled to the mesh, with the parameters learned at the initial conditions of the reference box and applied unchanged, and the same per-cell draw as in the posterior predictive checks. We compare the covariance of the halo power spectrum, of the reduced bispectrum for the two triangle configurations ($Q_1$: $k_1=0.1$, $k_2=0.2\,h\,{\rm Mpc}^{-1}$; $Q_2$: $k_1=0.03$, $k_2=0.06\,h\,{\rm Mpc}^{-1}$ on the coarse mesh and $k_1=0.05$, $k_2=0.1\,h\,{\rm Mpc}^{-1}$ on the fine one), of the first four cumulants of the counts ($\kappa$) and of the four cumulants in each class of the bias web ($\kappa_c$) with those of the AbacusSummit ensembles, measured with the same estimators: the 25 base boxes on the coarse mesh and the 189 small boxes whose initial conditions are available on the fine mesh. On the fine mesh the mean density of every region follows the realisation, Eq.~(\ref{eq:normresp}); on the coarse mesh it is fixed to that of the reference. Because the mocks and the simulations share their initial conditions, the cosmic variance of the large modes is common to both, and the comparison is more precise than one between independent ensembles of the same size.

\begin{figure}[tbp]
\centering
\figorbox{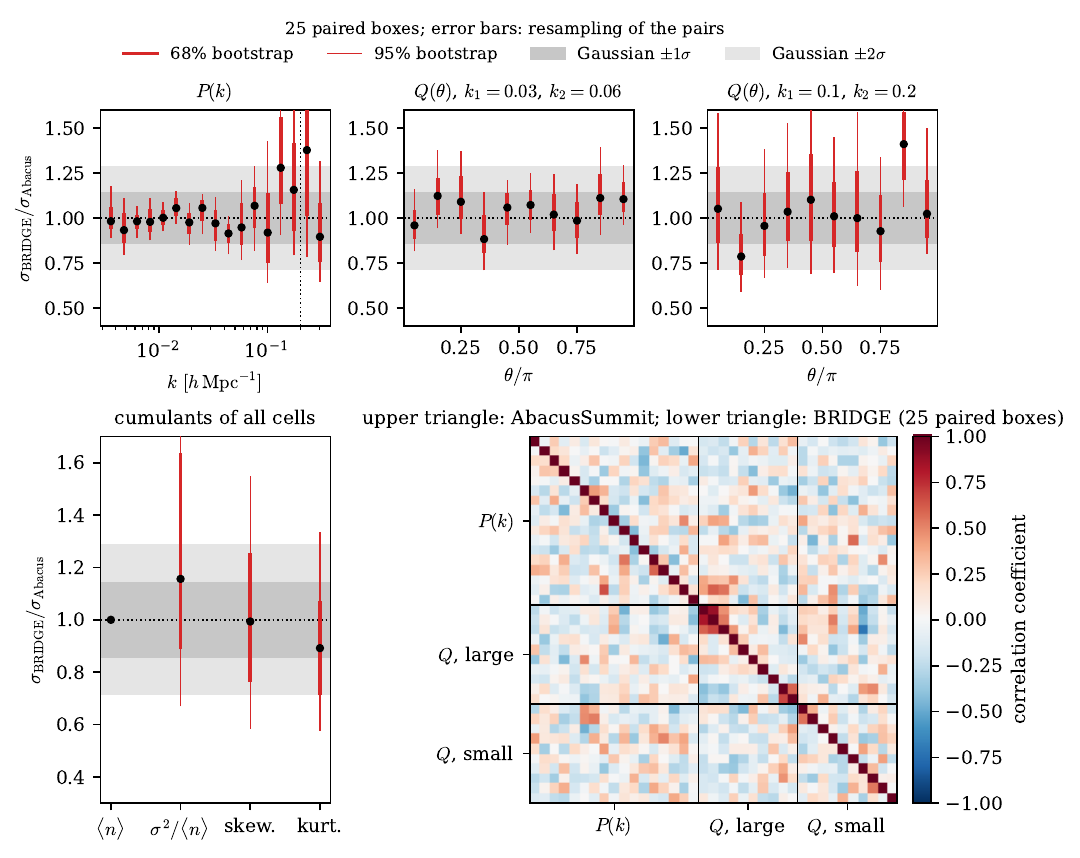}{\textwidth}
\caption{Covariance of the mocks of BRIDGE against AbacusSummit for the statistics of all tracers, coarse mesh: 25 boxes with the same initial conditions and the parameters learned on \texttt{ph000}. Ratio of the standard deviations of the power spectrum, of the reduced bispectrum of the two triangles and of the cumulants of the counts, with 68\% and 95\% bootstrap intervals over the pairs of boxes and the expected scatter of the ratio (grey bands), and the correlation matrix of $P(k)$ and $Q$ (upper triangle: AbacusSummit; lower triangle: BRIDGE). The cumulants per class are in Appendix~\ref{app:web}.}
\label{fig:covglobal}
\end{figure}

\begin{figure}[tbp]
\centering
\figorbox{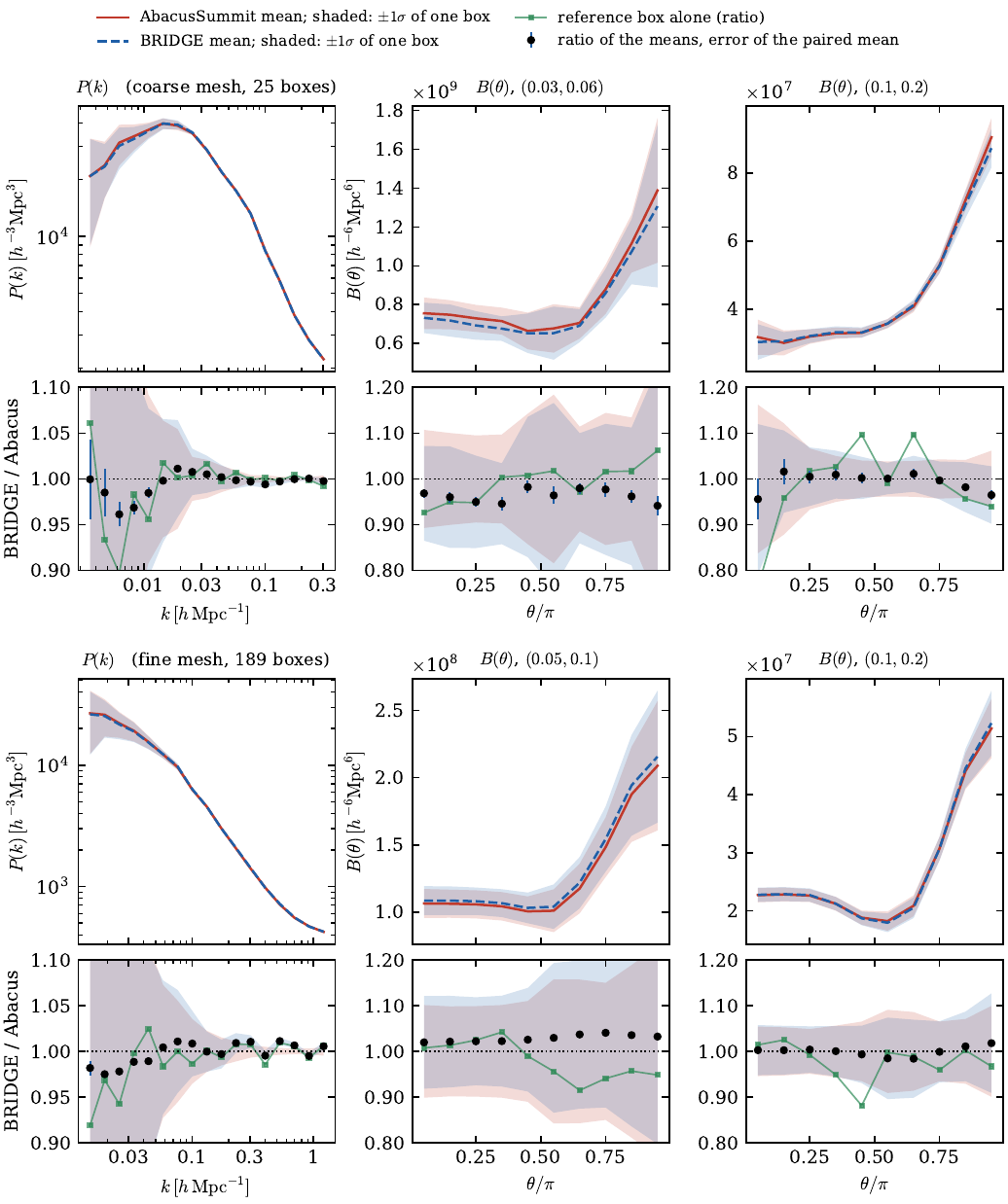}{\textwidth}
\caption{Mean statistics of the mocks of BRIDGE and of the paired AbacusSummit boxes, coarse mesh (25 boxes, parameters learned on \texttt{ph000}) and fine mesh (189 boxes, parameters learned on \texttt{ph3000}): power spectrum and bispectrum of the large-scale and of the small-scale triangle. Upper panels: mean of AbacusSummit (red, solid) and of BRIDGE (blue, dashed), with the $\pm1\sigma$ scatter of a single box (shaded). Lower panels: ratio of the means with the error of the paired mean, in which the cosmic variance common to a mock and its box cancels, the $\pm1\sigma$ scatter of a single box relative to the mean of AbacusSummit (shaded), and the ratio for the reference box alone (green).}
\label{fig:mean}
\end{figure}

On the coarse mesh the standard deviations agree within the scatter expected from 25 boxes, $\pm[2(N-1)]^{-1/2}=\pm14\%$ (Fig.~\ref{fig:covglobal}): of the 40 standard deviations of the power spectrum, the reduced bispectra and the cumulants of all cells, only one angle of $Q_1$ has a 95\% bootstrap interval that excludes unity, as expected by chance at this level. The standard deviations of the cumulants of all cells have ratios 1.15, 0.99 and 0.89 for $\sigma^2/\langle n\rangle$, the skewness and the kurtosis, compatible with unity ($\langle n\rangle$ is fixed). The median ratio of the standard deviations of the cumulants of all cells is 0.99. Per class (Appendix~\ref{app:covclass}), one of the 16 standard deviations of the cumulants has a 95\% interval that excludes unity, and their median ratio is 1.02; the standard deviations of the mean counts per class have ratios $\sigma_{\rm BRIDGE}/\sigma_{\rm Abacus}=1.04$, 1.01, 1.03 and 1.13 from voids to knots. The median ratios of the standard deviations are 0.98 for the power spectrum and 1.02 and 1.07 for the reduced bispectrum of the triangles $(0.1,0.2)$ and $(0.03,0.06)$ \hmpc. The mocks follow the individual boxes: the power spectra of a mock and of its box are correlated over the ensemble with coefficients 0.92--0.97 at every $k$, and the large-scale bispectrum with 0.69--0.95, while $Q_1$ and the cumulants, dominated by the shot noise of each box, are not. The correlation matrices agree within the noise of their estimate in every block (Table~\ref{tab:cov}). The total number of halos is the same in every AbacusSummit box, since the sample is defined at fixed number density, and we fix the total number of every mock to that of its box, removing halos at random or adding them with probability proportional to $\lambda$; the change, a few $10^{-4}$ of the halos, leaves every block of Table~\ref{tab:cov} within 0.03 of its value without the constraint, except for the global cumulants. The entries of $\langle n\rangle$, constant in both, are excluded. Averaged over the 25 paired boxes, where the cosmic variance of the large modes cancels (Fig.~\ref{fig:mean}), the mocks have 3--4\% less power at $k=0.006$--0.008 \hmpc{} ($2.8\sigma$ and $3.9\sigma$ of the paired mean), agree within 1.5\% at all larger $k$, and have a bispectrum 2--6\% lower for $(0.03,0.06)$ \hmpc{} (4\% on average), as the reduced bispectrum, and within 4\% for $(0.1,0.2)$ \hmpc, an order of magnitude below the cosmic variance of a single box at these scales; the response of the model to the largest modes is constrained by the inference of the initial conditions, which will be investigated in future work.

\begin{figure}[tbp]
\centering
\figorbox{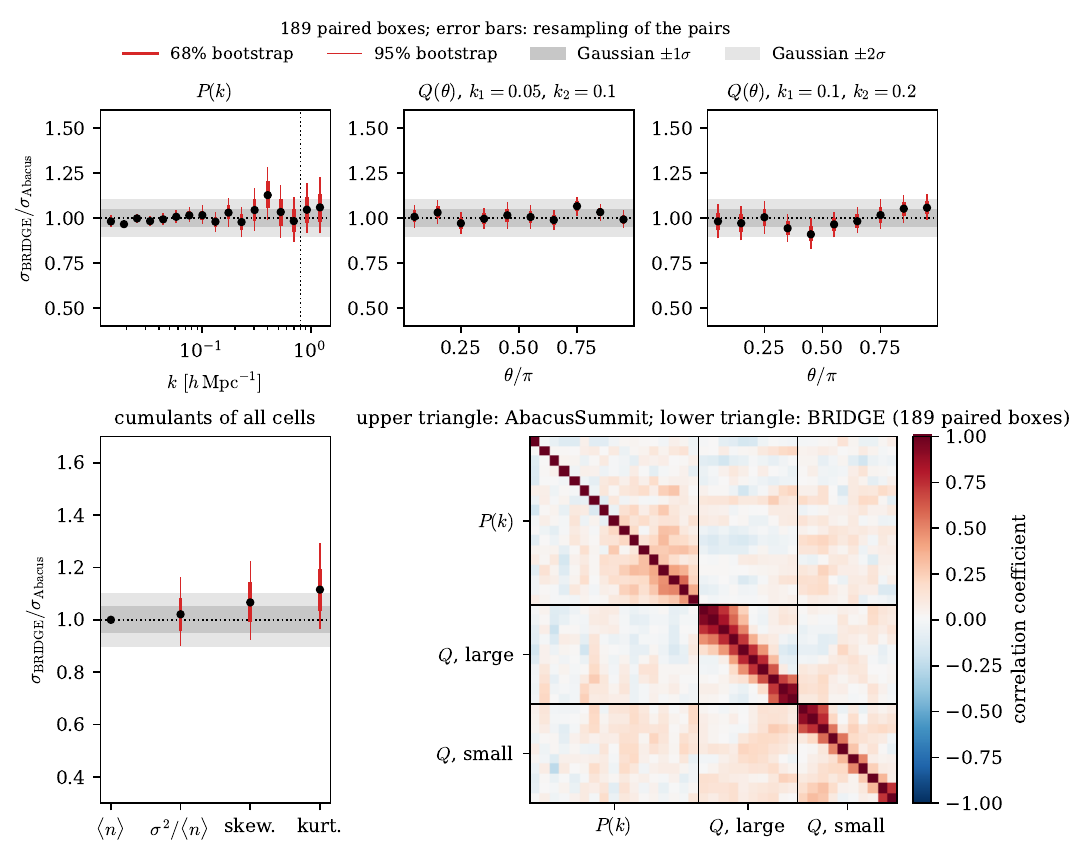}{\textwidth}
\caption{As Fig.~\ref{fig:covglobal}, fine mesh: 189 boxes with the same initial conditions and the parameters learned on \texttt{ph3000}.}
\label{fig:covglobalsmall}
\end{figure}

On the fine mesh the expected scatter is $\pm5.2\%$ (Fig.~\ref{fig:covglobalsmall}). Of the 40 standard deviations of the power spectrum, the reduced bispectra and the cumulants of all cells, two have a 95\% bootstrap interval that excludes unity, one $k$ of the power spectrum and one angle of $Q_2$, as expected by chance. The median ratios are 1.01 for the power spectrum, 0.98 and 1.01 for $Q_1$ and $Q_2$; the cumulants of all cells have ratios 1.02, 1.07 and 1.12 for $\sigma^2/\langle n\rangle$, the skewness and the kurtosis. Per class (Appendix~\ref{app:covclass}), one of the 16 standard deviations of the cumulants has a 95\% interval that excludes unity, and the standard deviations of the mean counts have ratios 1.13, 0.96, 0.99 and 1.09 from voids to knots; the mean counts per class of a mock and of its box are correlated over the ensemble with coefficients 0.32, 0.43, 0.71 and 0.53. The mocks also reproduce the coupling of scales from box to box: the correlation between the power at $k\simeq0.06$--0.4 \hmpc{} and that at $k>0.5$ \hmpc{} is 0.45, against 0.42 in the simulations, with slopes of the small-scale power on the intermediate one of 0.30 and 0.28. The correlation matrices agree within the noise of their estimate in every block (Table~\ref{tab:cov}). With the mean densities of the regions fixed to those of the reference instead, the mean counts per class of the expected counts scatter about three times less from box to box, the variance of the counts scatters 18\% less than in the simulations and the correlation between the two ranges of $k$ drops to 0.27: the response of the counts per environment to each realisation is the source of these terms of the covariance.

\begin{figure}[tbp]
\centering
\figorbox{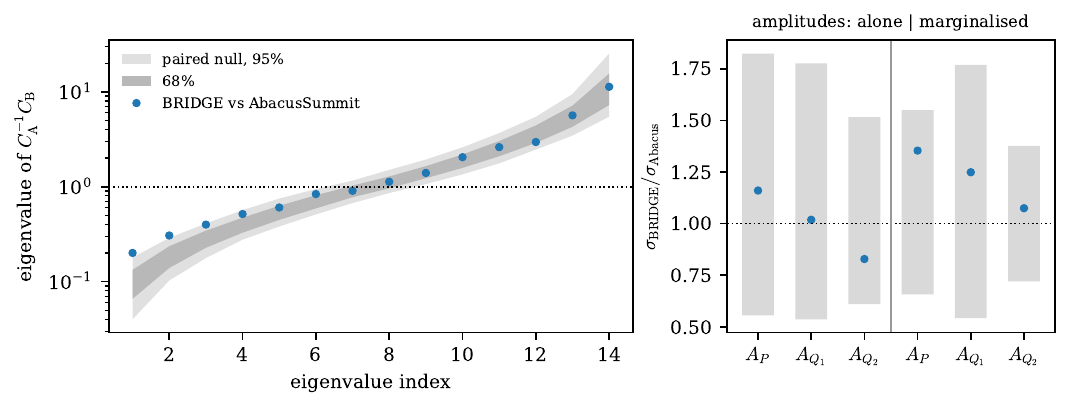}{0.9\textwidth}\\[1mm]
\figorbox{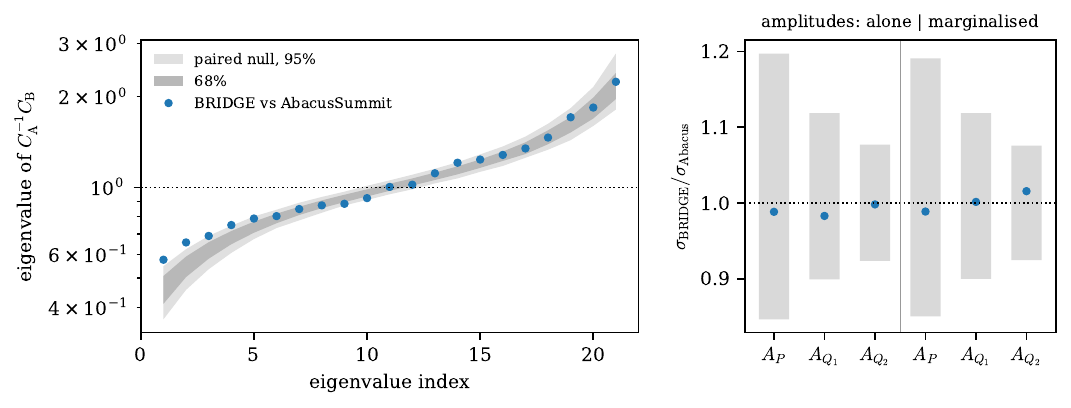}{0.9\textwidth}
\caption{Paired test of the covariance, coarse mesh with 25 boxes (top) and fine mesh with 189 boxes (bottom): eigenvalues of $C_{\rm Abacus}^{-1}C_{\rm BRIDGE}$ for the compressed data vector (left) and ratio of the Fisher errors of the amplitudes of $P$, $Q_1$ and $Q_2$, alone and marginalised (right). Grey: 68\% and 95\% of the null distribution obtained by exchanging mock and simulation within randomly chosen pairs.}
\label{fig:covpaired}
\end{figure}

\paragraph{Paired tests.} The noise in Table~\ref{tab:cov} is that of two independent ensembles, whereas a mock and its box share their initial conditions. A test that accounts for the pairing exchanges the mock and the simulation within randomly chosen pairs, which keeps the shared initial conditions; the null distribution is exact under the hypothesis that the two members of a pair are exchangeable, and the tests are conditional on it (Fig.~\ref{fig:covpaired}). Non-rejection of a difference does not prove the equivalence of the covariances to arbitrary accuracy. Leaving out the calibration box, for a strictly held-out comparison, changes none of the results below: on the fine mesh the eigenvalues range from 0.57 to 2.25 and the Fisher errors agree within 1.5\%, and on the coarse mesh the Fisher ratios are 0.75--1.24, within the null intervals. On the coarse mesh the rms difference of the correlation coefficients is compatible with this paired null in every block of Table~\ref{tab:cov}, with $p$-values between 0.18 and 0.97. Since agreement of the elements of the covariance does not imply agreement of its eigenmodes or of its inverse, we also compress the data vector to 14 entries (the power spectrum in five bins, each reduced bispectrum in three, and the three cumulants of all cells) and compare the eigenvalues of $C_{\rm Abacus}^{-1}C_{\rm BRIDGE}$ and the Fisher errors of the amplitudes of $P$, $Q_1$ and $Q_2$, alone and marginalised over the other two. Twelve of the 14 eigenvalues lie within the 95\% band of the paired null, as expected for sorted eigenvalues of 25 pairs, and the Fisher errors of the mocks are 0.83--1.35 times those of the simulations, within the null intervals, about 0.55--1.8 for 25 boxes. On the fine mesh, with 189 boxes, every block is again compatible with the paired null ($p=0.17$--1.00). With a compressed vector of 21 entries (the power spectrum in eight bins, each reduced bispectrum in five, and the three cumulants), the eigenvalues of $C_{\rm Abacus}^{-1}C_{\rm BRIDGE}$ range from 0.58 to 2.24, against 0.37--0.55 and 1.81--2.78 for the smallest and largest eigenvalue of the null; the three smallest lie slightly above the 95\% band, i.e. the spectrum is, if anything, narrower than the null, and no direction of the data vector has a variance outside the noise. The Fisher errors of the amplitudes of $P$, $Q_1$ and $Q_2$ agree within 2\%, 0.98--1.02 alone and marginalised, against null intervals of $\pm8$--20\%.

Figure~\ref{fig:mean} shows the mean statistics of the mocks and of the simulations together with the scatter of a single box, all learned from one reference simulation per mesh. The $\pm1\sigma$ bands of BRIDGE and of AbacusSummit coincide at every $k$ and every angle on both meshes, for the power spectrum and for both bispectra, the direct view of the agreement of the standard deviations in Figs.~\ref{fig:covglobal} and \ref{fig:covglobalsmall}. The mean trends are reproduced as well: the turnover and the slope of the power spectrum, and the dependence of the bispectrum of both triangles on the angle, with its shallow minimum and its steep rise towards the collinear configuration. Averaged over the 189 paired boxes of the fine mesh, the power agrees within 1\% at $k\geq0.05$ \hmpc{} and is about 2\% low at $k=0.013$--0.04 \hmpc; the bispectrum agrees within 1--2\% for $(0.1,0.2)$ \hmpc{} and is 2--4\% high for $(0.05,0.1)$ \hmpc. The reduced bispectrum of the triangle $(0.1,0.2)$ \hmpc{} is 1--2.5\% low up to $\theta\simeq0.65\pi$, because the power at $k=0.1$--0.2 \hmpc, 0.5--1\% high, enters its normalisation squared. All these offsets lie well inside the scatter of a single box. The deficit of power on the largest scales, present on both meshes, has the size of the precision with which a single box fixes the large-scale amplitude: the amplitude of the halos relative to the expected counts of the model at the same initial conditions, $P_{h\lambda}/P_{\lambda\lambda}$, scatters from box to box by 1.2\% at $k\simeq0.025$ \hmpc{} on the fine mesh and by 2.2\% at $k\simeq0.006$ \hmpc{} on the coarse mesh, because of the stochasticity of the halos in the few modes of these shells, and the mean offsets, about 1\% in amplitude, are within one such standard deviation. On the coarse mesh, in addition, the reference box lies at the upper end of this distribution and its lowest modes are not fully fitted, as the ratio for the reference box alone shows in Fig.~\ref{fig:mean}. Calibrating the large-scale bias on several boxes would reduce this offset; with a single reference it is the expected price.
Over all triangle configurations (Appendix~\ref{app:bispall}), the standard deviations of the bispectrum agree triangle by triangle on both meshes, and its mean agrees within 1\% on the fine mesh, whereas on the coarse mesh it is 4\% low, uniformly in scale. About half of this deficit is already present in the reference box itself, so that it is not a matter of the single reference alone: it can be removed by a slight adjustment of one parameter, the second-order bias $c_2$ of Sect.~\ref{sec:hicobian}, fitted to the bispectrum of the reference simulation, which costs 51 in $\ln\mathcal L$ and brings the mean bispectrum to within 1.2\% of the simulations without changing its scatter (Appendix~\ref{app:bispall}).

\begin{table}
\centering
\caption{Correlation matrices of the mocks and of AbacusSummit: rms over each block of the difference of the correlation coefficients, the rms expected from the noise of the two estimates, and their ratio, with the total number of halos of each mock fixed to that of its box. Diagonal entries and the entries of $\langle n\rangle$ are excluded. Coarse mesh: 25 boxes, parameters learned on \texttt{ph000}; fine mesh: 189 boxes, parameters learned on \texttt{ph3000}.}
\label{tab:cov}
\begin{tabular}{l ccc ccc}
\hline
 & \multicolumn{3}{c}{coarse mesh, 25 boxes} & \multicolumn{3}{c}{fine mesh, 189 boxes} \\
block & rms $\Delta r$ & noise & ratio & rms $\Delta r$ & noise & ratio \\
\hline
$P\times P$ & 0.222 & 0.276 & 0.80 & 0.065 & 0.101 & 0.64 \\
$Q_1\times P$ & 0.262 & 0.277 & 0.95 & 0.067 & 0.102 & 0.66 \\
$Q_1\times Q_1$ & 0.264 & 0.277 & 0.95 & 0.072 & 0.096 & 0.75 \\
$Q_2\times P$ & 0.203 & 0.277 & 0.73 & 0.043 & 0.103 & 0.42 \\
$Q_2\times Q_1$ & 0.264 & 0.274 & 0.96 & 0.065 & 0.102 & 0.63 \\
$Q_2\times Q_2$ & 0.119 & 0.271 & 0.44 & 0.044 & 0.089 & 0.49 \\
$\kappa\times P$ & 0.342 & 0.267 & 1.28 & 0.066 & 0.092 & 0.71 \\
$\kappa\times Q_1$ & 0.319 & 0.268 & 1.19 & 0.078 & 0.101 & 0.77 \\
$\kappa\times Q_2$ & 0.352 & 0.266 & 1.32 & 0.060 & 0.103 & 0.58 \\
$\kappa\times\kappa$ & 0.171 & 0.191 & 0.90 & 0.009 & 0.042 & 0.21 \\
$\kappa_c\times P$ & 0.306 & 0.276 & 1.11 & 0.092 & 0.100 & 0.92 \\
$\kappa_c\times Q_1$ & 0.301 & 0.275 & 1.10 & 0.082 & 0.102 & 0.80 \\
$\kappa_c\times Q_2$ & 0.310 & 0.275 & 1.13 & 0.076 & 0.103 & 0.74 \\
$\kappa_c\times\kappa$ & 0.185 & 0.253 & 0.73 & 0.091 & 0.090 & 1.02 \\
$\kappa_c\times\kappa_c$ & 0.247 & 0.270 & 0.92 & 0.098 & 0.097 & 1.01 \\
\hline
\end{tabular}
\end{table}

\subsection{Model choices}
\label{sec:choices}

\paragraph{Cosmic-web classification.} The threshold from which the classification is averaged changes the fit more than any other ingredient of the bias. With $(\lambda_0,\Delta\lambda)=(-0.49,0.853)$ for the $\Phi$-web, the $\Phi$-voids contain less than 0.1\% of the cells, and the underdense, nearly isotropic regions are classified as sheets. Averaging from around zero, where the eigenvalue count has its physical meaning, populates the voids and improves $\ln\mathcal L$ by $1.4\times10^4$. When the thresholds and ranges are fitted instead, the optimiser does not find the better solution, because the web parameters enter the likelihood through the clipped memberships: we fix them. Without the $\delta$ level, and more so without any web, the model fails in a way that the statistics of all cells largely conceal: per class its counts-in-cells distribution deviates by 5--7 times the noise in sheets and filaments, and the large-scale bispectrum of both sheets and knots is 20--30\% too low.

\paragraph{Spherical collapse on the coarse mesh.} Without spherical collapse, pure 3LPT-\MAS improves $\ln\mathcal L$ by $4.2\times10^3$ on the coarse mesh, and its draws agree with the halos as well as those of A3LPT-\MAS in 15 of the 16 cumulants per class, but the kurtosis of the counts in knots is 13\% low ($z_{\rm tot}=-2.5$, against $-0.7$). We retain spherical collapse, so that all the statistics agree within the errors: the likelihood alone would select a model with a deficient tail in the densest cells.

\paragraph{Nonlocal terms on the fine mesh.} Replacing $s^2$ and $\nabla^2\delta$ by their versions smoothed over 1.5 cells, instead of copying them, raises the bispectrum of filaments to the halos but lowers $\ln\mathcal L$ by 925 and the power spectrum of the largest scales by 6\% over the ensemble; removing the modes $k<0.02$ \hmpc{} from the smoothed fields does not change this. Replacing all the tidal invariants by their smoothed versions while keeping $\nabla^2\delta$ at both levels lowers $\ln\mathcal L$ by $1.1\times10^3$ and leaves the bispectrum as with the copies at one scale: the cell-scale shear is needed by the likelihood, and the gain of the bispectrum of the replaced models came from the smoothed curvature. A single set of copies at 4 cells instead of 1.5 raises the bispectrum of $(0.1,0.2)$ \hmpc{} slightly more, but loses 144 in $\ln\mathcal L$; a second set at 6 cells instead of 2.5 helps the configuration $(0.05,0.1)$ \hmpc{} and overshoots in the collinear filaments. The smoothing scale of the second set, 2.5 cells, corresponds to the wavenumbers of the configuration $(0.1,0.2)$ \hmpc{}.

\paragraph{Per-cell distribution of the coarse knots and filaments.} A response of the dispersion to the expected count within each class, $\beta\to\beta\,(\lambda/\bar\lambda_a)^{-d}$ with the mean dispersion of each class unchanged, raises the kurtosis of the knots over the ensemble slowly, from 0.88 to 0.93 of the simulations for $d=0.3$, while it raises that of every other class by 6--9\%; restricted to the filaments with $d=0.15$, it brings their kurtosis over the ensemble from 0.94 to 0.99 of the simulations but raises their skewness on the reference box to $3.2\sigma$, and adds one standard deviation outside its interval in the covariance. We use neither.

\paragraph{Variants not retained.} The curvature terms $c_2$, $c_3$ per group improve $\ln\mathcal L$ by 5 for 12 parameters and extrapolate badly to densities that the reference box does not reach (Sect.~\ref{sec:hicobian}), and the steepnesses of the thresholds per group leave the counts-in-cells distribution of every class unchanged. A heavy-tailed mixture of the per-cell distribution of all classes on the coarse mesh is rejected by the likelihood. The tidal invariants computed from the matter field before the kernel instead of after it cost 110 on the fine mesh. A response of the noise variance of the fine mesh to the environment, through the dispersion of the CMP distribution, raises the correlation between large and small scales of the power spectrum over the ensemble but raises the kurtosis of filaments and knots by 17--45\%.

\paragraph{Per-cell likelihood family.} On the coarse mesh, CMP$\gamma$ is 72 below TNB$\gamma$ in $\ln\mathcal L$ (about 40 after the penalty for its additional parameters). On the fine mesh the counts are underdispersed: CMP$\gamma$ improves $\ln\mathcal L$ over Poisson by $7.2\times10^3$, with a $\lambda$-weighted dispersion $\nu=1.7$, between 0.6 and $2\times10^2$ over the cells; the most massive halos fill their cells almost exclusively. The best family depends on the tracer, the resolution and the matter field; the code keeps both, and the choice is made by $\ln\mathcal L$ and the posterior predictive checks.

\clearpage
\section{Mock production and field-level inference}
\label{sec:discussion}

\paragraph{Mock catalogues within the HOLI pipeline.} The model maps given initial conditions to halo counts on a mesh at the cost of a few fast Fourier transforms for the gravity solver, one evaluation of the bias and one draw of the per-cell distributions and of the correlated noise. In the HOLI mock strategy \citep[][]{Kitaura2026holi}, \webon evolves the matter field on the light cone and places the tracers through the cosmic-web hierarchy and the HICOBIAN relation; the model of this paper provides the bias, the joint normalisation and the stochastic model of that step, learned from the reference simulation at the field level instead of from its summary statistics, with a correlated noise that reproduces the noise spectrum of the halos. The parameters are learned once per tracer population, redshift and resolution, on a single simulation, and they reproduce the ensemble statistics of simulations that did not enter the calibration. Since the model reproduces distinct halos, whose counts are underdispersed on small scales, the satellite galaxies can be added to them with a halo occupation distribution, which carries the overdispersion of the galaxy counts within the halos. The counts on the mesh are the input of subgrid models that assign positions and velocities to the tracers within the cells \citep[][]{ForeroSanchez2024}, which are needed for redshift-space distortions; these, and the forward modelling of redshift space, are left to separate papers.

\paragraph{Approximate gravity and nonlocal bias.} The experiments with the $N$-body matter field show a division of labour. The gravity solver sets the cell-by-cell fidelity of the expected counts: the $N$-body field improves the likelihood by $10^5$--$10^6$. The bias sets the statistics per environment: the deficit of the bispectrum in the dense environments of the fine mesh is the same with the exact matter field. With an approximate solver the deterministic errors appear as a coloured noise, which the copula absorbs, and as a nearly uniform deficit of the bispectrum in the dense environments, which the nonlocal environmental terms correct. For mock production, a fast solver with a nonlocal, environment-dependent bias is therefore not a compromise: on the statistics that a mock has to reproduce, it does as well as the $N$-body matter field.

\paragraph{Number of parameters and overfitting.} The final model of the fine mesh has 168 parameters, and one may ask whether it fits the reference box rather than the halo population. Five arguments bear on this, in decreasing order of strength. First, the parameters learned on one simulation are applied unchanged to the initial conditions of every other simulation of the ensemble, and the ensemble means and covariance matrices of Sect.~\ref{sec:cov} are predictions for boxes that did not enter the calibration: a fit to the particular realisation of the reference would not carry over to them. Second, the calibration maximises a likelihood of the counts per cell, and none of the validation statistics, the power spectrum, the bispectrum, the noise spectrum and the cumulants per environment, enters it; the deficit of the bispectrum of the local bias on the fine mesh, which the calibration left in place, shows that the summary statistics are not tuned through the back door. Third, the parameters are few compared with the data: $2.1\times10^6$ cells, about $1.2\times10^4$ per parameter, and even the independent Fourier modes resolved by the bias outnumber the parameters by orders of magnitude. Fourth, every term has to pay its penalty in the likelihood, $\tfrac12\ln N_{\rm c}\simeq7.3$ per parameter, which all the terms of Table~\ref{tab:ladder} do except two groups of copies; these were retained because they remove a deficit of the bispectrum, which is the fifth, and weakest, point: the choice between terms, unlike the values of their coefficients, did look at a validation statistic of the reference box. The same holds, more strongly, for the lognormal mixture of the knots of the coarse mesh: its two numbers, $s$ and $\beta'$, are not learned from the likelihood but were chosen with the cumulants of the knots over the 25 boxes, which then also enter the comparison of the ensembles. For such choices the protection is that the statistic is then tested on boxes that were not used, which is what the ensemble comparison does. Three further steps use statistics of the reference: the latent spectra of the copula are calibrated on the noise spectrum of the reference box, so that the agreement of the noise spectrum at the reference initial conditions is a check of convergence rather than a test, while its agreement in the other boxes is a test; the nonlocal copies were retained because of the bispectrum of the reference; and the adjustment of $c_2$ of Appendix~\ref{app:bispall} uses its bispectrum. Calibration on a second reference simulation followed by evaluation on held-out simulations would be the cleanest test of robustness. A posterior predictive check on the reference box alone cannot detect this kind of overfitting: draws whose noise was tuned on the reference reproduce it better than draws of a model that generalises, and the opposite holds over the ensemble, as we found for the per-cell distributions of the coarse knots. Not every coefficient is identifiable on its own, and the per-coefficient values should not be interpreted individually: on the coarse mesh, $c_2$ can be moved by 25\% with the other parameters refitted at a cost below 1 in $\ln\mathcal L$ and with the same expected counts to $3\times10^{-4}$ (Appendix~\ref{app:bispall}), and on the fine mesh the large-scale term and the density--environment coupling exchange their roles (Sect.~\ref{sec:nonlocal}). What the likelihood determines is the field of expected counts and the per-cell distributions; the ladder of Table~\ref{tab:ladder} is the grouped ablation that shows which classes of terms the likelihood requires. A direct test, which we leave to future work, is to recalibrate the model on a second box and compare its likelihood with that of the parameters learned on the first: without overfitting the gain should be of the order of half the number of parameters.

\paragraph{The basis for field-level inference.} The calibration of this paper is a field-level inference with the initial conditions fixed to the truth. With the initial conditions free, the same forward model and likelihood define the posterior of the initial conditions and of the bias given the tracer field. Two results of this paper bear on that problem. First, the per-cell likelihood describes the one-point distribution of the halos, including its dependence on the environment and the density: the posterior is built on the right noise model. Second, the residuals of the halos around the expected counts of an approximate solver are spatially correlated, and with the $N$-body matter field they are white; a likelihood that is a product over cells treats them as white, and in a joint inference their spatially correlated part would be absorbed by the inferred initial conditions and bias them on large scales. The composite likelihood of Eq.~(\ref{eq:calib}) is adequate to calibrate the model at known initial conditions, but not as the likelihood of a field-level inference: there the correlation of the noise has to enter, e.g. through the Gaussian copula with its latent spectra, and the residuals have to be free of deterministic correlations with the initial conditions (Sect.~\ref{sec:resid}). Field-level inference with this model will be investigated in future work.

\section{Conclusions}
\label{sec:conclusions}

We have constructed a fast, differentiable forward model of gravity, deterministic bias and stochastic bias for halo counts on a mesh, learned its parameters from AbacusSummit simulations at their own, downsampled initial conditions by maximising the field-level likelihood, and validated it with posterior predictive checks of summary statistics that the calibration does not use, with the cosmic variance of large simulation ensembles. Our main results are the following.

\begin{itemize}
\item At 15.6 \mpch{} in $(2\,h^{-1}\,{\rm Gpc})^3$, mock tracers drawn at the true initial conditions reproduce the halo power spectrum, the noise spectrum, the reduced bispectrum for two triangle configurations tracing the large scales, $(k_1,k_2)=(0.03,0.06)$ \hmpc, and the scales of the mesh, $(0.1,0.2)$ \hmpc{} up to its Nyquist wavenumber, and, in each cosmic-web class, the power spectrum and the bispectrum within the cosmic variance of 25 simulations, and the counts-in-cells distribution and the first four cumulants of the counts within about $2\sigma$; the largest deviation, the skewness of the knots of the reference box, agrees within $2\sigma$ over the ensemble.
\item At 3.9 \mpch{} in $(0.5\,h^{-1}\,{\rm Gpc})^3$, with 0.18 halos per cell, the copula draws reproduce the noise spectrum of the halos, the reduced bispectrum within 3\% and 4\% for two triangle configurations tracing the large and the quasi-linear scales, $(k_1,k_2)=(0.05,0.1)$ and $(0.1,0.2)$ \hmpc, and all 16 cumulants within $2.1\sigma$ with the cosmic variance of 1883 simulations. The cumulants are the most demanding of these tests: the skewness and the kurtosis of a class are dominated by its few cells with the highest counts, the rarest configurations of the box, and their largest deviations, 1.6\% and 5.7\% in the filaments, are a few per cent and within the scatter of these statistics from box to box.
\item With a local bias, the bispectrum of the fine mesh is 6--11\% low, and the deficit lies in the filaments and knots. It persists with the $N$-body matter field, and it is therefore a property of the bias. Smoothed copies of the tidal and curvature fields at 5.9 and 9.8 \mpch, next to the unsmoothed ones, and a coupling between the density of a cell and that of its environment remove it, and improve the likelihood by 296 for 32 parameters; replacing the unsmoothed fields by smoothed ones instead costs $10^3$ in the likelihood.
\item The per-cell likelihood family depends on the resolution: a tilted Negative Binomial with a density-dependent dispersion and tilt for the overdispersed counts of large cells, with a lognormal mixture in the knots, and a Conway--Maxwell--Poisson distribution with a density-dependent dispersion for the underdispersed counts of small cells.
\item Replacing the approximate gravity solver by the $N$-body matter field improves the likelihood by $6.7\times10^5$ and $1.2\times10^5$ on the coarse and the fine mesh, but not the summary statistics; it makes the noise of the halos white. The comparison changes both the gravity and the small-scale initial modes, so that the plausible attribution of the gain to the unresolved modes is not separately established; the colour of the noise reflects the deterministic errors of the approximate matter field, and the mock tracers obtain it through the correlated noise.
\item Cell by cell, at the same initial conditions, the mock tracers correlate with the halos as much as the stochasticity of the halos around the expected counts of the model allows, within 0.004 in the cross-correlation coefficient at all scales on both meshes. This is more than Poisson tracers would allow wherever the noise of the halos is sub-Poisson: at all scales on the fine mesh, $r=0.69$ against 0.56 at $k=0.5$ \hmpc, and up to $k\simeq0.1$ \hmpc{} on the coarse mesh.
\item The residuals of the halos around the expected counts are free of deterministic correlations with the initial conditions and the bias operators to a few $10^{-3}$ on the coarse mesh; on the fine mesh they retain a small large-scale anticorrelation with $\delta^2$ and $s^2$, up to 2\% of the residual power at $k\leq0.1$ \hmpc, which the copula absorbs in the mocks and which a field-level inference would have to model.
\item The amplitudes of the regions of a soft cosmic-web classification have to be solved jointly; normalising each region separately biases the mean density of each region by a few per cent and inflates the high-count tail of the counts-in-cells distribution by 10--25\%.
\item One mock per simulation, at its initial conditions and with the parameters learned on a single box, reproduces the standard deviations of the power spectrum, of the reduced bispectrum and of the higher cumulants of the counts of 25 simulations on the coarse mesh and of 189 on the fine mesh within the scatter expected from the ensembles, the coupling of scales from box to box, and the correlation matrices within the noise of their estimate, also in tests that account for the pairing of the mocks with their boxes. On the fine mesh the Fisher errors of the amplitudes of the power spectrum and of the two reduced bispectra agree within 2\%, alone and marginalised; the individual eigenmodes of the covariance are constrained much less precisely, and non-rejection of a difference is not proof of equivalence. These are amplitude directions of the tested observables, not a demonstration of unbiased constraints on cosmological parameters. The mean power spectrum and bispectrum agree within a few per cent, well inside the scatter of a single box, with a deficit of about 1\% in amplitude on the largest scales that is set by the precision of a single reference box. All these results are those of the field-calibrated models of Table~\ref{tab:models}, with fixed mean densities on the coarse mesh and responding ones on the fine mesh. On the coarse mesh the mean bispectrum is 4\% low; a separate summary-statistic correction, the second-order bias adjusted to the bispectrum of the reference at a cost of 51 in a likelihood of $7\times10^6$, brings it to 1.2\% without changing its scatter (Appendix~\ref{app:bispall}). On the fine mesh the reproduction of the covariance requires that the mean density of every region of the cosmic web follows the realisation, through the relation learned on the reference box: fixed to the reference, it removes the box-to-box variation of the counts per environment, and with it 18\% of the scatter of the variance of the counts. On the coarse mesh, with 25 boxes, the mean densities fixed to the reference give a covariance within the scatter of the ensemble.

\end{itemize}

The model can be used for mock production within the HOLI mock pipeline together with \webon, and, being differentiable, it provides the forward model for field-level inference, once the correlation of the noise is included in the likelihood. The two meshes bracket the stochasticity of halo counts, purely underdispersed on the fine mesh and a mix of overdispersion within the cells and correlated, scale-dependent noise on the coarse mesh with a fast solver; the model reproduces distinct halo populations in both regimes, which can be populated with satellite galaxies through a halo occupation distribution. Not all the validation is independent of the reference box: the latent spectra of the copula are calibrated on its noise spectrum, the mean densities of the regions are those of its halos, the environmental terms were retained because of its bispectrum, and the lognormal mixture of the coarse knots was chosen with the cumulants of the 25 boxes; the ensemble statistics of the other boxes are the predictions. The demonstration is confined to halos in real space, at one redshift and one cosmology, in catalogues defined at fixed number density; the description of the fluctuations of the total abundance of a sample selected at fixed mass, and the transfer to other cosmologies, tracers, redshifts and survey geometries, remain to be shown. Future work will investigate field-level inference with this method and address the light cone, redshift-space distortions together with subgrid models, the survey window, other tracers and redshifts, a noise that responds to the environment of each box, and primordial non-Gaussianity, whose scale-dependent bias can be described as a large-scale cosmic-web bias \citep[][]{PerazaVera2026}.

\acknowledgments
FSK acknowledges the Instituto de Astrof\'isica de Canarias (IAC) for continuous support to the \textit{Cosmology with LSS probes} activities, and the Spanish Ministry of Innovation and Science / Agencia Estatal de Investigaci\'on for support of the project \textit{Big Data of the Cosmic Web} (PID2020-120612GB-I00/AEI/10.13039/501100011033), under which this work has been conceived and carried out, and of the \textit{FIRE (Field-level bayesian Inference to Reconstruct the univErse)} project, which has been recently funded by a \textit{Proyecto de Generaci\'on de Conocimiento 2024}, PID2024-160504NB-I00. This work is part of the Cosmic Signal project (\url{https://www.cosmic-signal.org}), the parent project of these activities. FSK is the principal investigator of all these projects. FSK thanks Patrick McDonald for the advice back in 2016 of using exponential expansions of perturbative bias terms. FSK acknowledges Light Bridges, S.L., in collaboration with Bechtle S.L. and the b-HAIS Center of Excellence in Tenerife, Canary Islands (Spain), for providing access to Indefeasible Computer Rights (ICR-DEMO 2025--2026) supporting the development of the \texttt{BRIDGE} code and the calculations presented in this work.

\bibliographystyle{JHEP}
\bibliography{lit}

\appendix

\section{The \texorpdfstring{$N$}{N}-body matter field instead of the gravity solver}
\label{app:dm}

To separate the errors of the gravity solver from those of the bias and of the likelihood, we replace the matter field of the solver by that of the simulation, the nearest-grid-point assignment of the 3\% subsample of its particles, and recalibrate the bias and the per-cell likelihood with the same terms. Table~\ref{tab:dmlike} compares the likelihoods.

\begin{table}
\centering
\caption{\label{tab:dmlike} Halo likelihood at the true initial conditions with the approximate gravity solver and with the $N$-body matter field.}
\small
\begin{tabular}{llr}
\toprule
mesh & matter field & $-\ln\mathcal L$\\
\midrule
coarse & A3LPT-\MAS & $7.0451\times10^6$\\
 & AbacusSummit & $6.3728\times10^6$\\
fine, local bias & rA3LPT-\MAS & $2.4989\times10^6$\\
 & AbacusSummit & $2.3755\times10^6$\\
fine, final model & rA3LPT-\MAS & $2.4986\times10^6$\\
 & AbacusSummit & $2.3749\times10^6$\\
\bottomrule
\end{tabular}
\tablefoot{Same bias terms, recalibrated for each matter field. Per-cell likelihood: TNB$\gamma\varepsilon$ on the coarse mesh with the solver, CMP$\gamma$ otherwise; on the coarse mesh with the $N$-body field CMP$\gamma$ is 522 better than TNB$\gamma\varepsilon$.}
\end{table}

With the $N$-body matter field the likelihood improves by $6.7\times10^5$ on the coarse mesh and $1.24\times10^5$ on the fine mesh with the final bias, i.e. by 0.32 and 0.06 per cell: the expected counts follow the halos much more closely cell by cell. On the coarse mesh the draws are white CMP$\gamma$ draws, which is the noise model of the $N$-body field; on the fine mesh they use a copula fitted to the residuals of the $N$-body field in the same way as for the solver.

\begin{figure}[tbp]
\centering
\figorbox{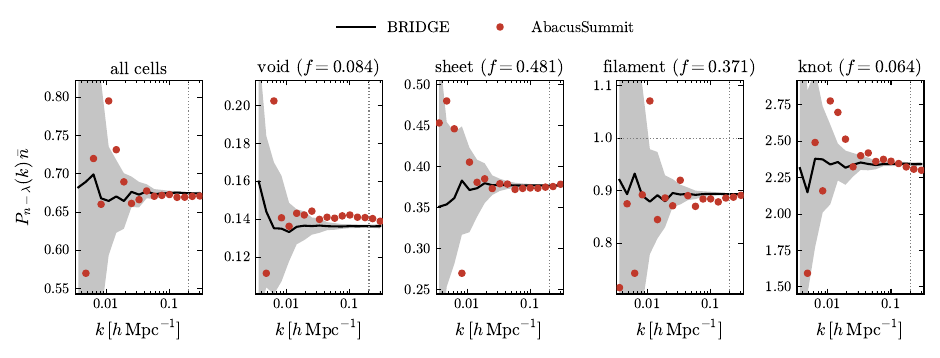}{\textwidth}
\caption{As the top row of Fig.~\ref{fig:noise}, coarse mesh, with the $N$-body matter field and white draws: the noise of the halos is white in every class.}
\label{fig:dmnoise}
\end{figure}

The global statistics agree with those of the halos within the cosmic variance with the $N$-body field as with the solver (Figs.~\ref{fig:dmglobalbig} and \ref{fig:dmglobalsmall}): the counts-in-cells distribution within about 1\%, the power spectrum within about 2\% and the bispectra within the band, with the triangle $(0.1,0.2)$ \hmpc{} of the coarse mesh 5--8\% high at small angles. The noise of the halos is white with the $N$-body field: on the coarse mesh it is flat at 0.67 of the Poisson value at all $k$, and in every class (Fig.~\ref{fig:dmnoise}), at 0.14, 0.38, 0.88 and 2.35 from voids to knots; on the fine mesh it is flat at about 0.55, with a small rise towards the corners of the Fourier cube from the exclusion between neighbouring cells. With the approximate solvers it is coloured (Fig.~\ref{fig:globalbig} and \ref{fig:globalsmall}). The colour of the noise is therefore the imprint of the deterministic errors of the solver, which the correlated noise of Sect.~\ref{sec:corrnoise} absorbs in the mock tracers.

\begin{figure}[tbp]
\centering
\figorbox{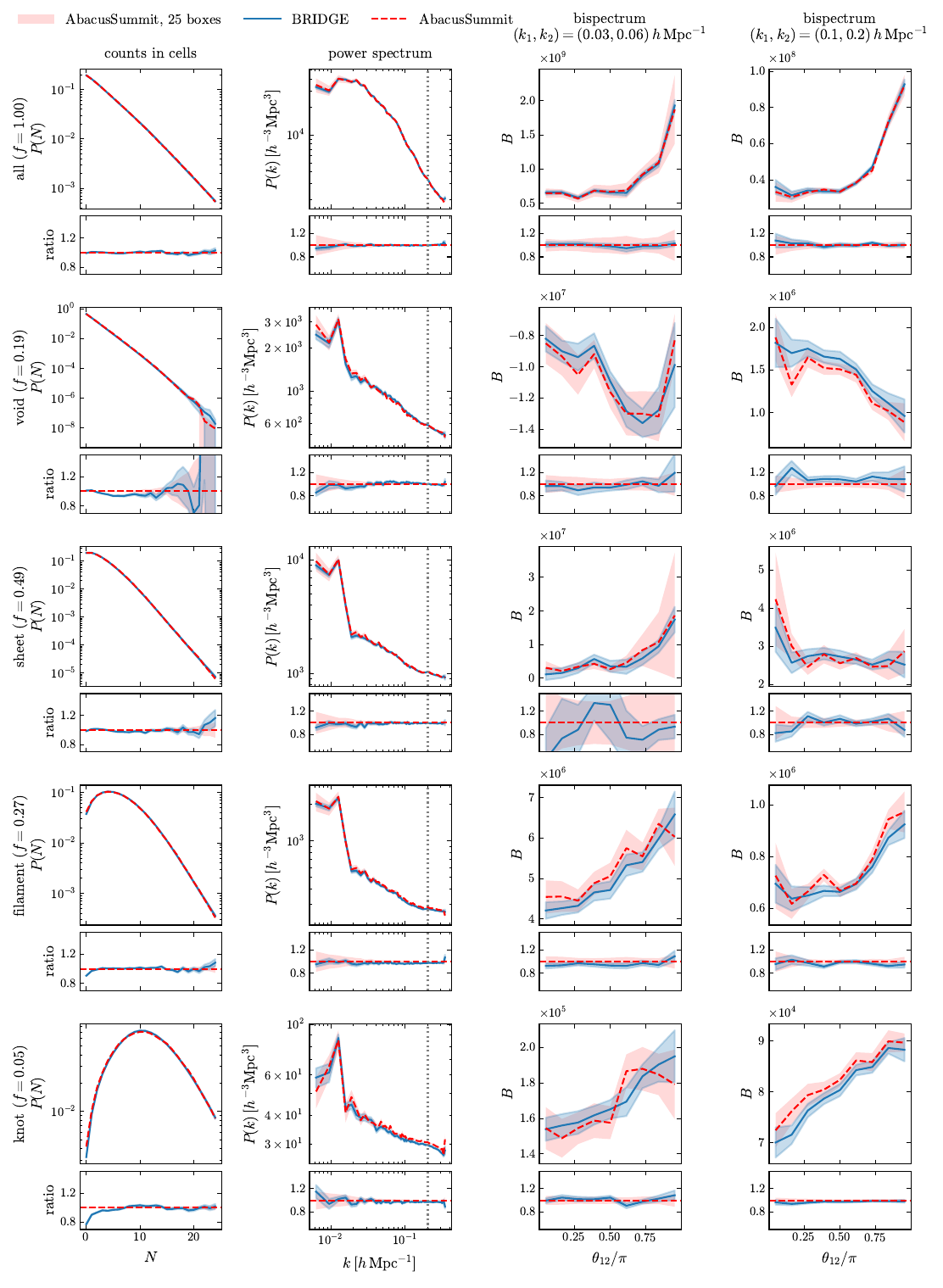}{\textwidth}
\caption{As Fig.~\ref{fig:webbig}, coarse mesh, with the $N$-body matter field and white CMP$\gamma$ draws.}
\label{fig:dmwebbig}
\end{figure}

\begin{figure}[tbp]
\centering
\figorbox{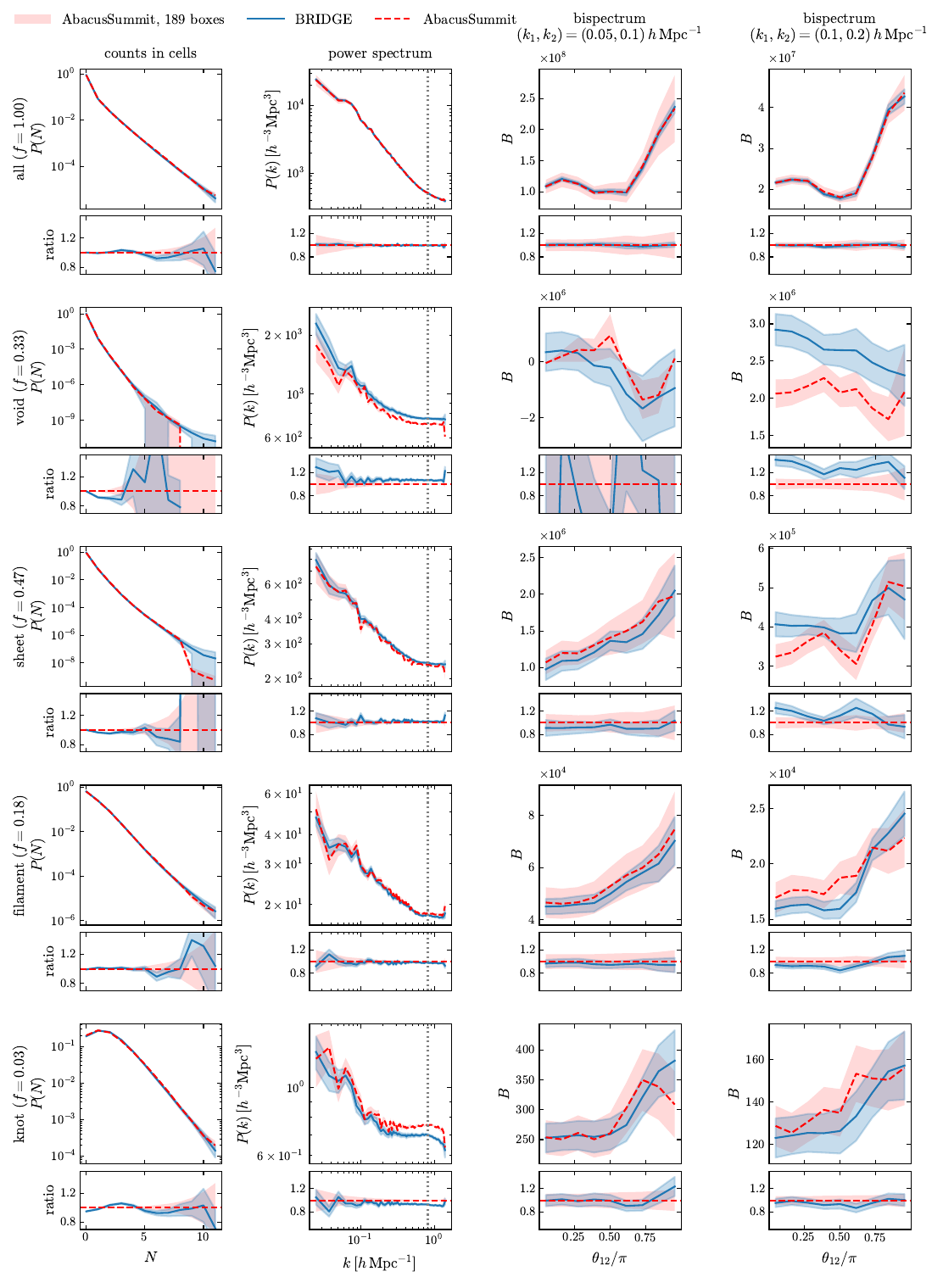}{\textwidth}
\caption{As Fig.~\ref{fig:websmall}, fine mesh, with the final bias recalibrated on the $N$-body matter field and a copula fitted to its residuals.}
\label{fig:dmwebsmall}
\end{figure}

Per class (Figs.~\ref{fig:dmwebbig} and \ref{fig:dmwebsmall}), the coarse mesh with the $N$-body field is similar to the solver: within the cosmic variance in every class, with the bispectrum of the filaments for $(0.03,0.06)$ \hmpc{} and of the knots for $(0.1,0.2)$ \hmpc{} 5--10\% low at small angles. On the fine mesh the $N$-body field with the final bias is worse than the solver in three of the four classes: voids with 20--30\% too much power and about 30\% too large a bispectrum for $(0.1,0.2)$ \hmpc, sheets with a bispectrum 10--20\% high at small angles for the same triangle, and knots with about 10\% less power and a bispectrum 10--15\% low at intermediate angles; the filaments agree within the band except for a deficit of about 10\% of the bispectrum for $(0.1,0.2)$ \hmpc{} at intermediate angles. The nonlocal terms were chosen with the solver, and recalibrated on the $N$-body field they do not reach the same agreement per environment. In earlier posterior predictive checks with the local bias, the cumulants per class with the $N$-body field deviated by 2--8$\sigma$ with either per-cell family, whereas with the solvers all of them agree within about $2\sigma$. With the local bias, i.e. without the nonlocal terms, the deficit of the bispectrum in the dense environments of the fine mesh appears with both matter fields, in the same classes (filaments and knots for $(0.1,0.2)$ \hmpc, with the knots 18--23\% low with the $N$-body field): it is a property of the local bias, which the nonlocal terms correct. With the solver this deficit is larger but nearly independent of the angle, an offset that the nonlocal terms remove, while with the $N$-body field it depends on the shape of the triangle.

\section{Statistics per class of the cosmic web}
\label{app:web}

This appendix shows the statistics of Sect.~\ref{sec:global} in each class of the cosmic web, and the covariance of the cumulants per class. The tests per class are more demanding than the global ones: a class contains a fraction of the cells, its statistics depend on the bias in that environment, and errors that average out over the box appear in the classes with opposite signs.

\subsection{Counts, power spectrum and bispectrum per class}
\label{sec:webstats}

\begin{figure}[tbp]
\centering
\figorbox{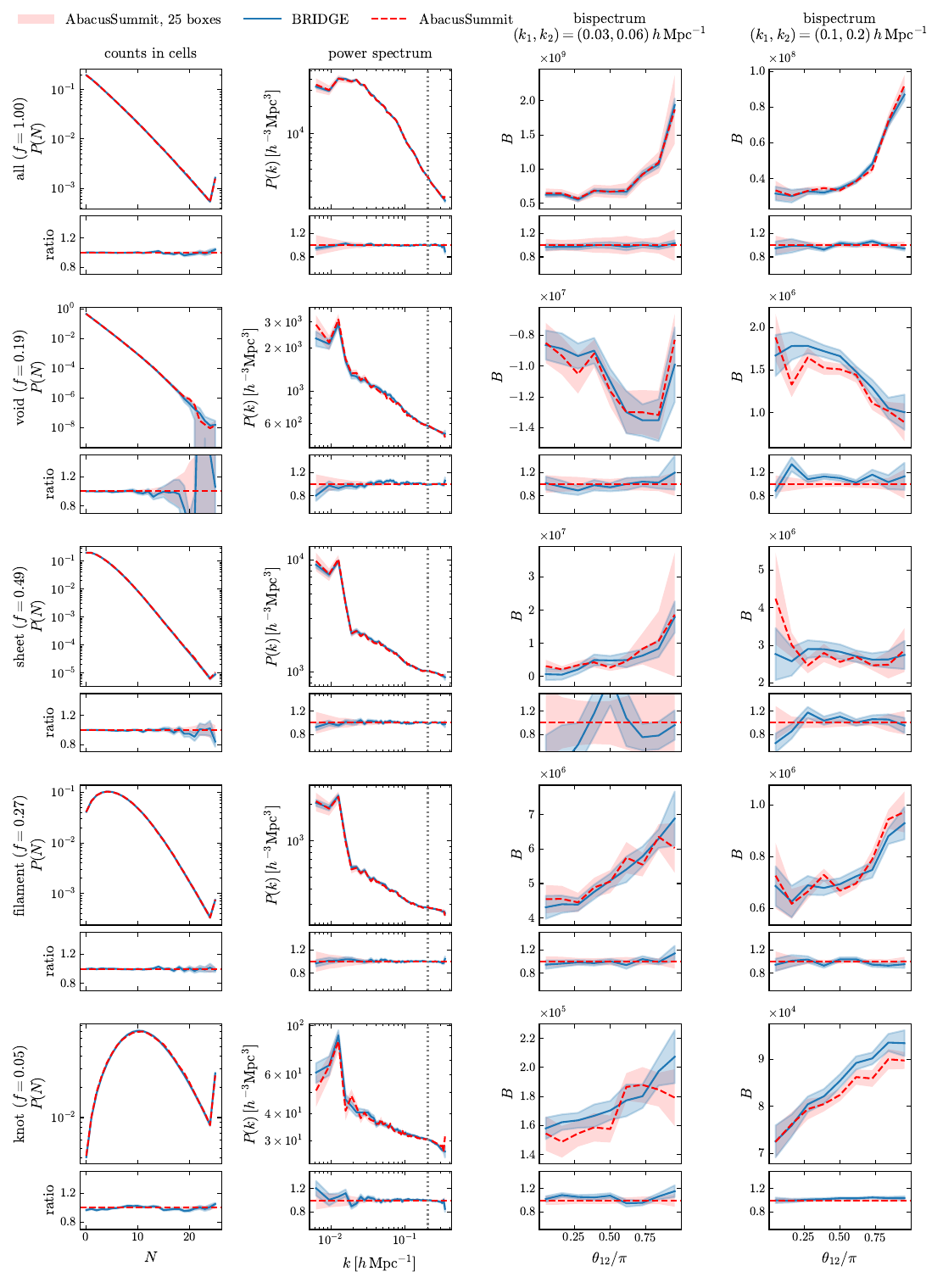}{0.95\textwidth}
\vspace{-3mm}
\caption{Statistics per class of the bias web ($\Phi$-web, membership-weighted field), coarse mesh ($2\,h^{-1}$\,Gpc, $128^3$ cells of 15.6 \mpch), reference box \texttt{ph000} at its initial conditions. Columns: counts-in-cells distribution, power spectrum including the shot noise up to the corner of the Fourier cube (dotted: Nyquist wavenumber), and bispectrum $B(\theta_{12})$ for $(k_1,k_2)=(0.03,0.06)$ and $(0.1,0.2)$ \hmpc; rows: all cells and the four $\Phi$ classes, with their fractions $f$ of the cells. Solid lines and blue bands: mean and scatter of 40 copula draws of BRIDGE; dashed: AbacusSummit halos; red bands: cosmic variance of 25 AbacusSummit boxes. Lower panels: ratio to the halos.}
\label{fig:webbig}
\end{figure}

\begin{figure}[tbp]
\centering
\figorbox{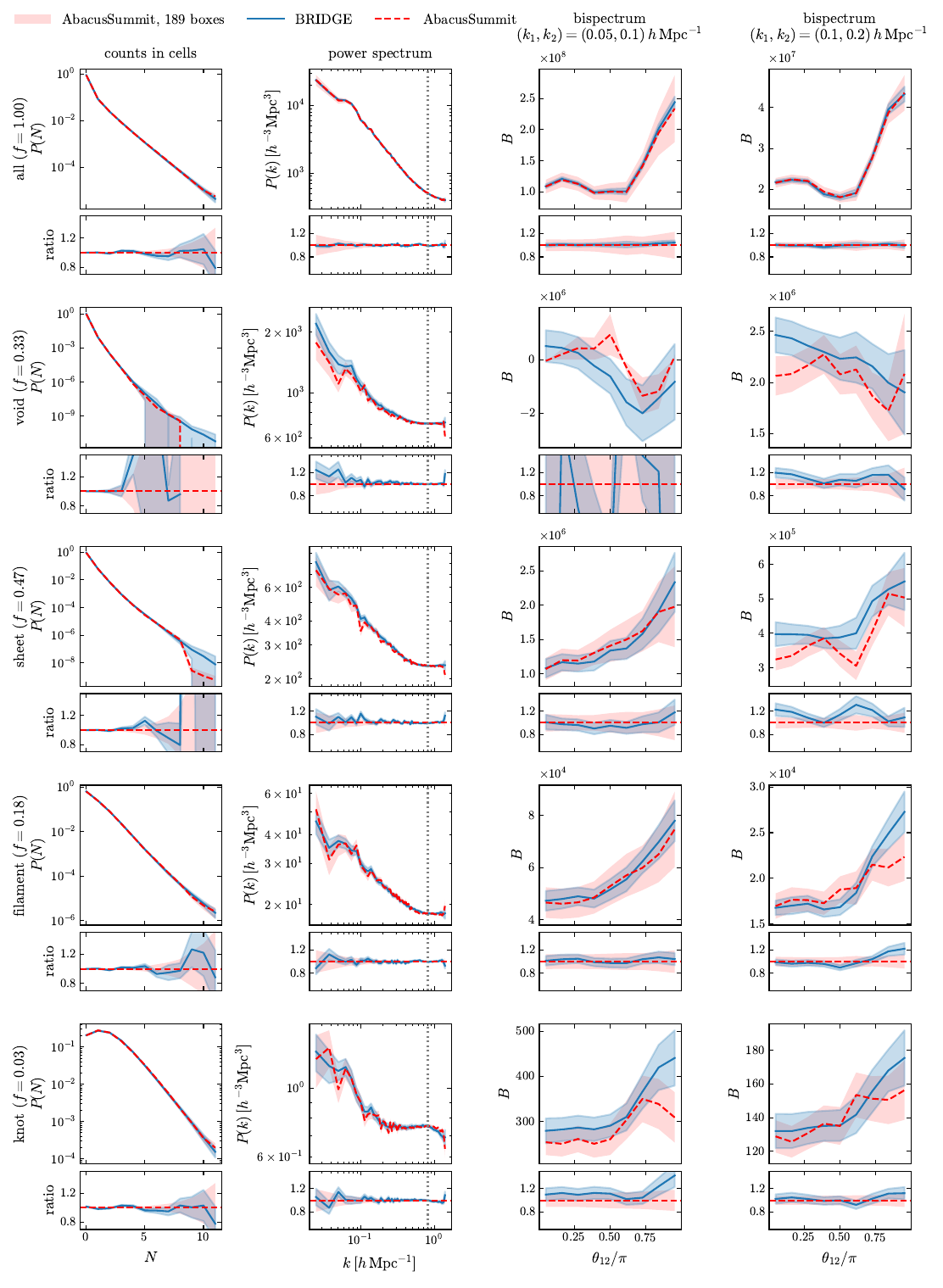}{0.95\textwidth}
\vspace{-3mm}
\caption{As Fig.~\ref{fig:webbig}, fine mesh ($0.5\,h^{-1}$\,Gpc, $128^3$ cells of 3.9 \mpch), reference box \texttt{ph3000}, with the bispectrum for $(k_1,k_2)=(0.05,0.1)$ and $(0.1,0.2)$ \hmpc{} and the cosmic variance of the 189 AbacusSummit boxes whose initial conditions are available.}
\label{fig:websmall}
\end{figure}

Figures~\ref{fig:webbig} and \ref{fig:websmall} compare the halos of the reference boxes with 40 copula draws of the calibrated model at the true initial conditions: the counts-in-cells distribution, the power spectrum and the bispectrum of the two triangle configurations of each resolution, of all cells and of each class of the bias web, with the field of each class weighted by its memberships, $f_a=p^{(a)}_\Phi(n/\bar n_a-1)$ (Sect.~\ref{sec:ppc}). All statistics are computed with the same estimator for the halos, the draws and the ensemble: the density contrast including the shot noise, without deconvolution of the cell window, in bins of width $k_{\rm f}=2\pi/L$ up to the corner of the Fourier cube, keeping the bins with at least 20 modes, and the bispectrum $B(\theta_{12})$ in shells of width $3k_{\rm f}$. The red bands show the cosmic variance of each statistic, the relative scatter over the AbacusSummit boxes for which the initial conditions, and hence the bias web, are available (25 on the coarse mesh and 189 on the fine mesh), each box classified with the web of its own model matter field. A statistic of all tracers can be right for the wrong reason, with errors of opposite sign in different environments, and these figures show where in the model a statistic is right or wrong.

\paragraph{Coarse mesh.} The counts-in-cells distribution, the power spectrum and the bispectrum of all cells and of every class agree with those of the halos within the cosmic variance, at both triangle configurations. The largest relative deviations, inside the bands, are in the bispectrum of the voids for $(0.1,0.2)$ \hmpc, up to 20\% at small angles, and in that of the sheets for $(0.03,0.06)$ \hmpc, where the bispectrum crosses zero and the ratio is ill-defined.

\paragraph{Fine mesh.} The counts-in-cells distribution and the power spectrum of every class agree within the errors, except for the largest scales of the voids. The model of Sect.~\ref{sec:nonlocal} reproduces the bispectrum of all cells at both configurations, within 1\% at small angles and within 4\% at the minimum of $(0.1,0.2)$ \hmpc. Per class, the bispectrum of filaments and knots for $(0.1,0.2)$ \hmpc{} is within 2\% at small angles and 7--8\% low at the minimum near $\theta\simeq0.5\pi$, and that of filaments is 18\% high in the collinear limit, $\theta\to\pi$; in voids and sheets it is up to 20\% high at small angles for $(0.1,0.2)$ \hmpc.

Without the nonlocal terms, the bispectrum of all cells on the fine mesh is 6--7\% low for $(0.05,0.1)$ \hmpc{} and 6--11\% low for $(0.1,0.2)$ \hmpc, and the deficit lies in the dense environments: the bispectrum of filaments is 10--20\% low for $(0.1,0.2)$ \hmpc{} and that of knots 10--20\%, while voids and sheets are at or above the halos. Table~\ref{tab:webstats} follows the deficit through the terms of Sect.~\ref{sec:nonlocal}. The copies of the tidal and curvature fields at the first scale raise the bispectrum of all cells by 3\% and that of filaments by up to 5\%; the second scale, at $k\simeq0.1$--0.2 \hmpc, raises the configuration $(0.1,0.2)$ \hmpc{} by a further 1--2\%; and the coupling between the density of a cell and that of its environment removes the remaining offset of all cells and raises the knots from 0.84 to 0.92 of the halos at the minimum, which none of the copies achieved.

\begin{table}
\centering
\caption{\label{tab:webstats} Bispectrum of the model over that of the halos per class of the bias web on the fine mesh, reference box, for the terms of Sect.~\ref{sec:nonlocal}: at small angles / at the minimum / in the collinear limit.}
\small
\begin{tabular}{lccc}
\toprule
 & without nonlocal terms & copies at $R_1$ and $R_2$ & final model\\
\midrule
all, $(0.05,0.1)$ & 0.93 / 0.92 / 1.00 & 0.98 / 0.96 / 1.01 & 1.01 / 1.00 / 1.05\\
all, $(0.1,0.2)$ & 0.94 / 0.89 / 0.91 & 0.99 / 0.93 / 0.94 & 1.00 / 0.96 / 0.99\\
filaments, $(0.1,0.2)$ & 0.88 / 0.80 / 1.03 & 0.92 / 0.86 / 1.10 & 0.98 / 0.93 / 1.18\\
knots, $(0.1,0.2)$ & 0.90 / 0.80 / 0.95 & 0.91 / 0.84 / 0.96 & 0.98 / 0.92 / 1.08\\
\midrule
$\Delta\ln\mathcal L$ & 0 & 266 & 296\\
\bottomrule
\end{tabular}
\tablefoot{Means of 40 copula draws at the true initial conditions of \texttt{ph3000}; the bispectrum of the halos of one box is uncertain by a few per cent in the dense classes, as shown by the bands of Fig.~\ref{fig:websmall}.}
\end{table}

\subsection{Noise spectrum per class}
\label{sec:noise}

\begin{figure}[tbp]
\centering
\figorbox{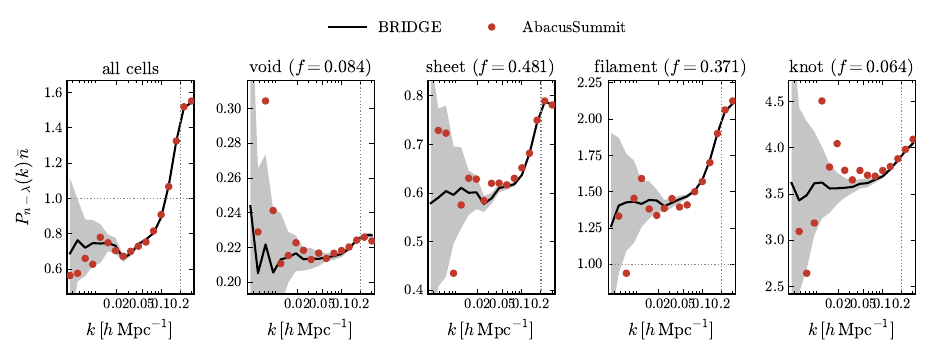}{\textwidth}\\[2mm]
\figorbox{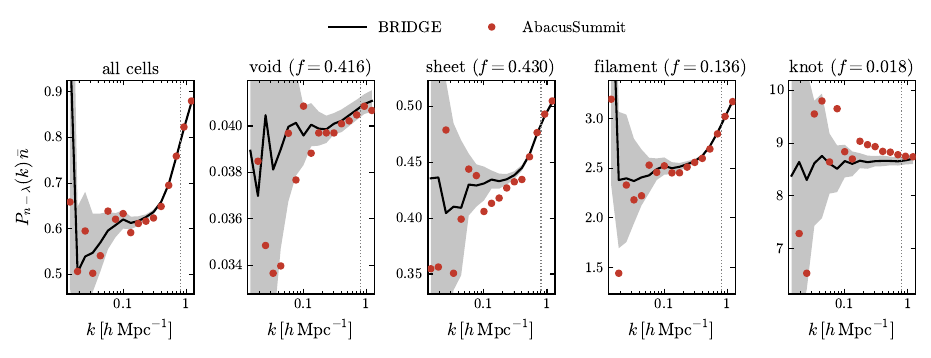}{\textwidth}
\caption{Noise spectrum of the residuals of the counts around the expected counts, $P_{n-\lambda}(k)\,\bar n$ in Poisson units, for all cells and for each class of the analysis web (T-web of the model's matter field, hard classes, fractions $f$ of the cells), at the true initial conditions. Top: coarse mesh, \texttt{ph000}; bottom: fine mesh, \texttt{ph3000}. Points: AbacusSummit halos; solid lines and grey bands: mean and scatter of 40 copula draws of BRIDGE. Dotted: Poisson value and Nyquist wavenumber.}
\label{fig:noise}
\end{figure}

Figure~\ref{fig:noise} shows the noise spectrum of the halos and of the copula draws, $P_{n-\lambda}(k)\,\bar n$ in units of the Poisson value, for all cells and for each class of the analysis web, at both resolutions; for a class, the residual is restricted to its cells and the spectrum divided by their fraction, so that uncorrelated Poisson noise is unity in every panel. The noise of the halos is not white: on both meshes it is sub-Poisson on large scales and rises towards the scale of the cells, with a different level and shape in each class. Per-cell draws of the same distributions would have a flat spectrum at the level set by the per-cell variance, and would overpredict the halo power spectrum where the noise is sub-Poisson (Appendix~\ref{app:white}). The copula draws follow the noise spectrum of the halos in every class, on the coarse mesh from $k\simeq0.01$ \hmpc{} and on the fine mesh from $k\simeq0.02$ \hmpc{} to the corner of the Fourier cube, including the sub-Poisson minimum of the fine mesh at $k\simeq0.1$--0.3 \hmpc, while every cell keeps its per-cell distribution. On the fine mesh the draws agree with the halos within 2\% for all cells and filaments above $k\simeq0.05$ \hmpc{} and in voids above $k\simeq0.1$ \hmpc; the sheets are up to 5\% high at $k\simeq0.05$--0.2 \hmpc{} and the knots up to 4\% low at $k\simeq0.1$--0.4 \hmpc, inside the scatter of the draws.

\subsection{Counts-in-cells cumulants per class: summary}
\label{sec:cumulants}

The first four cumulants of the counts in each class of the analysis web, the mean, $\sigma^2/\langle n\rangle$, the skewness and the kurtosis, test the per-cell distributions where they matter most for a mock: in the dense tails. They are listed in Tables~\ref{tab:cumbig} and \ref{tab:cumsmall} and shown in Figs.~\ref{fig:cumbig} and \ref{fig:cumsmall} of Appendix~\ref{app:cum}, with the significance $z_{\rm tot}$ of Eq.~(\ref{eq:ztot}).

\paragraph{Coarse mesh.}\label{sec:ppcbig} With the cosmic variance of the 25 boxes included, 15 of the 16 cumulants are within $|z_{\rm tot}|\le2.1$, and the mean, the variance and the kurtosis agree within 2\% in every class. The exception is the skewness of the counts in the knots, 5.6\% higher than that of the halos ($z_{\rm tot}=3.9$), with the kurtosis 10\% higher but within $1.7\sigma$. Over the 25 boxes, where the mocks of Sect.~\ref{sec:cov} reproduce the scatter of the knot cumulants, their mean skewness and kurtosis are 6\% higher and 3.5\% lower than those of the simulations, within $2\sigma$ of the ensemble; the higher moments of the knots, 6\% of the cells, are dominated by a few cells with the highest counts, and the reference box is one realisation of them.

\paragraph{Fine mesh.}\label{sec:ppcsmall} With the cosmic variance of 1883 boxes, all 16 cumulants agree within $|z_{\rm tot}|\le2.1$; the largest deviations are the skewness and the kurtosis of filaments, 1.6\% and 5.7\% high ($+2.1$ and $+1.9$).

\subsection{Covariance per class}
\label{app:covclass}

\begin{figure}[tbp]
\centering
\begin{minipage}{0.49\textwidth}\figorbox{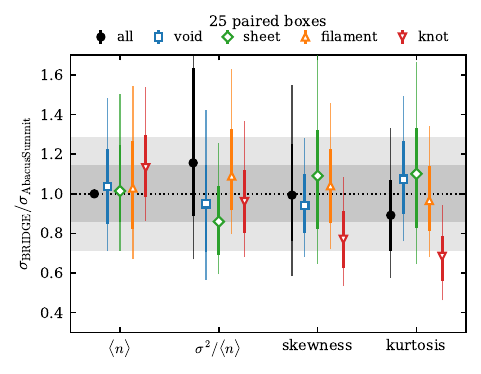}{\textwidth}\end{minipage}\hfill\begin{minipage}{0.49\textwidth}\figorbox{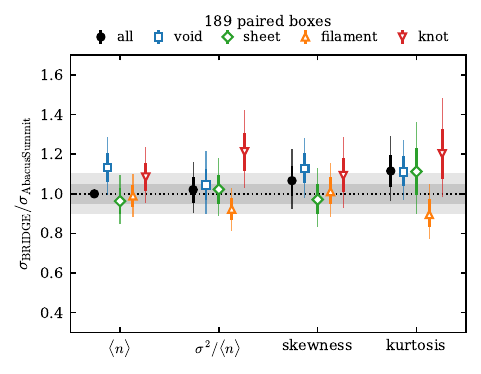}{\textwidth}\end{minipage}
\caption{Ratio of the standard deviations of the first four cumulants of the counts, BRIDGE over AbacusSummit, for all cells and in each class of the cosmic web, with 68\% (thick) and 95\% (thin) bootstrap intervals over the pairs of boxes and the expected scatter of the ratio (grey bands). Left: coarse mesh, 25 paired boxes; right: fine mesh, 189 paired boxes. $\langle n\rangle$ of all cells is fixed in both.}
\label{fig:covcum}
\end{figure}

Figure~\ref{fig:covcum} shows the ratio of the standard deviations of the first four cumulants of the counts for all cells and in each class of the cosmic web, on both meshes. On the fine mesh, with 189 boxes and an expected scatter of $\pm5.2\%$, the ratios for voids, sheets, filaments and knots are 1.13, 0.96, 0.99 and 1.09 for the mean counts, 1.03, 1.01, 0.91 and 1.21 for $\sigma^2/\langle n\rangle$, 1.13, 0.97, 0.98 and 1.10 for the skewness and 1.13, 1.10, 0.90 and 1.21 for the kurtosis; one of the 16 has a 95\% interval that excludes unity, and their median is 1.07.

\subsection{Counts-in-cells cumulants per class: figures and tables}
\label{app:cum}

\begin{figure}[tbp]
\centering
\figorbox{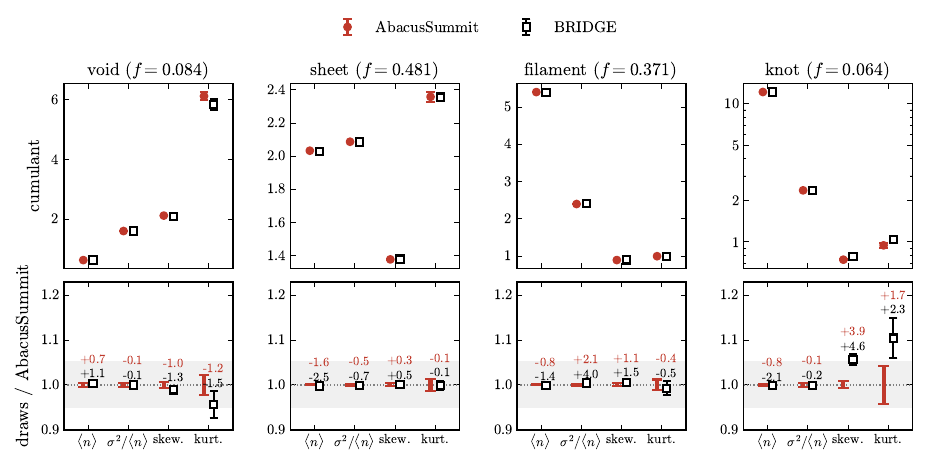}{\textwidth}
\caption{Cumulants of the counts per class of the analysis web (T-web of the model's matter field, hard classes), coarse mesh, \texttt{ph000}: ratio of the mean of 40 copula draws of BRIDGE to the AbacusSummit halos for $\langle n\rangle$, $\sigma^2/\langle n\rangle$, the skewness and the kurtosis. Error bars: scatter of the draws; red bars: relative cosmic variance of 25 AbacusSummit boxes. Numbers: $z$ (black, scatter of the draws) and $z_{\rm tot}$ (red, including the cosmic variance), Eq.~(\ref{eq:ztot}).}
\label{fig:cumbig}
\end{figure}

\begin{figure}[tbp]
\centering
\figorbox{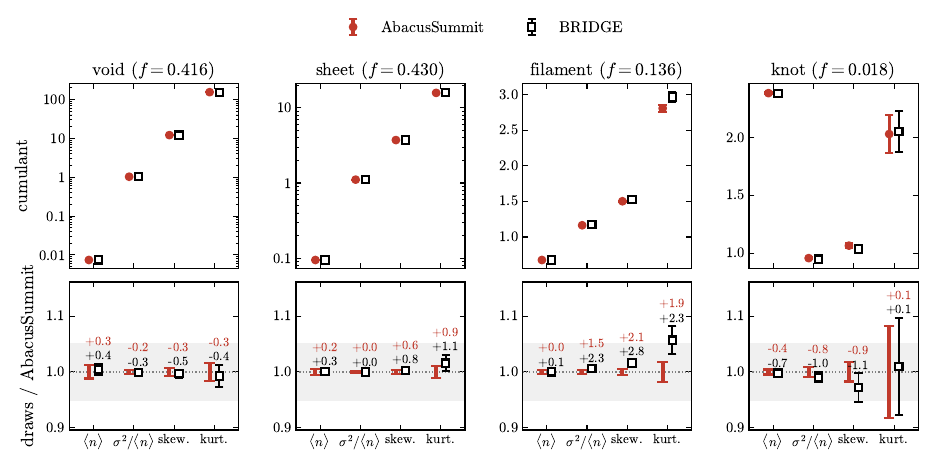}{\textwidth}
\caption{As Fig.~\ref{fig:cumbig}, fine mesh, \texttt{ph3000}, with the cosmic variance of 1883 AbacusSummit boxes.}
\label{fig:cumsmall}
\end{figure}

Figures~\ref{fig:cumbig} and \ref{fig:cumsmall} show the ratio of the first four cumulants of the counts of the copula draws to those of the halos, in each class of the analysis web, and Tables~\ref{tab:cumbig} and \ref{tab:cumsmall} list them (Sect.~\ref{sec:cumulants}).

\begin{table}
\centering
\caption{\label{tab:cumbig} Cumulants of the counts per class of the analysis web, model draws over halos, coarse mesh.}
\small
\begin{tabular}{lcccc}
\toprule
 & $\langle n\rangle$ & $\sigma^2/\langle n\rangle$ & skewness & kurtosis\\
\midrule
voids & 1.003 & 1.000 & 0.989 & 0.956\\
 & $+0.7$ & $-0.1$ & $-1.0$ & $-1.2$\\
sheets & 0.998 & 0.999 & 1.001 & 0.999\\
 & $-1.6$ & $-0.5$ & $+0.3$ & $-0.1$\\
filaments & 0.999 & 1.004 & 1.005 & 0.992\\
 & $-0.8$ & $+2.1$ & $+1.1$ & $-0.4$\\
knots & 0.998 & 0.999 & 1.056 & 1.105\\
 & $-0.8$ & $-0.1$ & $+3.9$ & $+1.7$\\
\bottomrule
\end{tabular}
\tablefoot{First row of each class: ratio of the mean of 40 copula draws to the halos; second row: $z_{\rm tot}$, Eq.~(\ref{eq:ztot}). Relative cosmic variance of the 25 boxes: 0.1--0.4\% for the mean, 0.2--0.4\% for $\sigma^2/\langle n\rangle$, 0.3--0.8\% for the skewness and 1.2--4.3\% for the kurtosis.}
\end{table}

\begin{table}
\centering
\caption{\label{tab:cumsmall} Cumulants of the counts per class of the analysis web, model draws over halos, fine mesh.}
\small
\begin{tabular}{lcccc}
\toprule
 & $\langle n\rangle$ & $\sigma^2/\langle n\rangle$ & skewness & kurtosis\\
\midrule
voids & 1.004 & 0.999 & 0.997 & 0.993\\
 & $+0.3$ & $-0.2$ & $-0.3$ & $-0.3$\\
sheets & 1.001 & 1.000 & 1.003 & 1.016\\
 & $+0.2$ & $0.0$ & $+0.6$ & $+0.9$\\
filaments & 1.000 & 1.007 & 1.016 & 1.057\\
 & $0.0$ & $+1.5$ & $+2.1$ & $+1.9$\\
knots & 0.998 & 0.991 & 0.972 & 1.010\\
 & $-0.4$ & $-0.8$ & $-0.9$ & $+0.1$\\
\bottomrule
\end{tabular}
\tablefoot{Copula draws with CMP$\gamma$ marginals, 40 draws; white draws of the same per-cell distributions give the same cumulants. First row of each class: ratio of the mean of the draws to the halos; second row: $z_{\rm tot}$, Eq.~(\ref{eq:ztot}), with the cosmic variance of 1883 boxes. Relative cosmic variance: 0.3--1.2\% for the mean, 0.2--0.8\% for $\sigma^2/\langle n\rangle$, 0.4--1.7\% for the skewness and 1.1--8.3\% for the kurtosis.}
\end{table}

\section{Bispectrum of all triangle configurations}
\label{app:bispall}

\begin{figure}[tbp]
\centering
\figorbox{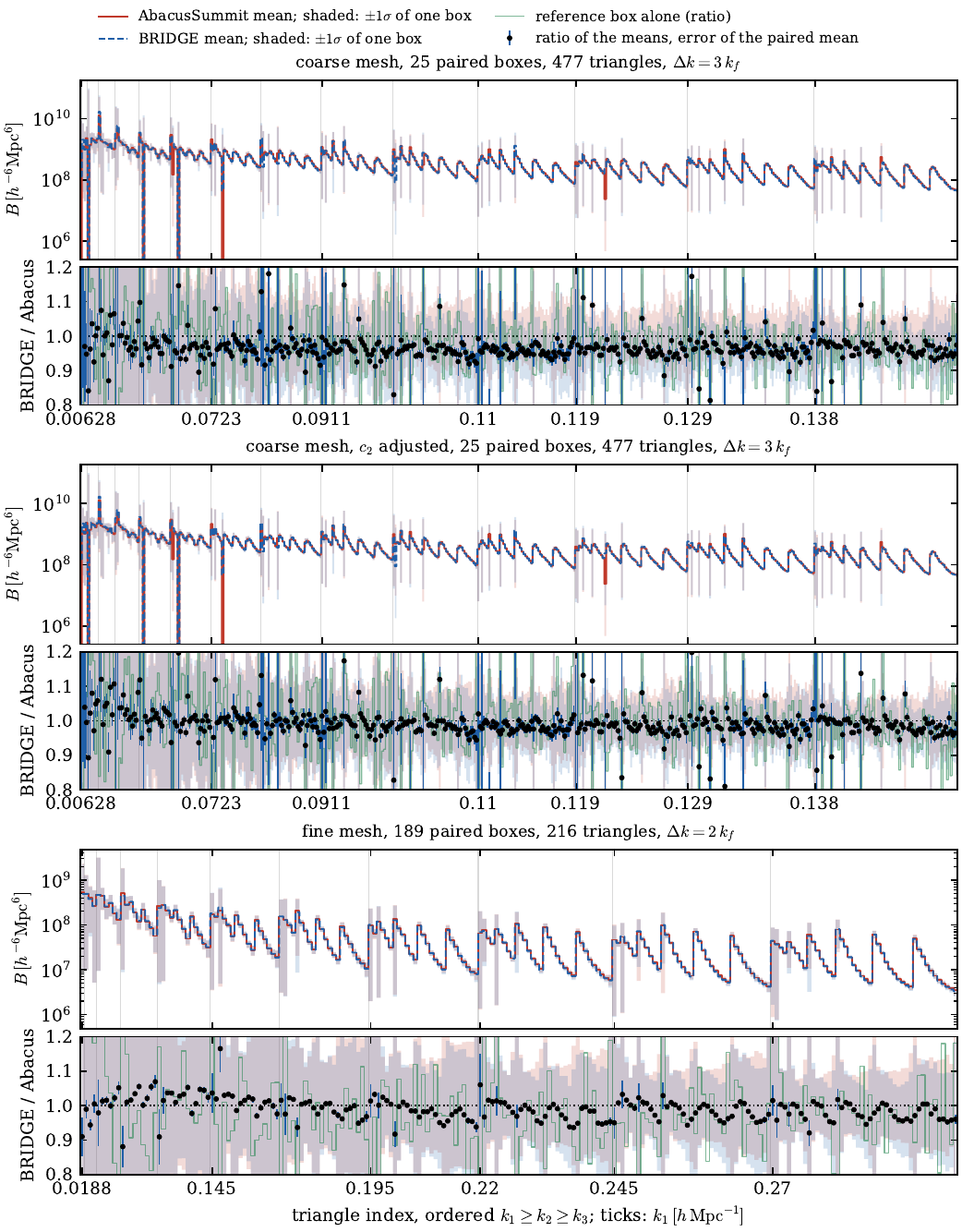}{0.9\textwidth}
\vspace{-2mm}
\caption{Bispectrum of all triangle configurations, BRIDGE against the paired AbacusSummit boxes: coarse mesh (top), coarse mesh with $c_2$ adjusted to the bispectrum of the reference box (middle), fine mesh (bottom). Upper panels: means of AbacusSummit (red) and BRIDGE (blue) with the $\pm1\sigma$ scatter of one box; lower panels: ratio of the means with the error of the paired mean, the $\pm1\sigma$ scatter of one box and the reference box alone (green). Triangles ordered $k_1\geq k_2\geq k_3$; ticks give $k_1$.}
\label{fig:bispall}
\end{figure}

We measure the bispectrum of all closed triangles with the FFT estimator \citep{Scoccimarro2015}, $B=V^2N^{-9}\langle\delta_{k_1}\delta_{k_2}\delta_{k_3}\rangle$ averaged over the triangles of each bin, computed from the products of the fields filtered in shells of width $\Delta k$ and normalised with the same products of unit shells, without subtracting the noise, in the same way for the mocks and for the simulations: shells of $3k_f$ up to $k=0.14$ \hmpc{} on the coarse mesh (477 triangles) and of $2k_f$ up to $k=0.28$ \hmpc{} on the fine mesh (216 triangles), ordered $k_1\geq k_2\geq k_3$ (Fig.~\ref{fig:bispall}). The $\pm1\sigma$ bands of a single box coincide over all triangles on both meshes: the median ratio of the standard deviations is 0.99 on the coarse mesh and 1.00 on the fine mesh, with 68\% of the triangles within 0.97--1.04 of unity for 189 boxes, the noise of the ratio. The mean bispectrum of the fine mesh agrees within 1\% (median ratio 0.99), and within 1--2\% up to $k_1\simeq0.2$ \hmpc{}, with a gradual decrease to 0.96 at $k_1\simeq0.27$ \hmpc{} that follows the bispectrum of the matter field of the solver at these scales. On the coarse mesh the mean is 4\% low over all triangles (median ratio 0.96, the same for the smallest and the largest $k_1$), and the reference box, the best of the 25, is itself 2\% low: the second-order local bias of the model is slightly too low there. Its coefficient $c_2$ is not identifiable on its own. Holding $c_2=-0.20$ and refitting the other parameters, or refitting all of them from the calibrated model, which moves $c_2$ from $-0.23$ to $-0.26$, changes $\ln\mathcal L$ by less than 1 and the expected counts by $3\times10^{-4}$ rms, because $c_3$, the slopes and the thresholds compensate: the likelihood determines the expected counts, not $c_2$, and the bispectrum of such refitted mocks is unchanged. We therefore present the following as a separate summary-statistic correction to the field-calibrated solution, used only in this appendix. Changing $c_2$ from $-0.23$ to $-0.20$ with the other parameters held, which raises $b_2$ by 0.06, does change the expected counts, and costs 51 in $\ln\mathcal L$, about seven times the penalty of one parameter: cell by cell, the likelihood slightly prefers to attribute part of the skewness of the counts to the per-cell distribution rather than to the coherent coupling of modes, which the bispectrum measures. With this adjustment the mean bispectrum of the 25 mocks rises to 0.988 of that of the simulations (median over the triangles), close to unity up to $k_1\simeq0.12$ \hmpc{} and about 0.97 at the largest $k_1$, with a deviation of 1.1 times the error of the paired mean against 2.6 before, and the standard deviations are unchanged, median ratio 1.00 with 68\% of the triangles within 0.90--1.15 (Fig.~\ref{fig:bispall}, middle row).

\begin{figure}[tbp]
\centering
\figorbox{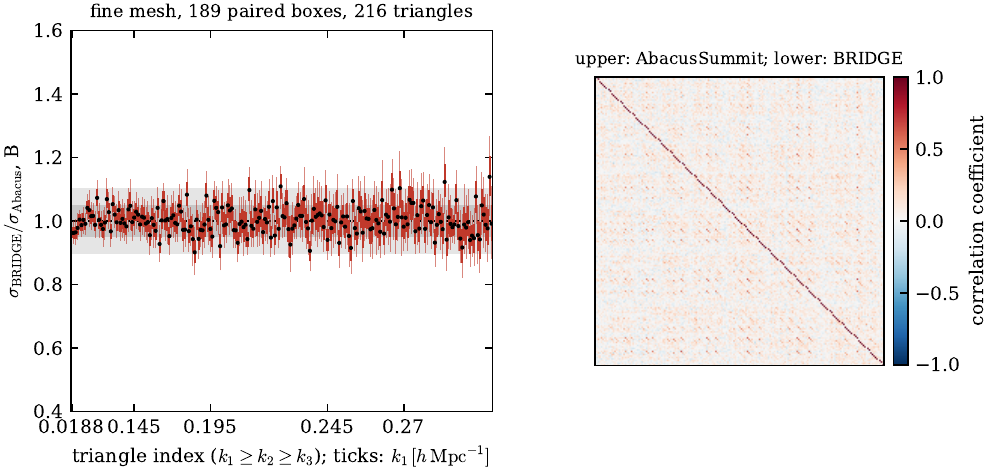}{\textwidth}
\caption{Covariance of the bispectrum of all triangle configurations, fine mesh, 189 paired boxes: ratio of the standard deviations of BRIDGE and AbacusSummit per triangle with 68\% bootstrap intervals, and the correlation matrix between triangles (upper triangle: AbacusSummit; lower triangle: BRIDGE). Triangles ordered as in Fig.~\ref{fig:bispall}.}
\label{fig:bispcov}
\end{figure}

The covariance of the bispectrum over all triangles is reproduced as well on the fine mesh, with 189 boxes (Fig.~\ref{fig:bispcov}): the median ratio of the standard deviations is 0.998 (68\% of the triangles within 0.97--1.04), and the 95\% bootstrap interval excludes unity for 8\% of the triangles, against 5\% expected for independent ones. The correlation coefficients between triangles, 0.03--0.04 on average in both, differ by an rms of 0.056, about half of the noise of their estimate, 0.10, with ratios of 0.49--0.62 for the pairs of triangles with small $k_1$, with large $k_1$ and with one of each.

\clearpage
\section{White noise}
\label{app:white}

Our first posterior predictive checks with the approximate gravity solvers, on both meshes, drew the mock tracers independently in each cell from the per-cell likelihood, i.e. with white noise, and showed systematic offsets in the power spectrum that the copula of Sect.~\ref{sec:corrnoise} removes. The reason is the following. The counts are the expected counts plus the residuals, $n=\lambda+(n-\lambda)$, so that for the same $\lambda$ the power spectra of two sets of draws differ only through the noise spectrum of their residuals. Independent draws have uncorrelated residuals and therefore a flat noise spectrum, whose level is set by the per-cell variances: the variance summed over the cells equals the noise spectrum averaged over all Fourier modes. The halos have the same total noise, but distributed differently in $k$: sub-Poisson on large scales and super-Poisson towards the scale of the cells (Sect.~\ref{sec:global}). The white draws thus put too much noise where that of the halos is low and too little where it is high.

On the coarse mesh, white draws overpredict the halo power spectrum by 3--5\% at $0.04<k<0.16$ \hmpc, where the halo noise is sub-Poisson, and underpredict it by 5--10\% in the corners of the Fourier cube, where it is super-Poisson; in sheets and filaments the power per class is up to 10\% too high at $k\simeq0.05$ \hmpc. On the fine mesh their power spectrum in sheets is 5--10\% too high. The copula keeps the per-cell distributions and gives the residuals the noise spectrum of the halos, which removes these offsets. The counts-in-cells distributions and the cumulants depend only on the per-cell distributions, not on the correlation between cells, and are therefore identical for white and copula draws. With the $N$-body matter field the noise of the halos is white (Appendix~\ref{app:dm}), and white draws are then the correct noise model.

\clearpage
\section{Regularised bias operators}
\label{app:reg}

The bias operators of the EFT are polynomials in the fields: $\delta^2$, $s^2$, $\delta s^2$, $s^3$, $s_{jk}t_{jk}$, $\nabla^2\delta$. On large scales the fields are small and the expansion converges. On the scale of the cells of a mock they are not: the normalised invariants are of order unity on average and reach values far larger in the rarest cells, the shear and the curvature have heavy tails, and a truncated polynomial can make the expected counts negative or, in an exponential bias, make them grow without bound. We therefore write every operator $O$ through a regularising function $R(O)$ that equals $O$ to leading order for small arguments and grows at most logarithmically for large ones, and we combine all of them in the exponent,
\begin{equation}
\lambda\propto\rho^{\alpha}\,\exp\Big[\sum_i c_i\,R_i(\hat O_i)\Big]\,,
\label{eq:regexp}
\end{equation}
with $\hat O_i$ the operator divided by its rms or its mean over the box, so that the coefficients $c_i$ are dimensionless and comparable between operators and meshes. Two properties follow: the expected counts are positive for any value of the fields and of the coefficients, and each factor grows as a power of its operator, not exponentially.

\paragraph{The regularising functions.} Table~\ref{tab:reg} lists the functions of Eqs.~(\ref{eq:local_bias}), (\ref{eq:tidal}) and (\ref{eq:nonlocal}), their expansion for small arguments and their behaviour for large ones.

\begin{table}
\centering
\caption{\label{tab:reg} Regularising functions of the bias operators.}
\small
\begin{tabular}{llll}
\toprule
operator & form in the model & small argument & large argument\\
\midrule
$s^2$ & $\ln(1+\hat s^2)$ & $\hat s^2-\tfrac12\hat s^4+\dots$ & $\ln\hat s^2$: factor $\propto(\hat s^2)^{c_{s2}}$\\
$s^3$, $s_{jk}t_{jk}$, $\nabla^2\delta$ & ${\rm asinh}\,x$ & $x-\tfrac16x^3+\dots$ & ${\rm sgn}(x)\ln2|x|$: factor $\propto|x|^{\pm c}$\\
density modulation & $\tanh(\ln\rho)$ & $\delta-\tfrac12\delta^2+\mathcal O(\delta^4)$ & $\pm1$: bounded\\
$\delta^2$, $\delta^3$ & $u=3\tanh[(\ln\rho)/3]$ & $\delta-\tfrac12\delta^2+\tfrac{8}{27}\delta^3+\dots$ & $|u|<3$: bounded\\
$\nabla^4\delta$-web & $w_4-\langle w_4\rangle$ & --- & $w_4\in[0,3]$: bounded\\
kernel & $\ln K=K_A\,y/(1+y)$ & $K_A(k/K_k)^{K_n}$ & $K\to\e^{K_A}$: bounded\\
\bottomrule
\end{tabular}
\tablefoot{$x$ stands for the normalised operator, e.g. $\hat s^3$ or $\widehat{\nabla^2\delta}$; $\rho=1+\delta_K$. The large-argument column gives the behaviour of each factor $\e^{cR}$ of Eq.~(\ref{eq:regexp}).}
\end{table}

\paragraph{Convergence to the EFT operators.} Where the fields are small, each factor can be expanded,
\begin{equation}
\e^{c\,R(\hat O)}=1+c\,\hat O+\tfrac12c^2\hat O^2+c\,R_2\,\hat O^2+\mathcal O(\hat O^3)\,,
\label{eq:regexpand}
\end{equation}
with $R(x)=x+R_2x^2+\dots$ the expansion of the regularising function. The leading term is the EFT operator itself with the coefficient $c$ divided by the normalisation of $\hat O$, e.g. $b_{s^2}=c_{s2}/\langle s^2\rangle$, Eq.~(\ref{eq:expansion}). The next terms are products of the same fields at higher order, $s^4$, $\delta s^2$, $(s^3)^2$, which belong to the higher orders of the same expansion; the regularisation changes only their coefficients, and it does so at an order beyond the one at which the operator was introduced: by $-\tfrac12$ for $\ln(1+x)$ at second order in $\hat s^2$, by $-\tfrac16$ for ${\rm asinh}$ at third order in its argument. Since $\langle\hat s^2\rangle=1$ by construction, these corrections are not small in a typical cell, but they act only on the large-argument tail, where the polynomial would diverge, and they vanish order by order as the fields become small, i.e. towards large scales. The model therefore reduces to the EFT bias expansion where that expansion holds, and departs from it only where a truncated expansion would fail.

\paragraph{Why it matters for the likelihood.} The per-cell likelihood weighs every cell, the rarest ones included. With $\exp(c\,\hat s^2)$ instead of $(1+\hat s^2)^{c}$, a cell with $\hat s^2$ ten times its mean would have its expected count changed by a factor $\e^{10c}$ instead of $11^c$; the gradient of the likelihood would then be dominated by those few cells, and the fitted coefficients by the tail of the shear distribution of the reference box. The same holds for $\delta^2$ and $\delta^3$: the factor $\exp(c_2u^2+c_3u^3)$ is bounded because $|u|<3$, whereas $\exp(c_2\delta^2+c_3\delta^3)$ diverges in the densest cells as soon as $c_3>0$. When we let $c_2$ and $c_3$ vary per region, the cubic coefficient of the dense filaments of the fine mesh became positive and unconstrained, and some mocks of other boxes developed cells with tens to hundreds of expected halos (Sect.~\ref{sec:hicobian}); with the bounded variable $u$ and global coefficients this does not occur. The regularisation is thus what allows operators of the EFT to be used down to the scale of the cells, where the likelihood draws most of its information.

\clearpage
\section*{Affiliations}

\noindent
$^{1}$ Instituto de Astrof\'{\i}sica de Canarias, V\'{\i}a L\'actea s/n, E-38205 La Laguna, Tenerife, Spain

\noindent
$^{2}$ Departamento de Astrof\'{\i}sica, Universidad de La Laguna, E-38206 La Laguna, Tenerife, Spain

\noindent
$^{3}$ Institute for Fundamental Physics of the Universe, Via Beirut 2, I-34151 Trieste, Italy

\noindent
$^{4}$ SISSA -- International School for Advanced Studies, Via Bonomea 265, 34136 Trieste, Italy

\noindent
$^{5}$ INAF -- Osservatorio Astronomico di Trieste, Via G. B. Tiepolo 11, I-34131 Trieste, Italy

\noindent
$^{6}$ INFN -- National Institute for Nuclear Physics, Via Valerio 2, I-34127 Trieste, Italy

\noindent
$^{7}$ Institut de Ci\`encies del Cosmos (ICCUB), Universitat de Barcelona (UB), c. Mart\'i i Franqu\`es 1, E-08028 Barcelona, Spain

\noindent
$^{8}$ High Energy Physics Division, Argonne National Laboratory, Lemont, IL 60439, USA

\noindent
$^{9}$ Observatorio Astron\'omico Nacional, Universidad Nacional de Colombia, Av. Carrera 30 No.~45-03, 111321, Bogot\'a, Colombia

\noindent
$^{10}$ Department of Astronomy, Tsinghua University, Beijing 100084, China

\noindent
$^{11}$ Institute of Space Sciences (ICE, CSIC), Campus UAB, Carrer de Can Magrans, s/n, 08193 Barcelona, Spain

\noindent
$^{12}$ Theoretical Astrophysics, Department of Earth and Space Science, Graduate School of Science, The University of Osaka, 1-1 Machikaneyama, Toyonaka, Osaka 560-0043, Japan

\noindent
$^{13}$ Theoretical Joint Research, Forefront Research Center, The University of Osaka, Toyonaka, Osaka 560-0043, Japan

\noindent
$^{14}$ Kavli IPMU (WPI), UTIAS, The University of Tokyo, Kashiwa, Chiba 277-8583, Japan

\noindent
$^{15}$ Department of Physics and Astronomy, University of Nevada, Las Vegas, 4505 S. Maryland Pkwy, Las Vegas, NV 89154-4002, USA

\noindent
$^{16}$ Nevada Center for Astrophysics, University of Nevada, Las Vegas, 4505 S. Maryland Pkwy, Las Vegas, NV 89154-4002, USA

\end{document}